\documentclass[preprint,3p,12pt]{elsarticle}
\usepackage{amsmath}
\usepackage{amsfonts}
\usepackage{amssymb}
\usepackage{bm}
\usepackage{graphicx}
\usepackage{subfigure}
\usepackage{booktabs}
\usepackage{array}
\usepackage{multirow}
\usepackage{placeins}
\usepackage{float}
\usepackage{tikz}
\usepackage{url}
\graphicspath{{./}}


\newcommand{\CGKSfive}{CGKS-5th}

\begin{document}

\begin{frontmatter}

\title{A regularized face-neighbor compact gas-kinetic scheme for three-dimensional compressible flows}

\author[HKUST1]{Yaqing Yang}
\ead{yangyq@ust.hk}

\author[HKUST1]{Fengxiang Zhao}
\ead{fzhaoac@connect.ust.hk}

\author[XJTU]{Xing Ji}
\ead{jixing@xjtu.edu.cn}

\author[HKUST1,HKUST2]{Kun Xu\corref{cor}}
\ead{makxu@ust.hk}

\cortext[cor]{Corresponding author}
\address[HKUST1]{Department of Mathematics, Hong Kong University of Science and Technology, Clear Water Bay, Kowloon, Hong Kong}
\address[HKUST2]{Shenzhen Research Institute, Hong Kong University of Science and Technology, Shenzhen, China}
\address[XJTU]{Shaanxi Key Laboratory of Environment and Control for Flight Vehicle, Xi'an Jiaotong University, Xi'an, China}

\begin{abstract}

To achieve high-order accuracy on a compact stencil without relying on edge neighbors, we develop a regularized face-neighbor reconstruction for three-dimensional compressible flows on structured meshes.
This reconstruction reduces the stencil of a compact gas-kinetic scheme (CGKS) from 19 to 7 cells while maintaining spatial resolution comparable to that of the fifth-order reference scheme (CGKS-5th), without introducing additional evolved variables.
On non-orthogonal meshes, a geometric correction is introduced into the reconstruction to account for stencil distortion.
For high-Reynolds-number wall-bounded flows, an extended nonequilibrium wall model is directly coupled into the gas-kinetic flux via the time-dependent solution of the gas distribution function at cell interfaces.
Numerical benchmarks, spanning smooth waves, Taylor--Green vortices, a wall-modeled supersonic compression ramp, and a spherical implosion, confirm high-order accuracy and robustness in capturing shock--boundary-layer interactions, shock-induced separation, and the evolution of shock-induced instabilities.
In single-core CPU and multi-GPU tests, the scheme reduces spatial reconstruction time by over 31\% relative to CGKS-5th, providing an efficient alternative with simpler stencil connectivity.

\end{abstract}

\end{frontmatter}

\section{Introduction}\label{sec-intro}

Three-dimensional compressible flows involve smooth wave propagation, small-scale vortical motion, and strong discontinuities.
Accurate simulation of these flows requires low numerical dissipation in smooth regions and robust shock capturing.
High-order methods provide improved resolution for such multiscale problems~\cite{TGV-ref-1}, while their computational cost depends on the information required for spatial reconstruction.
In finite-volume methods, this information can be supplied by cell averages over an extended stencil or by additional local derivative data.
Compact reconstruction is particularly attractive in three dimensions, where wider stencils increase data dependencies and complicate boundary treatment.

The gas-kinetic scheme (GKS) provides both numerical fluxes and evolving interface states through a space-time coupled solution of the gas distribution function~\cite{GKS-Xu1,GKS-Xu2}.
In the compact gas-kinetic scheme (CGKS), the interface states are used to update cell-averaged gradients, supplying derivative information for reconstruction without separate gradient evolution equations~\cite{CGKS-spectral,CGKS-high-5,GKS-high-ns2o4}.
The time-dependent flux also supports two-stage fourth-order (S2O4) time integration~\cite{GRP-high-1,GKS-high-1}.
This coupling of interface evolution and spatial reconstruction has enabled compact schemes for acoustic waves, shocks, and three-dimensional viscous flows on structured and unstructured meshes~\cite{CGKS-high-5,Ji2021Hybrid,CGKS-high-4,CGKS-5}.
Related developments include high-order GKS in curvilinear coordinates for the Euler and Navier--Stokes equations~\cite{PanXu2020Curvilinear} and implicit large-eddy simulation of compressible wall-bounded turbulence~\cite{Cao2024Curvilinear}.

For three-dimensional structured meshes, we developed a fifth-order compact scheme, denoted here by \CGKSfive, using a multidimensional quartic reconstruction~\cite{CGKS-5}.
The method introduced line-averaged derivatives obtained from paired Gaussian-point values on opposite cell faces.
Together with cell averages and cell-averaged gradients, these quantities support a 19-cell reconstruction stencil consisting of the target cell, six face neighbors, and twelve edge neighbors.
A local coordinate transformation permits the use of common reconstruction formulas on a standard reference cell.
The resolving capability of \CGKSfive\ has also been assessed against second-order GKS in subsonic and supersonic turbulent flows~\cite{Yang2026Performance}.
The face neighbors contain additional line-averaged derivatives that are not fully used in that reconstruction.
Using these data to eliminate edge-neighbor dependencies requires identifying which polynomial components they can determine.

In this study, we develop a regularized face-neighbor reconstruction on the target cell and its six face-sharing neighbors using cell averages, tangential cell-averaged gradients, and selected face-normal line-averaged derivatives.
The cell averages are imposed as exact constraints, and the derivative data are fitted by least squares.
The reduced data set leaves three undetermined polynomial modes.
Weighted $\ell_2$ (Tikhonov) regularization of all quartic coefficients removes this ambiguity and controls the response of the remaining quartic contributions to data perturbations.
The resulting reconstruction exactly reproduces cubic polynomials from exact data on uniform Cartesian meshes, while its accuracy in the coupled scheme is assessed numerically.

Using the standard reconstruction operators on non-orthogonal meshes requires accounting for differences between the mapped and standard stencils after local affine transformation.
Centroid offsets, segment-vector differences, and displaced Gaussian points can introduce reconstruction errors even for a linear field.
We compensate for these differences through first-order corrections to the cell-average inputs, scaled line derivatives, and reconstructed point values.
These two input corrections and one output correction recover linear-field consistency while retaining the standard reconstruction operators.

For high-Reynolds-number wall-bounded flows, wall modeling enables affordable large-eddy simulation without resolving the smallest near-wall turbulent scales~\cite{Wang2022WMLES,BosePark2018,KawaiLarsson2012}.
We previously developed a pressure-gradient-based wall treatment within the CGKS framework~\cite{YangWM2026}.
The present extension incorporates unsteady momentum transport, resolved convective forcing, and quasi-steady thermal coupling.
Modeled wall shear stress and heat flux enter the gas-kinetic flux through wall states and effective gradients, while the interface values supply consistent boundary data for compact reconstruction.

Comparisons between the present scheme and \CGKSfive\ use the same gas-kinetic evolution, S2O4 integration, generalized ENO (GENO) nonlinear treatment~\cite{GENO}, and geometric and wall treatments where applicable.
A separate comparison of \CGKSfive\ with and without geometric corrections isolates their effect on distorted-mesh accuracy.
Density-wave tests measure convergence and wave-propagation errors, while vortex, compression-ramp, and spherical-implosion calculations assess resolution and robustness on orthogonal and non-orthogonal meshes.
The implosion study also examines resolution sensitivity during strong compression and interface deformation.
CPU and GPU timings quantify the reduction in spatial reconstruction cost.

Section~\ref{sec-cgks} presents the gas-kinetic framework and wall-model extension.
Section~\ref{sec-high-order-cgks} develops the seven-cell reconstruction and geometric corrections.
Numerical results and computational costs are reported in Section~\ref{sec-tests}, followed by conclusions in Section~\ref{sec-conclusions}.
Details of the wall-model implementation and shell- and wave-trajectory extraction are provided in Appendices~A and~B, respectively.

\section{Gas-kinetic framework and solution update}\label{sec-cgks}

Both \CGKSfive\ and the present scheme use the same gas-kinetic evolution and solution-update procedures.
The time-dependent interface solution supplies numerical fluxes and macroscopic states, which are used to update the cell averages and derivative data for compact reconstruction.

\subsection{Gas-kinetic evolution and finite-volume discretization}\label{sec-gks-evolution}

The gas-kinetic evolution is based on the three-dimensional Bhatnagar--Gross--Krook (BGK) model~\cite{BGK-1,BGK-2},
\begin{equation}\label{bgk}
f_t+\boldsymbol{u}\cdot\nabla f=\frac{g-f}{\tau},
\end{equation}
where $f$ is the gas distribution function, $\boldsymbol{u}=(u,v,w)^T$ is the particle velocity, and $\tau$ is the relaxation time.
The equilibrium distribution $g$ is the Maxwellian
\begin{equation*}
g=\rho\left(\frac{\lambda}{\pi}\right)^{(N+3)/2}
\exp\!\left[-\lambda\left(
|\boldsymbol{u}-\boldsymbol{U}|^2+|\boldsymbol{\xi}|^2
\right)\right],
\qquad
\lambda=\frac{\rho}{2p},
\end{equation*}
where $\rho$, $p$, and $\boldsymbol{U}=(U,V,W)^T$ denote the macroscopic density, pressure, and fluid velocity, respectively.
The vector $\boldsymbol{\xi}$ represents the internal degrees of freedom, with
$|\boldsymbol{\xi}|^2=\xi_1^2+\cdots+\xi_N^2$ and
$N=(5-3\gamma)/(\gamma-1)$, where $\gamma$ is the specific heat ratio.

The collision invariants and phase-space integration measure are
\begin{equation*}
\boldsymbol{\psi}
=\left(1,u,v,w,
\frac{1}{2}\left(
|\boldsymbol{u}|^2+|\boldsymbol{\xi}|^2
\right)\right)^T,
\qquad
\mathrm{d}\Xi
=\mathrm{d}u\,\mathrm{d}v\,\mathrm{d}w\,
\mathrm{d}\xi_1\cdots\mathrm{d}\xi_N.
\end{equation*}
Conservation of mass, momentum, and energy requires the compatibility condition
\begin{equation*}
\int\frac{g-f}{\tau}\boldsymbol{\psi}\,\mathrm{d}\Xi
=\boldsymbol{0}.
\end{equation*}
The conservative state
$\boldsymbol{Q}=(\rho,\rho U,\rho V,\rho W,\rho E)^T$,
where $E$ is the specific total energy, is obtained from
\begin{equation*}
\boldsymbol{Q}
=\int f\boldsymbol{\psi}\,\mathrm{d}\Xi,
\end{equation*}
and the corresponding flux tensor is
\begin{equation*}
\boldsymbol{F}
=\int f\boldsymbol{\psi}\boldsymbol{u}^T\,\mathrm{d}\Xi.
\end{equation*}
The equilibrium distribution gives the Euler fluxes, while its first-order Chapman--Enskog correction supplies the viscous terms~\cite{GKS-Xu1,GKS-Xu2}.

For a locally constant relaxation time, the distribution at an interface Gaussian point $\boldsymbol{x}_G$ follows from the integral solution of Eq.~\eqref{bgk},
\begin{equation*}
f(\boldsymbol{x}_G,t,\boldsymbol{u},\boldsymbol{\xi})
=\frac{1}{\tau}\int_0^t
g(\boldsymbol{x}',t',\boldsymbol{u},\boldsymbol{\xi})
e^{-(t-t')/\tau}\,\mathrm{d}t'
+e^{-t/\tau}
f_0(\boldsymbol{x}_G-\boldsymbol{u}t,
\boldsymbol{u},\boldsymbol{\xi}),
\end{equation*}
where $\boldsymbol{x}'=\boldsymbol{x}_G-\boldsymbol{u}(t-t')$
is the particle trajectory, $f_0$ is the initial distribution, and $t$ is measured from the beginning of the local evolution.
Expanding the initial and equilibrium distributions using the reconstructed macroscopic states and spatial derivatives gives the second-order gas-kinetic solution.
Its explicit form and coefficient evaluation are detailed in~\cite{GKS-Xu1,GKS-Xu2}.

To extract the temporal coefficients required for the two-stage update, the interface distribution is represented by a linear function of local time~\cite{CGKS-high-5},
\begin{equation*}
\hat f(t)=f^n+t f_t^n.
\end{equation*}
The superscript $n$ labels the current time level $t^n$.
Define the time-integrated distribution as
$\bar f(\delta)=\int_0^\delta f(t)\,\mathrm{d}t$.
Matching the time integrals of $\hat f$ and $f$ over
$[0,\Delta t/2]$ and $[0,\Delta t]$ yields
\begin{equation*}
f^n
=\frac{4\bar f(\Delta t/2)-\bar f(\Delta t)}{\Delta t},
\qquad
f_t^n
=\frac{4\big[\bar f(\Delta t)
-2\bar f(\Delta t/2)\big]}{\Delta t^2}.
\end{equation*}
Taking moments gives the flux coefficients
\begin{equation*}
\boldsymbol{F}^n
=\int f^n\boldsymbol{\psi}\boldsymbol{u}^T\,\mathrm{d}\Xi,
\qquad
\boldsymbol{F}_t^n
=\int f_t^n\boldsymbol{\psi}\boldsymbol{u}^T\,\mathrm{d}\Xi,
\end{equation*}
and the corresponding interface-state coefficients
\begin{equation*}
\boldsymbol{Q}_G^n
=\int f^n\boldsymbol{\psi}\,\mathrm{d}\Xi,
\qquad
(\boldsymbol{Q}_{G,t})^n
=\int f_t^n\boldsymbol{\psi}\,\mathrm{d}\Xi.
\end{equation*}
These coefficients are recomputed at the intermediate stage and used in the updates described in Section~\ref{sec-time-update}.

Taking conservative moments of Eq.~\eqref{bgk} and integrating over a fixed control volume $\Omega_i$ gives
\begin{equation}\label{semi}
\frac{\mathrm{d}\boldsymbol{Q}_i}{\mathrm{d}t}
=\mathcal{L}_i(\boldsymbol{Q})
=-\frac{1}{|\Omega_i|}
\int_{\partial\Omega_i}
\boldsymbol{F}\boldsymbol{n}\,\mathrm{d}S,
\end{equation}
where $\boldsymbol{Q}_i$ is the cell-averaged conservative state,
$|\Omega_i|$ is the cell volume, and $\boldsymbol{n}$ is the outward unit normal.
Applying a $2\times2$ Gaussian quadrature rule to each quadrilateral face $\sigma_j$ gives
\begin{equation*}
\int_{\sigma_j}
\boldsymbol{F}\boldsymbol{n}\,\mathrm{d}S
\approx
\sum_{k=1}^{4}\omega_k J_{j,k}
\boldsymbol{F}(\boldsymbol{x}_{j,k},t)
\boldsymbol{n}_{j,k},
\end{equation*}
where $\omega_k$ is the quadrature weight on the reference face,
$J_{j,k}$ is the surface Jacobian, and
$\boldsymbol{x}_{j,k}$ and $\boldsymbol{n}_{j,k}$
are the physical quadrature point and its outward unit normal.
The quadrature-point fluxes and their temporal coefficients form the residuals used in Section~\ref{sec-time-update}.

\subsection{Temporal discretization and interface-state update}\label{sec-time-update}

{\emergencystretch=2em
The cell averages in Eq.~\eqref{semi} are advanced by the two-stage fourth-order (S2O4) method~\cite{GRP-high-1,GKS-high-1,s2o4-0}.
Let $\mathcal{L}_i^n$ and $\mathcal{L}_{i,t}^n$ denote the residual and its time coefficient assembled from $\boldsymbol{F}^n$ and $\boldsymbol{F}_t^n$, respectively.
The intermediate state at $t^n+\Delta t/2$ is\par}
\begin{equation*}
\boldsymbol{Q}_i^*=\boldsymbol{Q}_i^n
+\frac{\Delta t}{2}\mathcal{L}_i^n
+\frac{\Delta t^2}{8}\mathcal{L}_{i,t}^n.
\end{equation*}
The standard S2O4 final update is
\begin{equation*}
\boldsymbol{Q}_i^{n+1}=\boldsymbol{Q}_i^n+\Delta t\mathcal{L}_i^n
+\frac{\Delta t^2}{6}\left(\mathcal{L}_{i,t}^n+2\mathcal{L}_{i,t}^*\right).
\end{equation*}
With temporal limiting~\cite{GKS-high-ns2o4}, the final update becomes
\begin{equation*}
\boldsymbol{Q}_i^{n+1}=\boldsymbol{Q}_i^n+\Delta t\mathcal{L}_i^n
+\frac{\Delta t^2}{2}\mathcal{L}_{i,t}^n
+\frac{\Delta t^2}{3}\left(\widetilde{\mathcal{L}}_{i,t}^*
-\widetilde{\mathcal{L}}_{i,t}^n\right).
\end{equation*}
Here $\widetilde{\mathcal{L}}_{i,t}$ is assembled from the limited flux time coefficients.
At each face, the smaller of the two spatial path weights from Section~\ref{sec-recon-nonlinear}, evaluated at the intermediate stage, is applied to the flux time coefficients at both stages.

Near discontinuities, separate left and right interface states are retained~\cite{CGKS-high-5,CGKS-high-4}.
For $s\in\{l,r\}$, the common and one-sided interface evolutions are combined as
\begin{equation*}
\boldsymbol{Q}_G^s(t)
=\left(1-e^{-\Delta t/\tau_n}\right)\boldsymbol{Q}_G^e(t)
+e^{-\Delta t/\tau_n}\boldsymbol{Q}_{G,0}^s(t),
\end{equation*}
where $\boldsymbol{Q}_G^e$ is the common interface evolution, $\boldsymbol{Q}_{G,0}^s$ is the independent evolution from side $s$, and $\tau_n$ is the same numerical relaxation time used in the flux solver, as defined in Section~\ref{sec-tests}.
The corresponding values and time coefficients are obtained from the gas-kinetic solution and advanced by
\begin{equation}\label{face-update}
\begin{aligned}
(\boldsymbol{Q}_G^s)^*&=(\boldsymbol{Q}_G^s)^n
+\frac{\Delta t}{2}(\boldsymbol{Q}_{G,t}^s)^n,\\
(\boldsymbol{Q}_G^s)^{n+1}&=(\boldsymbol{Q}_G^s)^n
+\Delta t(\boldsymbol{Q}_{G,t}^s)^*.
\end{aligned}
\end{equation}
Thus, the cell averages and the interface states are available at both the intermediate and final stages.

\subsection{Cell-averaged gradients and line-averaged derivatives}\label{variable}

The updated interface states provide the derivative data for compact reconstruction~\cite{CGKS-high-5,CGKS-5}.
All interface values used below are taken from the side associated with cell $\Omega_i$.
By Gauss's theorem, the cell-averaged gradient is
\begin{equation}\label{derivative}
(\nabla\boldsymbol{Q})_i
=\frac{1}{|\Omega_i|}\int_{\Omega_i}\nabla\boldsymbol{Q}\,\mathrm{d}V
=\frac{1}{|\Omega_i|}\int_{\partial\Omega_i}
\boldsymbol{Q}\boldsymbol{n}^T\,\mathrm{d}S.
\end{equation}
The surface integral uses the same Gaussian points and physical face metrics as the flux integration.

Each Gaussian point is paired with the corresponding point on the opposite face.
For the segment $l_G$ joining $\boldsymbol{x}_{G,1}$ to $\boldsymbol{x}_{G,2}$, the line-averaged directional derivative is
\begin{equation}\label{derivative-l}
(\partial_l\boldsymbol{Q})_{i,G}
=\frac{1}{|l_G|}\int_{l_G}\frac{\partial\boldsymbol{Q}}{\partial l}\,\mathrm{d}l
=\frac{\boldsymbol{Q}(\boldsymbol{x}_{G,2})-\boldsymbol{Q}(\boldsymbol{x}_{G,1})}{|l_G|},
\end{equation}
where $|l_G|=|\boldsymbol{x}_{G,2}-\boldsymbol{x}_{G,1}|$ and the derivative is oriented from the first endpoint to the second.
The three pairs of opposite faces provide twelve such segments per cell.
The equivalent stored line increment is $|l_G|(\partial_l\boldsymbol{Q})_{i,G}$.

At each stage, Eqs.~\eqref{derivative} and \eqref{derivative-l} are evaluated using the interface states from Eq.~\eqref{face-update}.
Together with $\boldsymbol{Q}_i$, the resulting cell-averaged gradient and twelve line-averaged derivatives form the local data for the reconstruction described in Section~\ref{sec-high-order-cgks}.

\subsection{Wall-model equations and coupling with CGKS}\label{sec-wall-extension}

Both \CGKSfive\ and the present scheme extend the pressure-gradient-based wall treatment~\cite{YangWM2026} with unsteady momentum transport, resolved convection, and quasi-steady thermal coupling.

Let $d_w$ denote the distance from the wall, measured into the fluid along the unit normal $\boldsymbol{n}_w$, and let $s_i$ ($i=1,2$) denote the local tangential coordinates with unit vectors $\boldsymbol{s}_i$.
At a solid wall, $\boldsymbol{n}_w=-\boldsymbol{n}$, where $\boldsymbol{n}$ is the outward unit normal of the adjacent fluid control volume.
The wall-model domain extends from $d_w=0$ to the exchange height $d_w=h_{\mathrm{wm}}$.
The wall-normal derivative is $\partial_n\equiv\partial/\partial n=\boldsymbol{n}_w\cdot\nabla$.
The tangential velocities $U_{s_i}(d_w,t)$ and temperature $T(d_w,t)$ satisfy
\begin{subequations}\label{eq-wall-model}
\begin{align}
 \rho\frac{\partial U_{s_i}}{\partial t}
 &=\frac{\partial}{\partial n}\left[(\mu+\mu_t)\frac{\partial U_{s_i}}{\partial n}\right]
 -\left.\frac{\partial p}{\partial s_i}\right|_{d_w=h_{\mathrm{wm}}}
 -\rho C_i,\qquad i=1,2,
 \label{eq-wall-model-momentum}\\
 0&=\frac{\partial}{\partial n}\left(\lambda_{\mathrm{eff}}\frac{\partial T}{\partial n}\right)
 +(\mu+\mu_t)\sum_{i=1}^{2}\left(\frac{\partial U_{s_i}}{\partial n}\right)^2,
 \label{eq-wall-model-temperature}
\end{align}
\end{subequations}
where $C_i$ is the resolved tangential convective acceleration at the exchange height and $\lambda_{\mathrm{eff}}$ is the effective thermal conductivity, given by
\begin{equation*}
 C_i=\left.\boldsymbol{s}_i\cdot[(\boldsymbol{U}\cdot\nabla)\boldsymbol{U}]\right|_{d_w=h_{\mathrm{wm}}},\qquad
 \lambda_{\mathrm{eff}}=c_p\left(\frac{\mu}{Pr}+\frac{\mu_t}{Pr_t}\right).
\end{equation*}
$\mu$ and $\mu_t$ denote the molecular and eddy viscosities.
We use \mbox{$c_p=\gamma R/(\gamma-1)$}, $Pr=0.72$, and $Pr_t=0.90$, where $R$ is the specific gas constant.
The local density $\rho$ is determined by the ideal-gas equation of state using the local temperature and the exchange pressure $p(h_{\mathrm{wm}})$, taken to be uniform across the modeled layer.
The molecular viscosity $\mu(T)$ follows Sutherland's law, and $\mu_t$ uses a mixing-length closure with pressure-gradient damping, as in \mbox{\ref{app-wall-equations}}.
Equation~\eqref{eq-wall-model-momentum} is solved as two 1D wall-normal momentum equations, with the sampled acceleration and pressure gradient assumed uniform across the modeled layer.

When solving the wall-model equations, we apply exponential time filtering to the sampled velocities, temperature, pressure gradients, and convective accelerations to suppress rapid fluctuations and high-frequency noise in the wall-model boundary data and momentum forcing~\cite{YangParkMoin2017}.
The filtered tangential velocities and temperature provide the boundary values $U_{s_i}(h_{\mathrm{wm}})$ and $T(h_{\mathrm{wm}})$.
The exchange pressure $p(h_{\mathrm{wm}})$ remains instantaneous. The filter is specified in \mbox{\ref{app-wall-filtering}}.

With $U_{s_i}(0)=0$ and $T(0)=T_w$, where $T_w$ is the wall temperature, the solution of Eq.~\eqref{eq-wall-model} gives the wall shear stress and normal heat flux
\begin{equation}\label{eq-wall-model-outputs}
 \tau_{w,s_i}=\mu(T_w)\left.\frac{\partial U_{s_i}}{\partial n}\right|_{d_w=0},
 \qquad
 q_w=-\frac{c_p\mu(T_w)}{Pr}\left.\frac{\partial T}{\partial n}\right|_{d_w=0},
\end{equation}
where $\boldsymbol{\tau}_w=\sum_i\tau_{w,s_i}\boldsymbol{s}_i$ is the tangential traction exerted by the fluid on the wall, and $q_w>0$ denotes heat transfer into the fluid.

To couple the wall-model outputs with CGKS, we supply the GKS solver with the no-slip, isothermal wall state and wall-normal gradients corrected using the modeled wall shear stress and heat flux.
Unlike the explicit momentum-flux correction in~\cite{YangWM2026}, this approach incorporates the modeled wall transport directly into the GKS flux evaluation while maintaining consistent boundary data for interface-value updates and compact reconstruction.
At each wall Gaussian point, the left and right states are set to
\begin{equation}\label{eq-wall-gks-state}
 \boldsymbol{Q}_G^l=\boldsymbol{Q}_G^r=\boldsymbol{Q}_w(p_1)
 =\left(\frac{p_1}{RT_w},\,0,\,0,\,0,\,\frac{p_1}{\gamma-1}\right)^T,
\end{equation}
where $p_1$ is the unfiltered current-stage pressure of the first off-wall cell, distinct from $p(h_{\mathrm{wm}})$.
The wall shear stress and heat flux from Eq.~\eqref{eq-wall-model-outputs} determine the wall-normal input gradients,
\begin{equation}\label{eq-wall-gks-gradients}
 \frac{\partial U_{s_i}}{\partial n}
 =\frac{\tau_{w,s_i}}{\mu},\qquad
 \frac{\partial T}{\partial n}
 =-\frac{Pr\,q_w}{c_p\mu},
\end{equation}
where $\mu=\mu(T_w)$.
With the inputs in Eqs.~\eqref{eq-wall-gks-state} and \eqref{eq-wall-gks-gradients}, the GKS fluxes reproduce the modeled wall shear stress and heat flux.

The resulting numerical fluxes advance the cell averages through the S2O4 scheme.
After each stage update, the wall Gaussian-point values are reset to the state in Eq.~\eqref{eq-wall-gks-state}, evaluated using the updated pressure of the first off-wall cell.
These values supply the wall-face contributions to the cell-averaged gradients in Eq.~\eqref{derivative} and the wall values in the endpoint differences of Eq.~\eqref{derivative-l}, providing updated derivative data for compact reconstruction.
The gradients prescribed in Eq.~\eqref{eq-wall-gks-gradients} are used only for wall-flux evaluation.
Details of the wall-model solution and coupling procedure are given in \mbox{\ref{app-wall-coupling}}.

\section{Regularized face-neighbor reconstruction}\label{sec-high-order-cgks}

The cell averages and derivative data updated in Section~\ref{sec-cgks} provide the inputs for spatial reconstruction.
Compared with \CGKSfive~\cite{CGKS-5}, the present reconstruction uses a seven-cell reconstruction stencil consisting of the target cell and its six face-sharing neighbors, without requiring edge-sharing neighbors.
We first describe the reconstruction data and the regularized quartic polynomial, followed by the nonlinear treatment and geometric corrections.
The formulation is presented for a scalar conservative variable $Q$.

\subsection{Reconstruction stencil and data selection}\label{sec-recon-data}

\begin{figure}[!htb]
\centering
\begingroup
\colorlet{cC}{gray!45}
\colorlet{cF}{red!60}
\newcommand{\cubeat}[5][1]{%
  \filldraw[fill=#5!72!black, fill opacity=#1, draw=black!75, line width=0.25pt] (#2+1,#3,#4) -- (#2+1,#3+1,#4) -- (#2+1,#3+1,#4+1) -- (#2+1,#3,#4+1) -- cycle;
  \filldraw[fill=#5, fill opacity=#1, draw=black!75, line width=0.25pt] (#2,#3,#4) -- (#2+1,#3,#4) -- (#2+1,#3,#4+1) -- (#2,#3,#4+1) -- cycle;
  \filldraw[fill=#5!55!white, fill opacity=#1, draw=black!75, line width=0.25pt] (#2,#3,#4+1) -- (#2+1,#3,#4+1) -- (#2+1,#3+1,#4+1) -- (#2,#3+1,#4+1) -- cycle;}
\colorlet{cE}{blue!50}
\begin{minipage}[b]{0.31\textwidth}
\centering
\begin{tikzpicture}[x={(0.77cm,0cm)},y={(0.34cm,0.25cm)},z={(0cm,0.77cm)}]
  \cubeat[0.16]{0}{1}{-1}{cE}
  \cubeat[0.16]{-1}{0}{-1}{cE}
  \cubeat[0.16]{-1}{1}{0}{cE}
  \cubeat[0.26]{0}{0}{-1}{cF}
  \cubeat[0.26]{0}{1}{0}{cF}
  \cubeat[0.26]{-1}{0}{0}{cF}
  \cubeat[0.16]{1}{0}{-1}{cE}
  \cubeat[0.16]{0}{-1}{-1}{cE}
  \cubeat[0.16]{1}{1}{0}{cE}
  \cubeat[1]{0}{0}{0}{cC}
  \cubeat[0.16]{-1}{-1}{0}{cE}
  \cubeat[0.16]{0}{1}{1}{cE}
  \cubeat[0.16]{-1}{0}{1}{cE}
  \cubeat[0.26]{1}{0}{0}{cF}
  \cubeat[0.26]{0}{-1}{0}{cF}
  \cubeat[0.26]{0}{0}{1}{cF}
  \cubeat[0.16]{1}{-1}{0}{cE}
  \cubeat[0.16]{1}{0}{1}{cE}
  \cubeat[0.16]{0}{-1}{1}{cE}
\end{tikzpicture}
\par\smallskip (a) \CGKSfive
\end{minipage}\hfill
\begin{minipage}[b]{0.29\textwidth}
\centering
\begin{tikzpicture}[x={(0.77cm,0cm)},y={(0.34cm,0.25cm)},z={(0cm,0.77cm)}]
  \cubeat[0.26]{0}{0}{-1}{cF}
  \cubeat[0.26]{0}{1}{0}{cF}
  \cubeat[0.26]{-1}{0}{0}{cF}
  \cubeat[1]{0}{0}{0}{cC}
  \cubeat[0.26]{1}{0}{0}{cF}
  \cubeat[0.26]{0}{-1}{0}{cF}
  \cubeat[0.26]{0}{0}{1}{cF}
\end{tikzpicture}
\par\smallskip (b) Present
\end{minipage}\hfill
\begin{minipage}[b]{0.36\textwidth}
\centering
\begin{tikzpicture}[x={(1.9cm,0cm)},y={(0.78cm,0.57cm)},z={(0cm,1.9cm)}]
  \def\ga{0.2113248654}\def\gb{0.7886751346}
  \draw[black!35] (0,1,0)--(1,1,0) (0,1,0)--(0,1,1) (0,1,0)--(0,0,0);
  \fill[red!12] (1,0,0)--(1,1,0)--(1,1,1)--(1,0,1)--cycle;
  \foreach \xx in {\ga,\gb}{\foreach \zz in {\ga,\gb}{\draw[blue!60!black,densely dashed] (\xx,0,\zz)--(\xx,1,\zz);}}
  \foreach \xx in {\ga,\gb}{\foreach \yy in {\ga,\gb}{\draw[blue!60!black,densely dashed] (\xx,\yy,0)--(\xx,\yy,1);}}
  \foreach \yy in {\ga,\gb}{\foreach \zz in {\ga,\gb}{\draw[red!75!black,line width=1pt] (0,\yy,\zz)--(1,\yy,\zz);
    \fill (0,\yy,\zz) circle (1.15pt); \fill (1,\yy,\zz) circle (1.15pt);}}
  \draw (0,0,0)--(1,0,0)--(1,0,1)--(0,0,1)--cycle (1,0,0)--(1,1,0)--(1,1,1)--(1,0,1) (0,0,1)--(0,1,1)--(1,1,1);
  \node[font=\small,anchor=south east] at (0,0,1) {$\Omega_{m}$};
  \node[font=\small,red!60!black,anchor=west] at (1.03,1,0.5) {$F_m$};
\end{tikzpicture}
\par\smallskip (c) Line-averaged derivatives
\end{minipage}
\endgroup
\caption{\label{fig-recon-stencil} Compact reconstruction. Stencils of (a) \CGKSfive\ and (b) the present scheme, showing the target cell (grey), face-neighboring cells (red), and edge-neighboring cells (blue). (c) Line-averaged derivatives in a face-neighboring cell $\Omega_{m}$ sharing face $F_m$ (shaded). Solid lines denote the four selected segments normal to $F_m$ ($s=1,\dots,4$), dashed lines denote the remaining eight segments, and dots mark the paired Gaussian quadrature points.}
\end{figure}
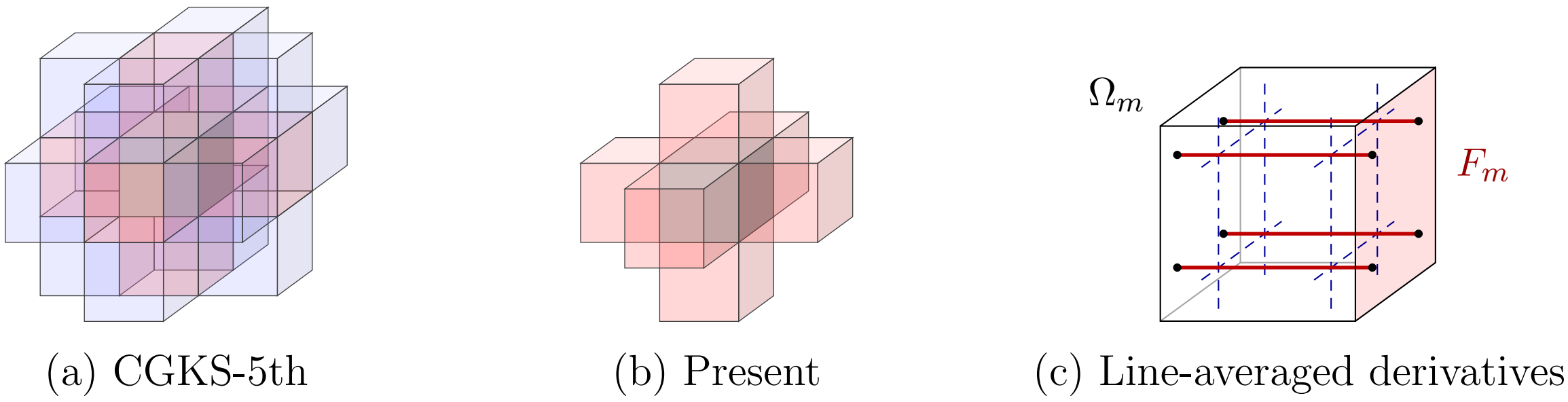

The spatial reconstruction is first formulated on a uniform Cartesian mesh with spacing $h$.
For a target cell $\Omega_0$, let $\Omega_{m}$ ($m=1,\dots,6$) denote its six face-sharing neighbors across faces $F_m$, and $\Omega_{n}$ ($n=7,\dots,18$) denote its twelve edge-sharing neighbors across edges $E_n$.
The reconstruction stencils for \CGKSfive\ and the present scheme are given by
\begin{equation*}
\begin{aligned}
S_{\mathrm{cell}-\mathrm{5th}}&=\left\{\Omega_0,\,\Omega_{m},\,\Omega_{n}\;\middle|\;m=1,\dots,6,\;n=7,\dots,18\right\},\\
S_{\mathrm{cell}-\mathrm{present}}&=\left\{\Omega_0,\,\Omega_{m}\;\middle|\;m=1,\dots,6\right\}.
\end{aligned}
\end{equation*}
As illustrated in Figure~\ref{fig-recon-stencil}, eliminating the edge-neighboring cells compacts the stencil from 19 cells to 7.

For each face $F_m$, $\partial_\perp$, $\partial_{t_1}$ and $\partial_{t_2}$ denote the normal and two tangential derivatives, respectively.
For the line-averaged derivative $(\partial_l Q)_{k,s}$, $s$ labels a segment $l_{k,s}$ within cell $\Omega_k$.
In $\Omega_0$, $s=1,\dots,12$ covers four segments per Cartesian direction.
In each face neighbor $\Omega_m$, the four segments normal to $F_m$ are renumbered locally as $s=1,\dots,4$.
The four selected line segments in each face neighbor connect the $2\times2$ Gaussian quadrature points on $F_m$ to their counterparts on the opposite face, as shown in Figure~\ref{fig-recon-stencil}(c).
These derivative directions and segments follow the positive Cartesian axes.
The reconstruction datasets of \CGKSfive~\cite{CGKS-5} and the present scheme are
\begin{equation*}
\begin{aligned}
S^{\mathrm{data}-\mathrm{5th}}&=\left\{Q_0,\,(\partial_l Q)_{0,s}\;\middle|\;s=1,\dots,12\right\}
\cup\left\{Q_{m},\,(\nabla Q)_{m}\;\middle|\;m=1,\dots,6\right\}\\
&\quad\cup\left\{Q_{n},\,(\partial_{\boldsymbol{v}_{n,r}}Q)_{n}\;\middle|\;n=7,\dots,18,\;r=1,2\right\}
\end{aligned}
\end{equation*}
and
\begin{equation*}
\begin{aligned}
S^{\mathrm{data}-\mathrm{present}}&=\left\{Q_0,\,(\partial_l Q)_{0,s}\;\middle|\;s=1,\dots,12\right\}\\
&\quad\cup\left\{Q_{m},\,(\partial_{t_1}Q)_{m},\,(\partial_{t_2}Q)_{m},\,(\partial_l Q)_{m,s}\;\middle|\;m=1,\dots,6,\;s=1,\dots,4\right\},
\end{aligned}
\end{equation*}
respectively.
$\boldsymbol{v}_{n,1}$ and $\boldsymbol{v}_{n,2}$ are unit vectors along $E_n$ and the line joining the centroids of $\Omega_0$ and $\Omega_{n}$, respectively. The quantity $(\partial_{\boldsymbol{v}}Q)_{n}$ denotes the corresponding cell-averaged directional derivative.
Each face neighbor contributes one cell average, two tangential components of the cell-averaged gradient, and four face-normal line-averaged derivatives to the present reconstruction.

On the uniform Cartesian mesh considered here, the cell-averaged gradients and line-averaged derivatives use the same face Gaussian-point values, with equal weights in the surface quadrature.
Their discrete definitions in Eqs.~\eqref{derivative} and \eqref{derivative-l} therefore yield
\begin{equation}\label{eq:cartesian_identity}
(\partial_\perp Q)_m=\frac{1}{4}\sum_{s=1}^{4}(\partial_l Q)_{m,s},\qquad m=1,\dots,6.
\end{equation}
Thus, the face-normal cell-averaged gradient is determined by these line-averaged derivatives and need not be supplied separately.
Its contribution to the least-squares objective is retained by appending a normal-gradient equation derived from the line-derivative equations, as described in Section~\ref{sec-regularized-recon}.
All required derivative inputs are supplied by the updates in Section~\ref{variable}.

\subsection{Regularized high-order reconstruction}\label{sec-regularized-recon}

Using the zero-mean basis of~\cite{CGKS-5}, we write the fourth-degree polynomial in the target cell $\Omega_0$ as
\begin{equation*}
P^4(\boldsymbol{x})=Q_0+\sum_{1\le|\boldsymbol{\alpha}|\le4}a_{\boldsymbol{\alpha}}p_{\boldsymbol{\alpha}}(\boldsymbol{x}),
\end{equation*}
where $\boldsymbol{\alpha}=(\alpha_1,\alpha_2,\alpha_3)$ is a multi-index with $|\boldsymbol{\alpha}|=\alpha_1+\alpha_2+\alpha_3$, and the zero-mean basis functions are defined in terms of the normalized local coordinates $(\delta x,\delta y,\delta z)=(\boldsymbol{x}-\boldsymbol{x}_0)/h$ around the cell centroid $\boldsymbol{x}_0$ as
\begin{equation*}
p_{\boldsymbol{\alpha}}(\boldsymbol{x})=
\frac{\delta x^{\alpha_1}\delta y^{\alpha_2}\delta z^{\alpha_3}}{\alpha_1!\alpha_2!\alpha_3!}
-\frac{1}{|\Omega_0|}\int_{\Omega_0}
\frac{\delta x^{\alpha_1}\delta y^{\alpha_2}\delta z^{\alpha_3}}{\alpha_1!\alpha_2!\alpha_3!}\,\mathrm{d}V.
\end{equation*}
This basis exactly preserves the target-cell average $Q_0$ and leaves 34 polynomial coefficients $\boldsymbol{a}\in\mathbb{R}^{34}$ to be determined.

Besides $Q_0$, the reconstruction uses six neighboring cell averages and 48 derivative data from $S^{\mathrm{data}-\mathrm{present}}$.
The corresponding reconstruction conditions are written as
\begingroup\allowdisplaybreaks[4]
\begin{align}
\frac{1}{|\Omega_{m}|}\int_{\Omega_{m}}P^4(\boldsymbol{x})\,\mathrm{d}V
&=Q_{m}, &&m=1,\dots,6,\notag\\
\frac{h}{|\Omega_{m}|}\int_{\Omega_{m}}\partial_{t_a}P^4\,\mathrm{d}V
&=h(\partial_{t_a}Q)_{m}, &&m=1,\dots,6,\;a=1,2,\notag\\
\frac{h}{|l_{0,s}|}\int_{l_{0,s}}\partial_l P^4\,\mathrm{d}l
&=h(\partial_l Q)_{0,s}, &&s=1,\dots,12,\notag\\
\frac{h}{|l_{m,s}|}\int_{l_{m,s}}\partial_l P^4\,\mathrm{d}l
&=h(\partial_l Q)_{m,s}, &&m=1,\dots,6,\;s=1,\dots,4,
\label{eq:ls_fit}\end{align}
\endgroup
where $h$ is the uniform Cartesian mesh spacing and $|l_{k,s}|$ denotes the length of segment $l_{k,s}$ introduced in Section~\ref{sec-recon-data}.
The cell-average equations in Eq.~\eqref{eq:ls_fit} are imposed as exact constraints, whereas the derivative equations are satisfied in the least-squares sense.

Although the six face-normal gradients are excluded from the primary inputs, we explicitly append their corresponding equations to the least-squares system so that all three components of each neighbor's cell-averaged gradient are weighted equally in the objective.
For each face neighbor, averaging the four line-derivative equations in the last group of Eq.~\eqref{eq:ls_fit} using Eq.~\eqref{eq:cartesian_identity} gives
\begin{equation*}
\frac{h}{|\Omega_m|}\int_{\Omega_m}\partial_\perp P^4\,\mathrm{d}V=h(\partial_\perp Q)_m,\qquad m=1,\dots,6.
\end{equation*}
Combining these six equations with the 48 derivative equations in Eq.~\eqref{eq:ls_fit} yields the least-squares system $\boldsymbol{A}\boldsymbol{a}=\boldsymbol{b}$, with $\boldsymbol{A}\in\mathbb{R}^{54\times34}$ and $\boldsymbol{b}\in\mathbb{R}^{54}$.
Because $\boldsymbol{b}$ depends solely on the 48 primary derivative inputs, these additional rows adjust the least-squares weights without introducing independent information.
Meanwhile, the six cell-average constraints in Eq.~\eqref{eq:ls_fit} are written in matrix form as $\boldsymbol{C}\boldsymbol{a}=\boldsymbol{c}$, where $\boldsymbol{C}\in\mathbb{R}^{6\times34}$ and $c_m=Q_m-Q_0$.

However, on this Cartesian stencil, the combined matrix $[\boldsymbol{C}^T,\boldsymbol{A}^T]^T$ is rank-deficient, with rank 31 rather than 34 and a three-dimensional null space spanned by the following three quartic polynomials,
\begin{equation*}
\phi_1(\boldsymbol{x})=q_2(\delta x)q_2(\delta y),\qquad
\phi_2(\boldsymbol{x})=q_2(\delta y)q_2(\delta z),\qquad
\phi_3(\boldsymbol{x})=q_2(\delta z)q_2(\delta x),
\end{equation*}
where $q_2(s)=s^2-1/12$.
Because $q_2(s)$ has zero cell mean and vanishes at the one-dimensional Gaussian quadrature nodes $s=\pm1/(2\sqrt{3})$, these polynomials contribute zero to all cell averages, tangential gradients, and face-normal line derivatives on the seven-cell stencil.
Consequently, adding any linear combination of them to the reconstruction leaves both the cell-average constraints $\boldsymbol{C}\boldsymbol{a}=\boldsymbol{c}$ and the least-squares system $\boldsymbol{A}\boldsymbol{a}=\boldsymbol{b}$ unchanged.

Rather than merely removing the three Cartesian null-space polynomials, we apply constrained weighted $\ell_2$ regularization to all 15 quartic coefficients.
Because the seven-cell face-neighbor stencil lacks edge neighbors, other quartic terms remain weakly constrained and can couple with the null space on distorted meshes, making the reduced system ill-conditioned.
Penalizing all 15 quartic coefficients simultaneously ensures uniqueness, improves conditioning, and preserves symmetry across the quartic subspace:
\begin{equation}\label{eq:tikhonov}
\begin{aligned}
&\min_{\boldsymbol{C}\boldsymbol{a}=\boldsymbol{c}}
\left\{\|\boldsymbol{A}\boldsymbol{a}-\boldsymbol{b}\|_2^2
+\lambda_r^2\boldsymbol{a}^T\boldsymbol{D}\boldsymbol{a}\right\},\\
&D_{\boldsymbol{\alpha}\boldsymbol{\alpha}}=
\begin{cases}
0, & 1\le|\boldsymbol{\alpha}|\le3,\\
(\alpha_1!\alpha_2!\alpha_3!)^{-2}, & |\boldsymbol{\alpha}|=4,
\end{cases}
\end{aligned}
\end{equation}
where $\boldsymbol{D}\in\mathbb{R}^{34\times34}$ is a diagonal weighting matrix, and $\lambda_r$ is a dimensionless parameter controlling the regularization strength relative to the derivative fit (fixed at $\lambda_r=1$ throughout this work).
Ordering the 19 linear-to-cubic coefficients before the 15 quartic ones, we factor $\boldsymbol{D}=\boldsymbol{L}^T\boldsymbol{L}$ with $\boldsymbol{L}=[\boldsymbol{0}_{15\times19},\,\boldsymbol{W}]$, where $\boldsymbol{W}\in\mathbb{R}^{15\times15}$ is diagonal with $W_{\boldsymbol{\alpha}\boldsymbol{\alpha}}=(\alpha_1!\alpha_2!\alpha_3!)^{-1}$ for $|\boldsymbol{\alpha}|=4$.
Equation~\eqref{eq:tikhonov} is then equivalently written as
\begin{equation*}
\min_{\boldsymbol{C}\boldsymbol{a}=\boldsymbol{c}}
\left\|
\begin{pmatrix}
\boldsymbol{A}\\ \lambda_r\boldsymbol{L}
\end{pmatrix}\boldsymbol{a}
-\begin{pmatrix}
\boldsymbol{b}\\ \boldsymbol{0}
\end{pmatrix}
\right\|_2^2.
\end{equation*}
In this block-matrix form, the upper block fits the derivative data, while the lower block gently biases the 15 weighted quartic coefficients toward zero without introducing additional flow data or exact constraints.

To solve the constrained minimization problem~\eqref{eq:tikhonov}, we introduce a vector of scaled Lagrange multipliers $\boldsymbol{\zeta}\in\mathbb{R}^6$ to enforce the cell-average constraints, yielding the $40\times40$ linear system
\begin{equation}\label{eq:kkt_system}
\begin{pmatrix}
\boldsymbol{A}^T\boldsymbol{A}+\lambda_r^2\boldsymbol{D}&\boldsymbol{C}^T\\
\boldsymbol{C}&\boldsymbol{0}
\end{pmatrix}
\begin{pmatrix}\boldsymbol{a}\\\boldsymbol{\zeta}\end{pmatrix}
=\begin{pmatrix}\boldsymbol{A}^T\boldsymbol{b}\\\boldsymbol{c}\end{pmatrix}.
\end{equation}
To verify that the system matrix in Eq.~\eqref{eq:kkt_system} is invertible for any $\lambda_r>0$, we examine its homogeneous system for $\boldsymbol{v}\in\mathbb{R}^{34}$ and $\boldsymbol{w}\in\mathbb{R}^6$,
\begin{equation*}
(\boldsymbol{A}^T\boldsymbol{A}+\lambda_r^2\boldsymbol{D})\boldsymbol{v}
+\boldsymbol{C}^T\boldsymbol{w}=\boldsymbol{0},
\qquad \boldsymbol{C}\boldsymbol{v}=\boldsymbol{0}.
\end{equation*}
Left-multiplying the first equation by $\boldsymbol{v}^T$ and using $\boldsymbol{C}\boldsymbol{v}=\boldsymbol{0}$ yields $\|\boldsymbol{A}\boldsymbol{v}\|_2^2+\lambda_r^2\|\boldsymbol{L}\boldsymbol{v}\|_2^2=0$, which implies $\boldsymbol{A}\boldsymbol{v}=\boldsymbol{0}$ and $\boldsymbol{L}\boldsymbol{v}=\boldsymbol{0}$.
Since $\boldsymbol{L}=[\boldsymbol{0}_{15\times19},\,\boldsymbol{W}]$ with nonsingular $\boldsymbol{W}$, the condition $\boldsymbol{L}\boldsymbol{v}=\boldsymbol{0}$ immediately sets all 15 quartic components of $\boldsymbol{v}$ to zero.
Because the first 19 columns of $[\boldsymbol{C}^T,\boldsymbol{A}^T]^T$ (corresponding to the linear-to-cubic basis functions) have full column rank, the conditions $\boldsymbol{A}\boldsymbol{v}=\boldsymbol{0}$ and $\boldsymbol{C}\boldsymbol{v}=\boldsymbol{0}$ then force the remaining 19 components to vanish, giving $\boldsymbol{v}=\boldsymbol{0}$.
Substituting $\boldsymbol{v}=\boldsymbol{0}$ back into the first equation leaves $\boldsymbol{C}^T\boldsymbol{w}=\boldsymbol{0}$, which implies $\boldsymbol{w}=\boldsymbol{0}$ by the linear independence of the six rows of $\boldsymbol{C}$.
Thus, the homogeneous system admits only the trivial solution, confirming that the matrix in Eq.~\eqref{eq:kkt_system} is nonsingular.

For any cubic polynomial, the exact coefficients satisfy both the cell-average constraints and the derivative equations while incurring zero regularization penalty.
By the uniqueness of the solution to Eq.~\eqref{eq:kkt_system}, the reconstruction therefore reproduces cubic polynomials exactly.
For general quartic polynomials, however, the regularization penalty alters the quartic coefficients, meaning that retaining fourth-degree basis functions does not by itself guarantee formal fifth-order accuracy.
The actual convergence order of the coupled scheme is assessed numerically in Section~\ref{sec-accuracy}.

On a uniform Cartesian mesh, the system matrix in Eq.~\eqref{eq:kkt_system} is independent of the flow state and is inverted once during preprocessing.
This yields fixed linear operators mapping the 54 stencil inputs (six cell-average differences and 48 primary derivative values) directly to the reconstructed interface values, gradients, and polynomial coefficients required for the smoothness indicators in Section~\ref{sec-recon-nonlinear}.

\subsection{Nonlinear reconstruction with GENO}\label{sec-recon-nonlinear}

For flows with discontinuities, both \CGKSfive\ and the present scheme employ the same generalized ENO (GENO) procedure~\cite{GENO} to form a nonlinear combination of $P^4(\boldsymbol{x})$ and six directional linear polynomials $P_m^1(\boldsymbol{x})=Q_0+\sum_{|\boldsymbol{\alpha}|=1}b_{\boldsymbol{\alpha}}^m p_{\boldsymbol{\alpha}}(\boldsymbol{x})$ ($m=1,\dots,6$).
Each $P_m^1$ is constructed on $\{\Omega_0,\Omega_{m}\}$ using the constrained least-squares procedure in Ref.~\cite{YangWM2026}.
The reconstruction polynomial is
\begin{equation*}
P(\boldsymbol{x})=\chi P^4(\boldsymbol{x})+(1-\chi)\sum_{m=1}^{6}\omega_m P_m^1(\boldsymbol{x}).
\end{equation*}
where $\chi$ is the nonlinear GENO weight controlling the relative contributions of the high-order polynomial and the weighted linear reconstruction.
Both the point values $P(\boldsymbol{x}_G)$ and gradients $\nabla P(\boldsymbol{x}_G)$ at the interface Gaussian points are evaluated from this polynomial.

Within the GENO framework~\cite{GENO}, the weights are evaluated from the coefficient-based smoothness indicators
\begin{equation*}
IS_m=\sum_{|\boldsymbol{\alpha}|=1}(b_{\boldsymbol{\alpha}}^m)^2,
\qquad
\beta_j=\sum_{1\le|\boldsymbol{\alpha}|\le j}a_{\boldsymbol{\alpha}}^2,
\quad j=1,2,3.
\end{equation*}
The normalized weights of the linear candidates are
\begin{equation*}
\omega_m=\frac{(IS_m+\epsilon_{\mathrm G})^{-5}}
{\displaystyle\sum_{k=1}^{6}(IS_k+\epsilon_{\mathrm G})^{-5}},
\qquad m=1,\dots,6.
\end{equation*}
To define the path weight, introduce
\begin{equation*}
\mathcal{T}_{\mathrm G}=|\beta_3-\beta_2|
+\sum_{m=1}^{6}(\beta_3-IS_m)^2.
\end{equation*}
The intermediate weights and the resulting path weight are
\begin{equation}\label{eq:geno-path-weight}
\begin{aligned}
w_{\mathrm H}&=1+\left(\frac{\mathcal{T}_{\mathrm G}}{\beta_3+\epsilon_{\mathrm G}}\right)^{r_\chi},
& w_{\mathrm L}&=1+\left(\frac{\mathcal{T}_{\mathrm G}}{\beta_1+\epsilon_{\mathrm G}}\right)^{r_\chi},\\
\theta&=\frac{2w_{\mathrm H}}{w_{\mathrm H}+w_{\mathrm L}},
& \chi&=\frac{\tanh(C_\chi\theta)}{\tanh(C_\chi)}.
\end{aligned}
\end{equation}
Since $\beta_3\ge\beta_1$, these definitions give $0\le\theta\le1$ and $0\le\chi\le1$.
The default path-weight exponent is $r_\chi=2$.
The small parameter $\epsilon_{\mathrm G}=10^{-15}$ is fixed throughout. The default hyperbolic-tangent coefficient is $C_\chi=20$ unless stated otherwise.

\subsection{Geometric corrections on non-orthogonal meshes}\label{sec-recon-geometry}

\begin{figure}[!htb]
\centering
\includegraphics[width=\textwidth]{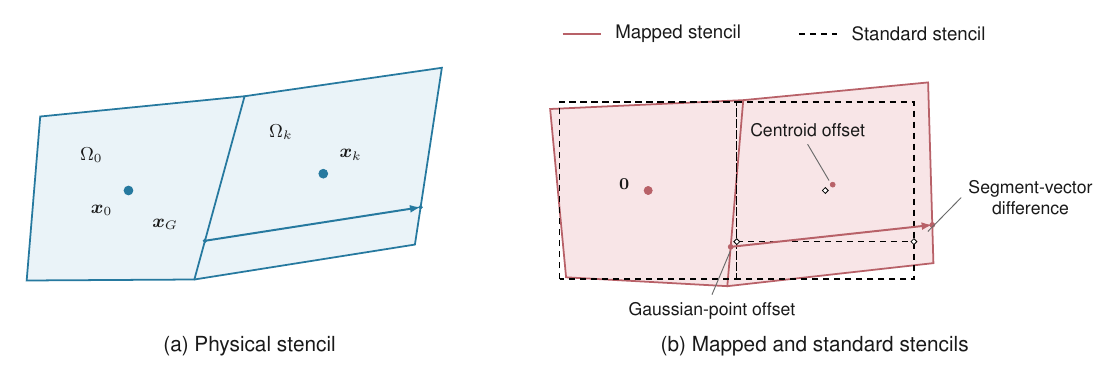}
\caption{Two-dimensional illustration of the residual geometric discrepancies after the local affine mapping. (a) Physical target cell and one face neighbor. (b) Mapped stencil (red solid lines) and standard Cartesian stencil (black dashed lines). The centroid offset, segment-vector difference, and Gaussian-point offset motivate the corrections in Eqs.~\eqref{recon-mean-shift}--\eqref{recon-point-shift}.}
\label{fig-recon-geometry}
\end{figure}

To apply the uniform-mesh reconstruction operators on non-orthogonal meshes, we build on the local coordinate transformation of~\cite{CGKS-5}.
With $\boldsymbol{x}_0$ denoting the volume centroid of the target cell $\Omega_0$, we define
\begin{equation*}
\boldsymbol{x}=\boldsymbol{x}_0+\boldsymbol{J}_0\boldsymbol{\eta},
\qquad (\nabla Q)'_k=\boldsymbol{J}_0^T(\nabla Q)_k,
\end{equation*}
where $\boldsymbol{J}_0$ is the Jacobian matrix of the eight-node trilinear geometric mapping evaluated at the parametric center of $\Omega_0$.
The matrix $\boldsymbol{J}_0$ is held constant across the entire stencil, and primes denote gradients with respect to the local coordinates $\boldsymbol{\eta}$.
While this affine mapping accounts for uniform scaling, rotation, and shear, spatially varying mesh distortion leaves residual geometric discrepancies between the mapped stencil and the standard Cartesian stencil in the cell centroids, segment vectors, and Gaussian-point locations, as illustrated in Fig.~\ref{fig-recon-geometry}.
Neglecting these discrepancies when applying the standard reconstruction operators introduces errors even for a linear field.

To compensate for these discrepancies, we introduce two input corrections for cell averages and scaled line derivatives, together with an output correction for reconstructed values at Gaussian points.
These first-order corrections are applied to both \CGKSfive\ and the present seven-cell scheme.

Throughout this section, a hat denotes geometric quantities on the standard Cartesian stencil.
For cell $\Omega_k$ with physical volume centroid $\boldsymbol{x}_k$, the mapped centroid in local coordinates is $\boldsymbol{\eta}_k=\boldsymbol{J}_0^{-1}(\boldsymbol{x}_k-\boldsymbol{x}_0)$, whereas its centroid on the standard stencil is $\widehat{\boldsymbol{\eta}}_k$.
Subtracting the first-order contribution of the centroid offset $\boldsymbol{\eta}_k-\widehat{\boldsymbol{\eta}}_k$ yields the corrected cell-average input
\begin{equation}\label{recon-mean-shift}
\widetilde Q_k=Q_k-(\nabla Q)'_k\cdot
(\boldsymbol{\eta}_k-\widehat{\boldsymbol{\eta}}_k).
\end{equation}
Similarly, for the line-averaged derivative $(\partial_l Q)_{k,s}$ defined in Section~\ref{variable}, let $|l_{k,s}|=|\boldsymbol{x}_{k,s}^{+}-\boldsymbol{x}_{k,s}^{-}|$ denote the physical segment length between the paired face Gaussian points, and let
\begin{equation*}
\boldsymbol{\ell}_{k,s}=\boldsymbol{J}_0^{-1}
(\boldsymbol{x}_{k,s}^{+}-\boldsymbol{x}_{k,s}^{-})
\end{equation*}
be the mapped segment vector, with its standard-stencil counterpart denoted by $\widehat{\boldsymbol{\ell}}_s$.
Using the same transformed cell-averaged gradient $(\nabla Q)'_k$, we subtract the first-order contribution of $\boldsymbol{\ell}_{k,s}-\widehat{\boldsymbol{\ell}}_s$ to obtain the corrected scaled line derivative
\begin{equation}\label{recon-line-shift}
|l_{k,s}|\widetilde{(\partial_l Q)}_{k,s}
=|l_{k,s}|(\partial_l Q)_{k,s}-(\nabla Q)'_k\cdot
(\boldsymbol{\ell}_{k,s}-\widehat{\boldsymbol{\ell}}_s).
\end{equation}
The corrected inputs $\widetilde Q_k$ and $|l_{k,s}|\,\widetilde{(\partial_l Q)}_{k,s}$ are used to construct the high-order and linear candidate polynomials, from whose coefficients the smoothness indicators and GENO weights are then evaluated.

With these corrected inputs, let $P(\boldsymbol{\eta})$ denote the resulting local reconstruction polynomial (including the GENO combination when applied).
The fixed operators still evaluate $P$ and its gradient at the standard Gaussian point $\widehat{\boldsymbol{\eta}}_G$, whereas the physical point $\boldsymbol{x}_G$ maps to $\boldsymbol{\eta}_G=\boldsymbol{J}_0^{-1}(\boldsymbol{x}_G-\boldsymbol{x}_0)$.
To approximate $P(\boldsymbol{\eta}_G)$, we apply a first-order Taylor correction to the point value while retaining the gradient at $\widehat{\boldsymbol{\eta}}_G$ and transforming it back to physical coordinates:
\begin{equation}\label{recon-point-shift}
\begin{aligned}
Q_G&=P(\widehat{\boldsymbol{\eta}}_G)
+\nabla_{\boldsymbol{\eta}}P(\widehat{\boldsymbol{\eta}}_G)\cdot
(\boldsymbol{\eta}_G-\widehat{\boldsymbol{\eta}}_G),\\
(\nabla Q)_G&=\boldsymbol{J}_0^{-T}\nabla_{\boldsymbol{\eta}}P(\widehat{\boldsymbol{\eta}}_G).
\end{aligned}
\end{equation}

The geometric corrections are applied solely within the spatial reconstruction and do not modify the physical cell averages $Q_k$.
Time integration advances $Q_k$ using shared face fluxes and physical cell volumes, thereby preserving finite-volume conservation.

\section{Numerical tests}\label{sec-tests}

The numerical tests assess the accuracy, resolution, and robustness of the present scheme in comparison with \CGKSfive~\cite{CGKS-5}; the present scheme is labeled ``Present'' in all figures and tables.
For each test, both schemes share the same gas-kinetic flux evaluation, temporal integration, and derivative updates, differing only in their spatial reconstruction.
Large-scale three-dimensional simulations are performed on NVIDIA RTX 5880 Ada Generation GPUs using a shared hybrid CUDA--MPI framework, with one MPI rank bound to one GPU per subdomain.
The linear high-order reconstruction is used for the accuracy test, long-time density-wave propagation, and subsonic Taylor--Green vortex flow, whereas the nonlinear GENO reconstruction is employed for the remaining shock-containing cases.

Unless otherwise stated, the specific heat ratio is $\gamma=1.4$, and the physical time step is determined by the Courant--Friedrichs--Lewy (CFL) condition with $\mathrm{CFL}\ge0.4$ throughout this work.
The physical collision time $\tau_p$ and numerical relaxation time $\tau_n$ are defined as
\begin{equation*}
\tau_p=
\begin{cases}
0, & \text{for inviscid flows},\\
\mu/p, & \text{for viscous flows},
\end{cases}
\qquad
\tau_n=\tau_p+C\frac{|p_l-p_r|}{p_l+p_r}\Delta t,
\end{equation*}
where $\mu$ and $p$ are the dynamic viscosity and pressure at the cell interface, $p_l$ and $p_r$ denote the reconstructed pressures on the left and right sides of the interface, and $C=20$.
In smooth viscous regions, the pressure-jump contribution becomes negligible, so $\tau_n$ approaches $\tau_p=\mu/p$.

\subsection{Accuracy test}\label{sec-accuracy}

Density-wave advection is used to examine convergence on uniform Cartesian meshes and the effect of geometric corrections on distorted meshes.
All cases are computed on $[0,2]^3$ with periodic boundary conditions in all directions.
Both schemes use the smooth inviscid gas-kinetic solver and advance to $t=2$, shortening the final time step as needed.

For the diagonal wave, the initial condition is
\begin{equation*}
\rho_0(x,y,z)=1+0.2\sin(\pi(x+y+z)),\qquad p_0=1,\qquad \boldsymbol{U}_0=(1,1,1)^T.
\end{equation*}
The exact density is $\rho(x,y,z,t)=1+0.2\sin(\pi(x+y+z-3t))$.
For axial propagation, the initial condition is
\begin{equation*}
\rho_0(x,y,z)=1+0.2\sin(\pi x),\qquad p_0=1,\qquad \boldsymbol{U}_0=(1,0,0)^T.
\end{equation*}
The exact density is $\rho(x,y,z,t)=1+0.2\sin(\pi(x-t))$.
The pressure and velocity remain constant in both cases.
The uniform-mesh study uses Cartesian meshes with $N^3$ cells, $N=10,20,40,80$, and cell size $h=2/N$.

\begingroup
\setlength{\intextsep}{6pt plus 1pt minus 1pt}
\setlength{\textfloatsep}{6pt plus 1pt minus 1pt}
\begin{figure}[!htb]
\centering
\subfigure[Diagonal wave.]{\includegraphics[width=0.485\textwidth,trim={0bp 7bp 0bp 42bp},clip]{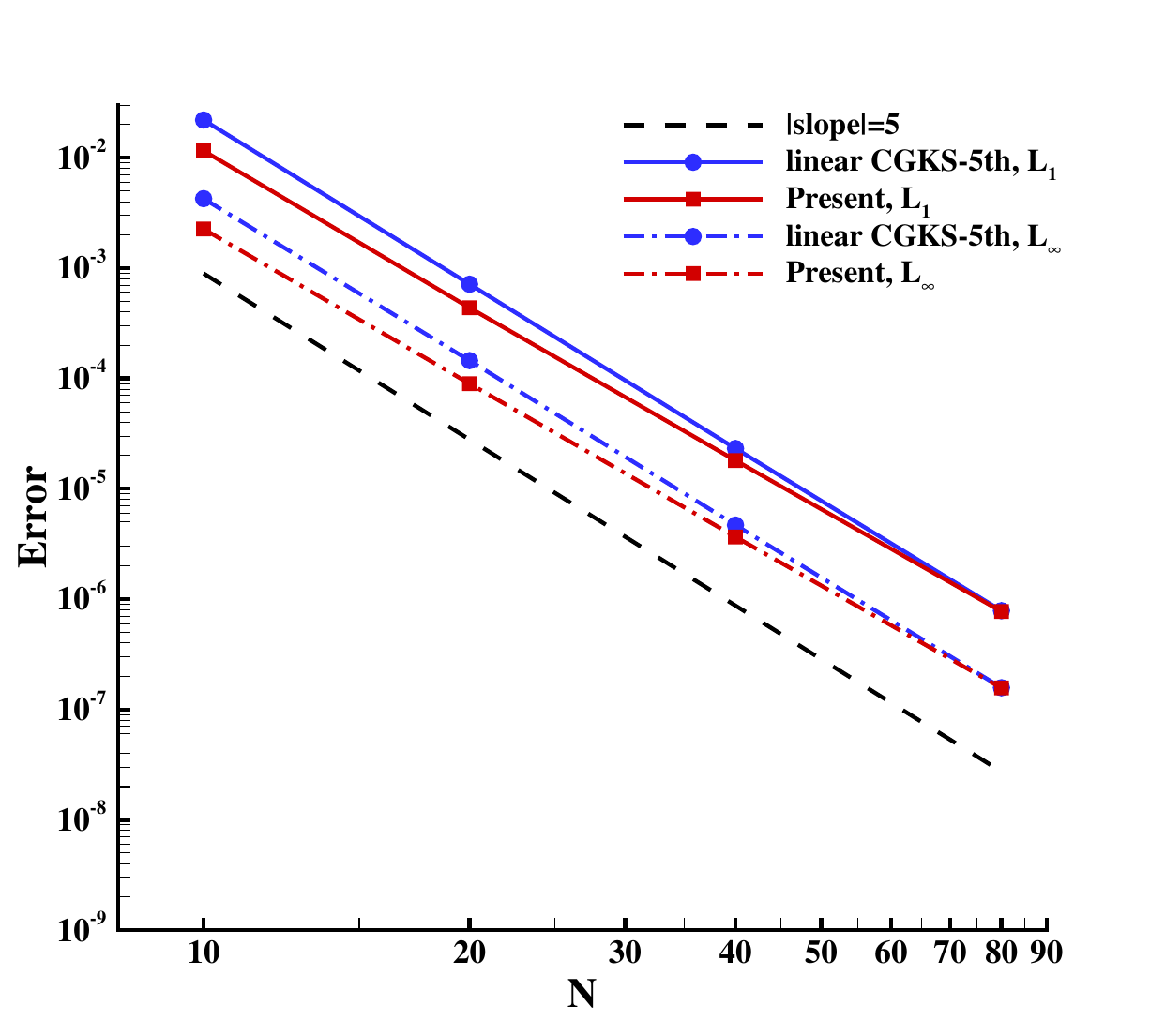}\label{accu-diag-plot}}\hfill
\subfigure[Axial wave.]{\includegraphics[width=0.485\textwidth,trim={0bp 7bp 0bp 42bp},clip]{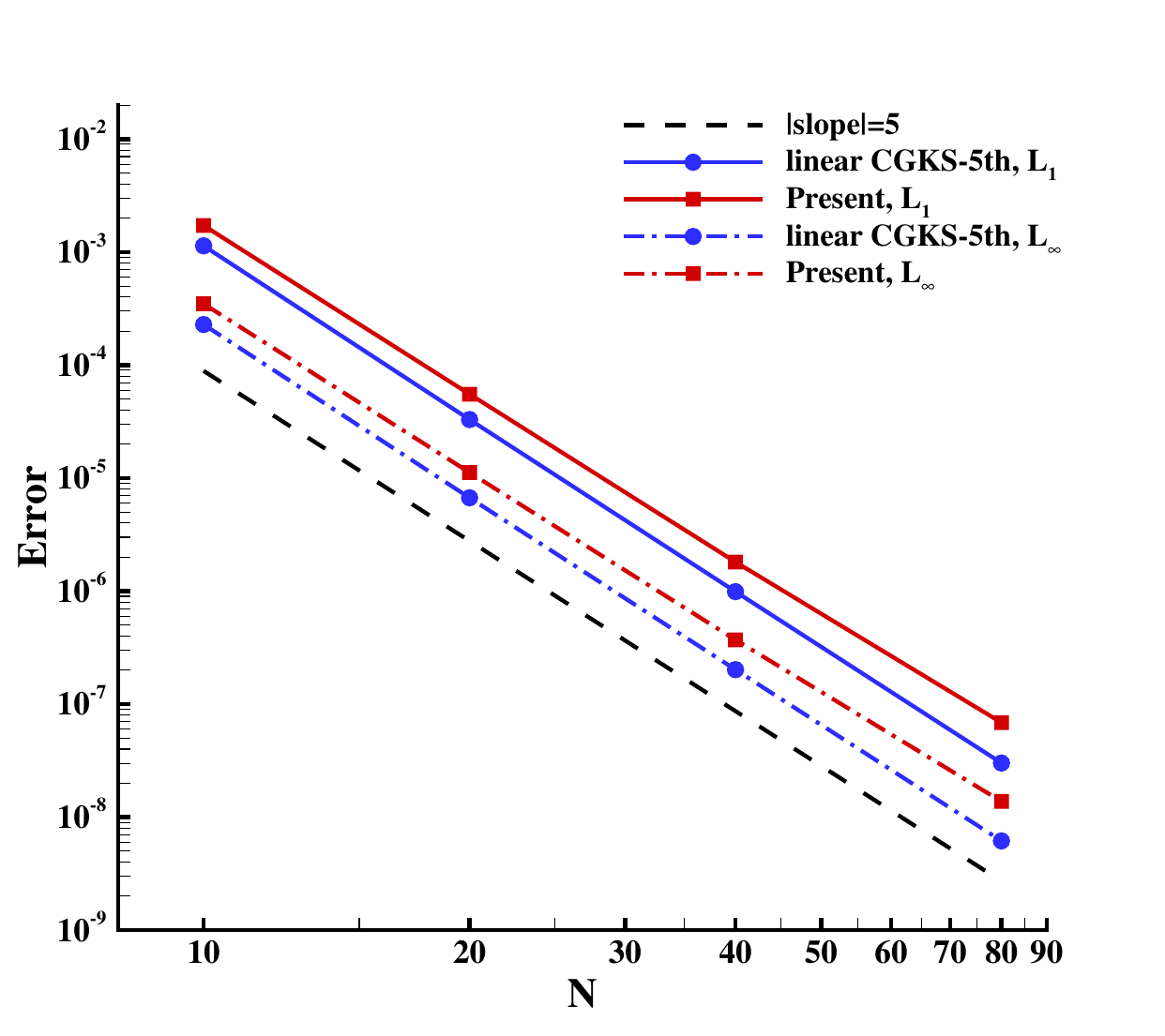}\label{accu-axial-plot}}
\caption{Cell-averaged density errors at $t=2$ for the linear versions of \CGKSfive\ and the present scheme on uniform $N^3$ meshes. The dashed lines indicate $N^{-5}$ scaling.}
\label{accu-convergence}
\end{figure}
\endgroup

Figure~\ref{accu-convergence} shows high-order convergence of both schemes, with \CGKSfive\ exhibiting approximately fifth-order rates for both waves.
For diagonal propagation, the present scheme gives smaller errors, with observed $L_1$ orders of $4.73$, $4.60$ and $4.54$.
The errors of the two schemes become similar on the finest mesh.
For axial propagation, the present scheme gives larger errors, with observed $L_1$ orders of $4.96$, $4.93$ and $4.72$.
The $L_\infty$ errors follow similar trends.

To isolate the effect of the geometric corrections, we repeat the diagonal-wave test with \CGKSfive\ on non-orthogonal meshes with $N^3$ cells, $N=10,20,40,80$.
These meshes are generated by the coordinate transformation
\begin{equation*}
\left\{
\begin{aligned}
x&=\xi+\tfrac{a}{\pi}\sin(\pi\xi)\sin(\pi\eta),\\
y&=\eta+\tfrac{a}{\pi}\sin(\pi\xi)\sin(\pi\eta),\\
z&=\zeta,
\end{aligned}
\right.
\end{equation*}
where $(\xi,\eta,\zeta)\in[0,2]^3$ and $a=0.05$.
The uncorrected variant follows the geometric treatment of~\cite{CGKS-5}, while the corrected variant applies the three corrections in Section~\ref{sec-recon-geometry}.
Table~\ref{tab-geometry-cgks5} shows that the uncorrected variant approaches second-order convergence, whereas the corrected variant achieves observed orders of $4.28$--$4.58$ over these refinements.
On the $80^3$ mesh, the corrections reduce the $L_\infty$ error by a factor of approximately $92$, demonstrating the benefit of compensating the residual geometric discrepancies in the mapped stencil.

\begin{table}[!htbp]
\centering
\caption{$L_\infty$ density errors and observed orders for \CGKSfive\ in the diagonal-wave test on distorted $N^3$ meshes at $t=2$, with $a=0.05$.}
\label{tab-geometry-cgks5}
\small
\setlength{\tabcolsep}{10pt}
\begin{tabular}{crrrr}
\toprule
\multirow{2}{*}{$N$} & \multicolumn{2}{c}{Without correction} & \multicolumn{2}{c}{With correction} \\
\cmidrule(lr){2-3}\cmidrule(lr){4-5}
 & $L_\infty$ error & Order & $L_\infty$ error & Order \\
\midrule
$10$ & $6.55795\times10^{-3}$ & -- & $5.23024\times10^{-3}$ & -- \\
$20$ & $7.85085\times10^{-4}$ & $3.062$ & $2.23639\times10^{-4}$ & $4.548$ \\
$40$ & $1.71040\times10^{-4}$ & $2.199$ & $9.33188\times10^{-6}$ & $4.583$ \\
$80$ & $4.39494\times10^{-5}$ & $1.960$ & $4.79150\times10^{-7}$ & $4.284$ \\
\bottomrule
\end{tabular}
\end{table}

\subsection{Long-time propagation of density waves}\label{sec-stability}

To assess the accumulated numerical dissipation and phase errors, we consider the long-time advection of small-amplitude density waves.
On the periodic domain $[0,2]^3$, the exact solution is
\begin{equation*}
\rho(\boldsymbol{x},t)=1+\varepsilon\sin\!\left[\pi\boldsymbol{k}\cdot(\boldsymbol{x}-\boldsymbol{U}_0t)\right],
\qquad p=1,\qquad \boldsymbol{U}=\boldsymbol{U}_0=(1,1,1),
\end{equation*}
where $\varepsilon=10^{-4}$ is the density-perturbation amplitude, as used in the acoustic-wave tests~\cite{Chang2013}.
The integer mode vectors are $\boldsymbol{k}=(m,0,0)$ for axial waves and $\boldsymbol{k}=(m,m,m)$ for body-diagonal waves, with $m=1$ and $4$.
Both schemes use linear reconstruction on a uniform Cartesian mesh with $N^3$ cells, where $N=32$ and $h=2/N$.
The computations are advanced to $t=20$.
The wave period is $T_{\mathrm{wave}}=2/|\boldsymbol{k}\cdot\boldsymbol{U}_0|$.
Thus, the final time corresponds to $10$ and $40$ periods for the axial waves with $m=1$ and $4$, respectively, and to $30$ and $120$ periods for the corresponding body-diagonal waves.

The exact cell-averaged density perturbation has the amplitude
\begin{equation*}
A_0=\varepsilon\prod_{d=1}^3\operatorname{sinc}\!\left(\frac{\pi k_dh}{2}\right),
\qquad
\operatorname{sinc}(z)=\frac{\sin z}{z},\qquad \operatorname{sinc}(0)=1,
\end{equation*}
where $k_d$ is the $d$-th component of $\boldsymbol{k}$.
To evaluate the amplitude decay and phase shift separately, the numerical cell-averaged density perturbation is projected onto the prescribed sine and cosine modes.
The fitted mode is written as
\begin{equation*}
A\sin(\theta_i+\phi),\qquad
\theta_i=\pi\boldsymbol{k}\cdot(\boldsymbol{x}_i-\boldsymbol{U}_0t),
\end{equation*}
where $\boldsymbol{x}_i$ is the cell center, $A$ is the fitted amplitude, and $\phi$ is the signed phase error relative to the exact wave, wrapped to $[-\pi,\pi]$.
The amplitude ratio is defined as $r=A/A_0$.

\begin{table}[!htbp]
\centering
\small
\setlength{\tabcolsep}{7pt}
\begin{tabular}{llrrr}
\toprule
Wave & Scheme & $100r$ (\%) & $\phi$ (rad) & $L_2$ error \\
\midrule
Axial, $m=1$ & \CGKSfive & 99.9971 & $1.672\times10^{-6}$ & $2.910\times10^{-5}$ \\
 & Present & 99.9949 & $-1.031\times10^{-5}$ & $5.172\times10^{-5}$ \\
\midrule
Axial, $m=4$ & \CGKSfive & 88.5078 & $2.226\times10^{-2}$ & $1.168\times10^{-1}$ \\
 & Present & 82.3160 & $7.103\times10^{-2}$ & $1.882\times10^{-1}$ \\
\midrule
Body-diagonal, $m=1$ & \CGKSfive & 99.9331 & $1.531\times10^{-4}$ & $6.865\times10^{-4}$ \\
 & Present & 99.9941 & $4.920\times10^{-4}$ & $4.956\times10^{-4}$ \\
\midrule
Body-diagonal, $m=4$ & \CGKSfive & 11.1251 & $7.046\times10^{-1}$ & $9.181\times10^{-1}$ \\
 & Present & 55.9902 & $7.223\times10^{-1}$ & $6.880\times10^{-1}$ \\
\bottomrule
\end{tabular}
\caption{Long-time density-wave propagation. Retained amplitudes $100r$ (\%), signed phase errors $\phi$ and relative $L_2$ errors of the density perturbation obtained by the linear versions of \CGKSfive\ and the present scheme at $t=20$ on the $32^3$ mesh.}
\label{tab-stability-wave}
\end{table}

Table~\ref{tab-stability-wave} summarizes the amplitude ratios, phase errors and relative $L_2$ errors at $t=20$.
For $m=1$, both schemes exhibit little amplitude decay or phase error.
\CGKSfive\ gives smaller errors for the axial wave.
For the body-diagonal wave, the present scheme preserves the amplitude more closely and gives a smaller $L_2$ error, although its absolute phase error is larger.

The shorter waves with $m=4$ exhibit greater amplitude decay on the same mesh.
For the axial wave, \CGKSfive\ gives less amplitude decay, a smaller absolute phase error and a smaller $L_2$ error.
For the body-diagonal wave, the present scheme retains approximately $56\%$ of the initial amplitude, compared with $11\%$ for \CGKSfive.
The corresponding phase errors are comparable, at $0.722$ and $0.705$ rad, respectively.
The smaller relative $L_2$ error of the present scheme therefore mainly reflects its better amplitude preservation.
\FloatBarrier

\newcommand{\TGVSubQFigure}{%
\begin{figure}[tb]
\centering
\subfigure[$t=10$.]{\includegraphics[width=0.485\textwidth,trim={0bp 47bp 0bp 50bp},clip]{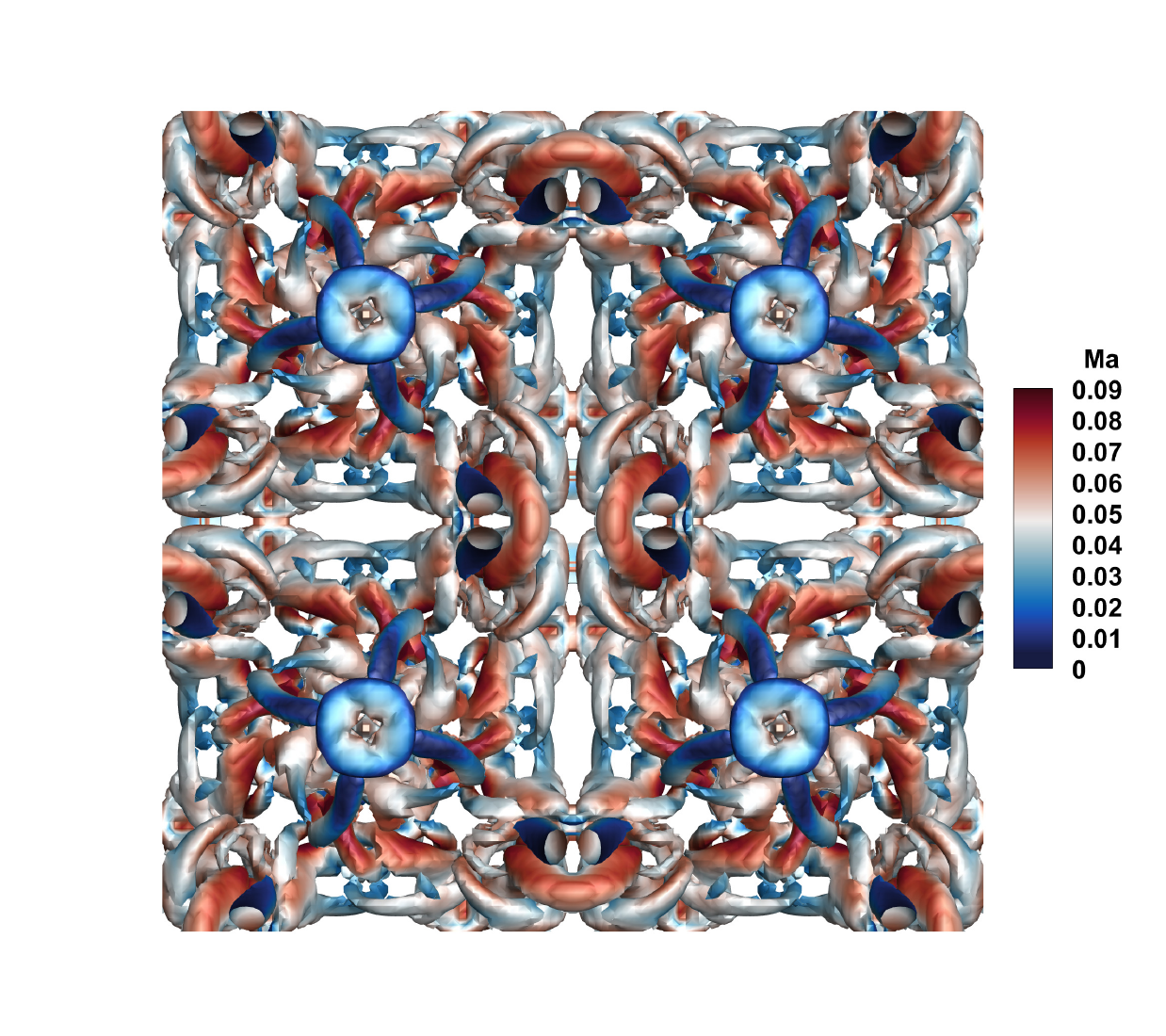}\label{TGV-Q-t10}}\hfill
\subfigure[$t=20$.]{\includegraphics[width=0.485\textwidth,trim={0bp 47bp 0bp 50bp},clip]{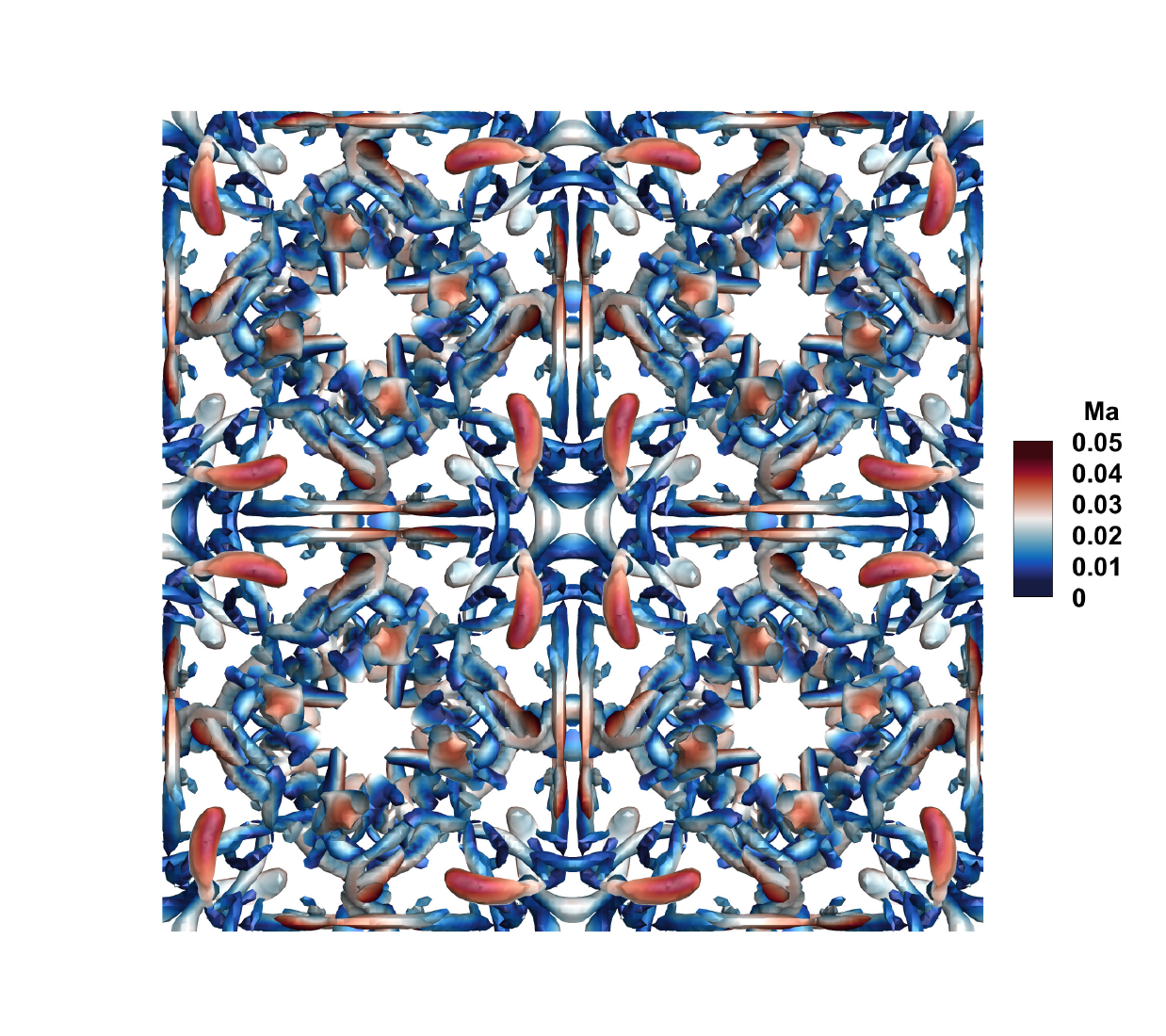}\label{TGV-Q-t20}}
\caption{Subsonic Taylor--Green vortex flow. Iso-surfaces of the Q-criterion ($Q=1.2$), colored by the Mach number, obtained with the linear version of the present scheme on the orthogonal $128^3$ mesh at $Ma_{\infty}=0.1$ and $Re=1600$.}
\label{TGV-Q}
\end{figure}
}

\newcommand{\TGVSubCurvesFigure}{%
\begin{figure}[tb]
\centering
\subfigure[Kinetic energy.]{\includegraphics[width=0.485\textwidth,trim={0bp 7bp 0bp 42bp},clip]{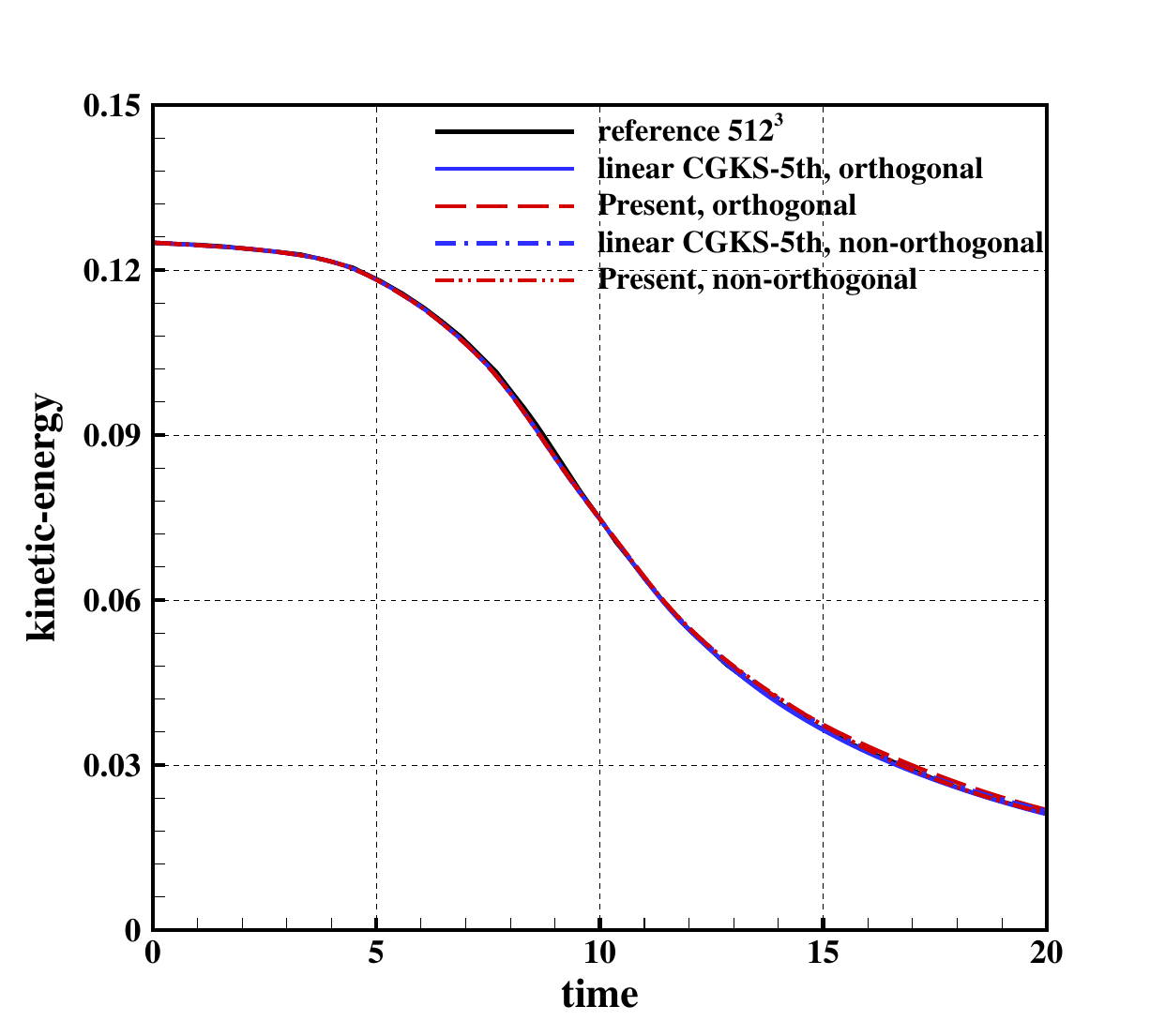}\label{TGV-EK-plot}}\hfill
\subfigure[Enstrophy.]{\includegraphics[width=0.485\textwidth,trim={0bp 7bp 0bp 42bp},clip]{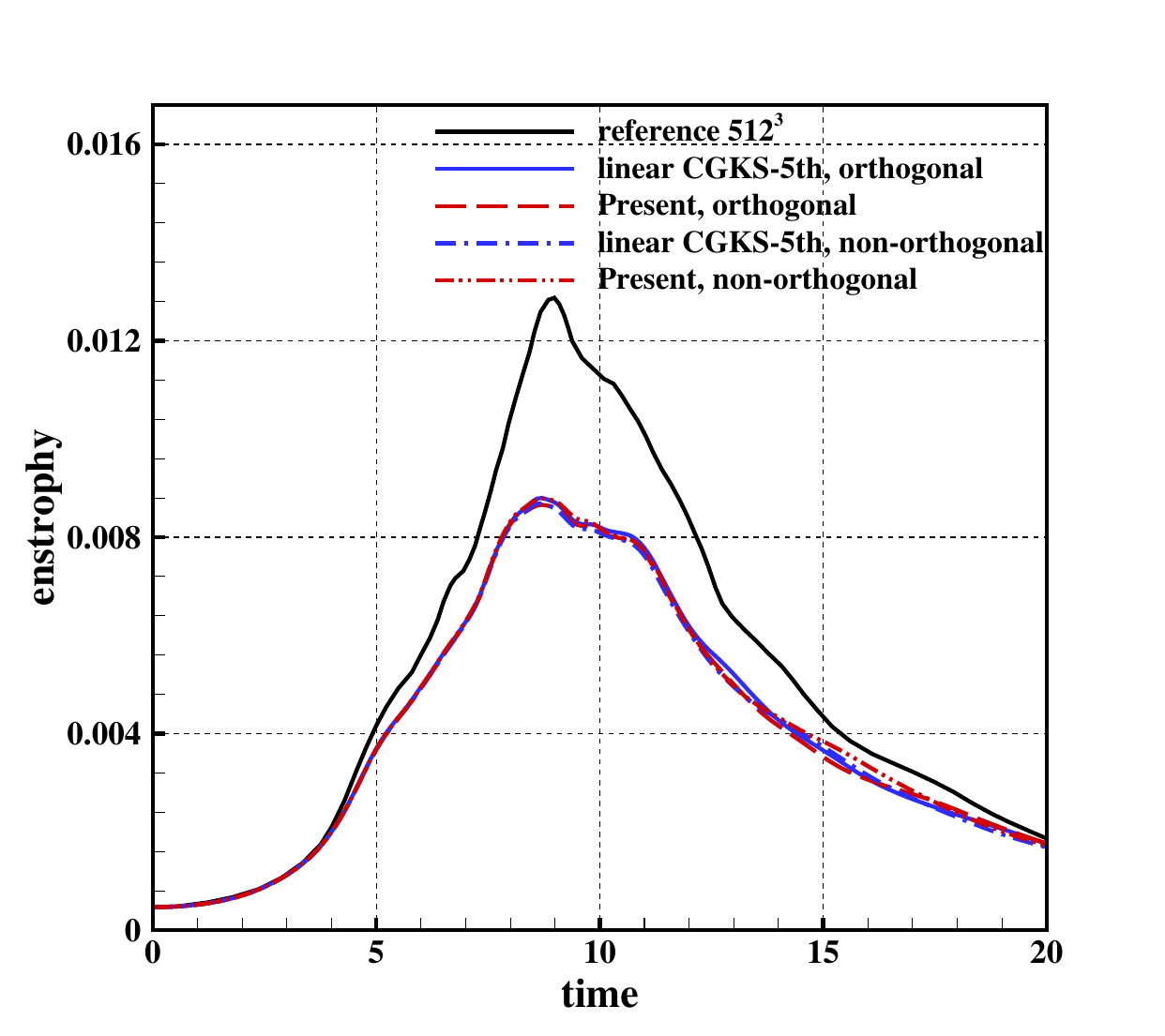}\label{TGV-ENST-plot}}
\caption{Subsonic Taylor--Green vortex flow. Time histories of kinetic energy $E_k$ and enstrophy $\epsilon^S$ obtained by the linear versions of \CGKSfive\ and the present scheme on orthogonal and non-orthogonal $128^3$ meshes at $Ma_{\infty}=0.1$ and $Re=1600$.}
\label{TGV-curves}
\end{figure}
}

\newcommand{\TGVSubSpectrumFigure}{%
\begin{figure}[tb]
\centering
\subfigure[$t=10$.]{\includegraphics[width=0.485\textwidth,trim={0bp 7bp 0bp 42bp},clip]{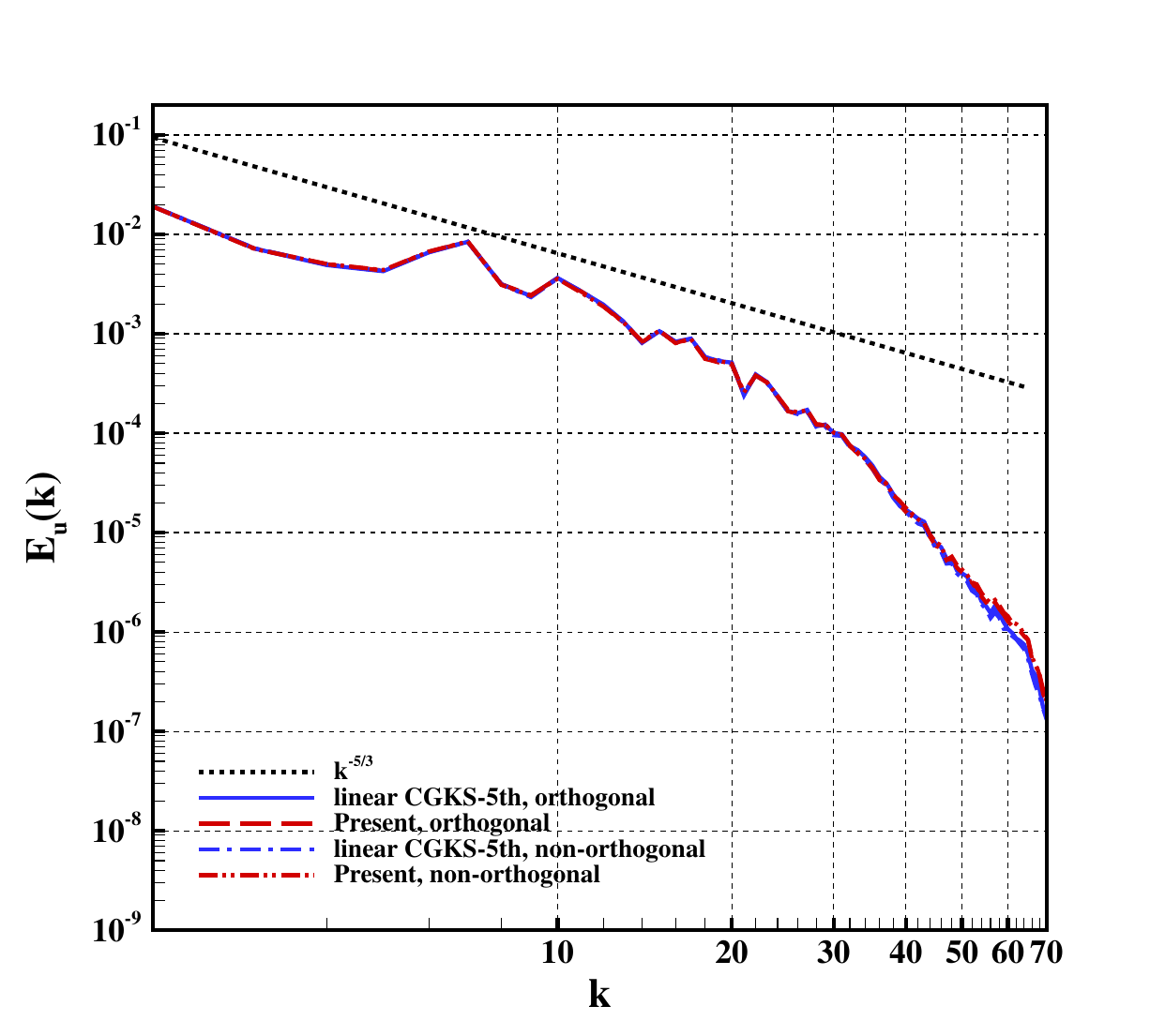}\label{TGV-spec-u-t10}}\hfill
\subfigure[$t=20$.]{\includegraphics[width=0.485\textwidth,trim={0bp 7bp 0bp 42bp},clip]{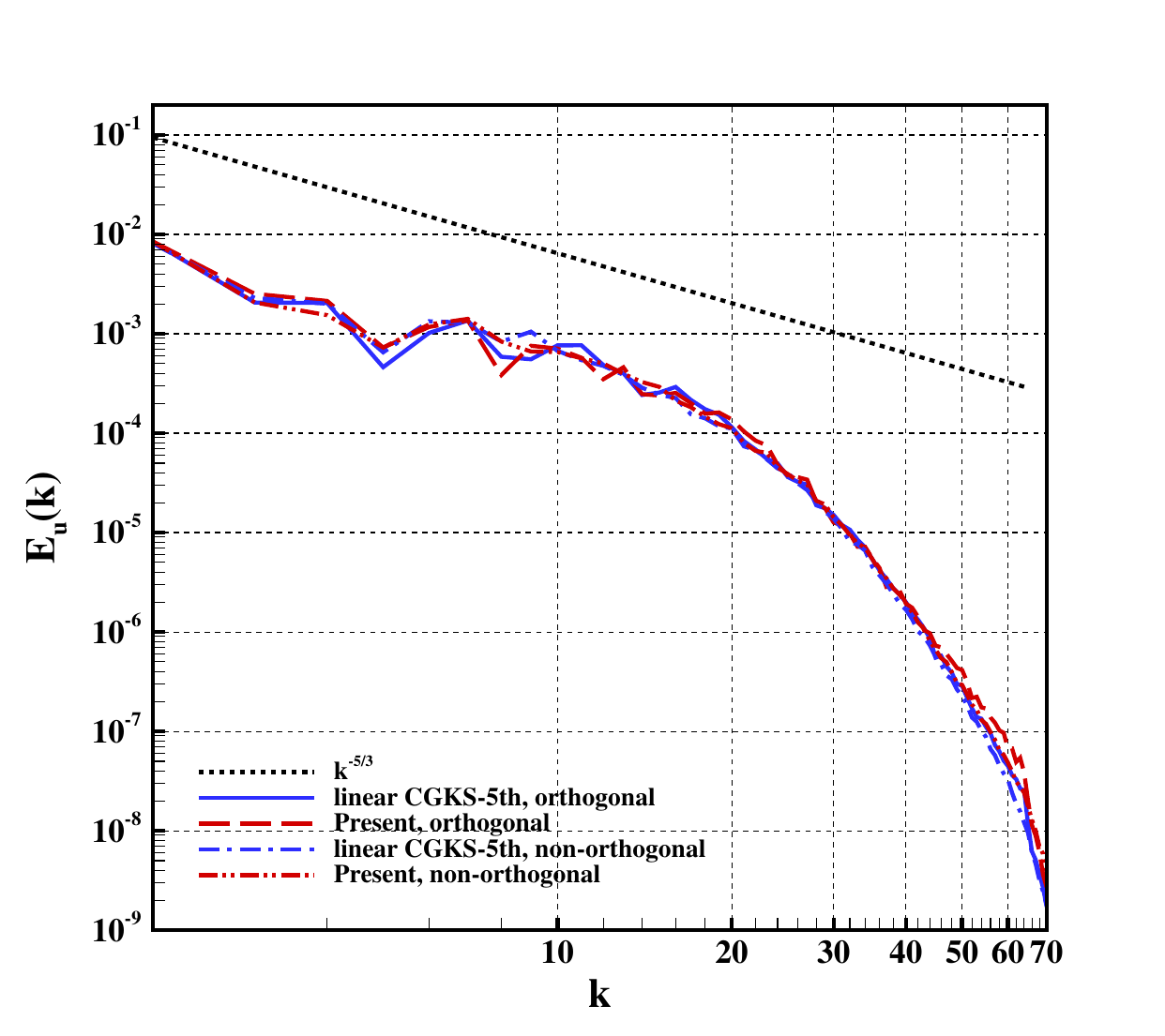}\label{TGV-spec-u-t20}}
\caption{Subsonic Taylor--Green vortex flow. Velocity-based kinetic energy spectra $E_u(k)$ obtained by the linear versions of \CGKSfive\ and the present scheme on orthogonal and non-orthogonal $128^3$ meshes at nominal times $t=10$ and $t=20$, with $Ma_{\infty}=0.1$ and $Re=1600$. The black lines indicate the $k^{-5/3}$ slope.}
\label{TGV-spec-u}
\end{figure}
}

\newcommand{\TGVSupQFigure}{%
\begin{figure}[tb]
\centering
\subfigure[$t=10$.]{\includegraphics[width=0.485\textwidth,trim={0bp 47bp 0bp 50bp},clip]{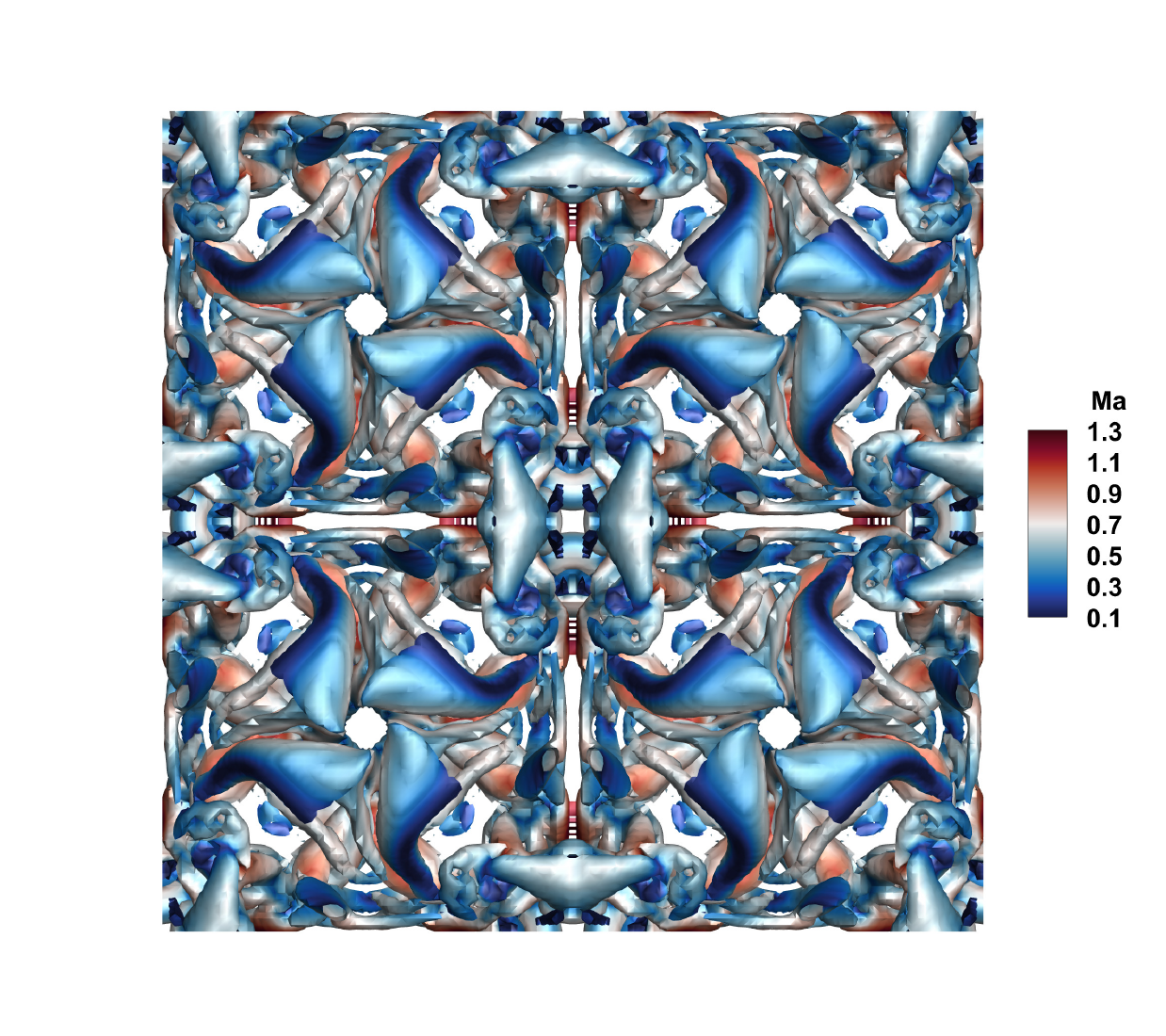}\label{TGV-sup-Q-t10}}\hfill
\subfigure[$t=20$.]{\includegraphics[width=0.485\textwidth,trim={0bp 47bp 0bp 50bp},clip]{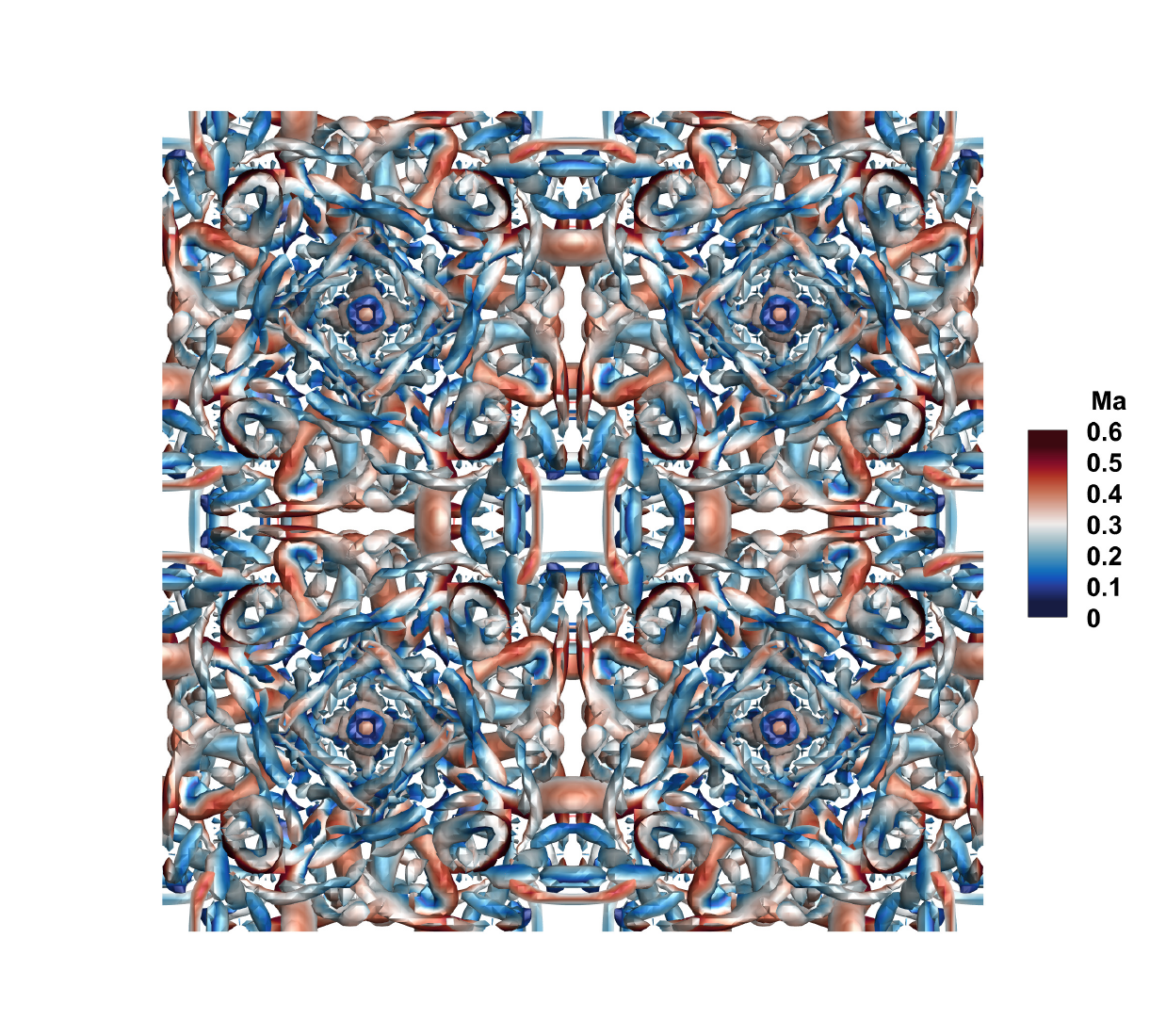}\label{TGV-sup-Q-t20}}
\caption{Supersonic Taylor--Green vortex flow. Iso-surfaces of the Q-criterion ($Q=1.2$), colored by the Mach number, obtained with the nonlinear version of the present scheme on the orthogonal $128^3$ mesh at $Ma_{\infty}=1.25$, $Re=1600$ and $Pr=0.7$.}
\label{TGV-sup-Q}
\end{figure}
}

\newcommand{\TGVSupCurvesFigure}{%
\begin{figure}[tb]
\centering
\subfigure[Kinetic energy.]{\includegraphics[width=0.485\textwidth,trim={0bp 7bp 0bp 42bp},clip]{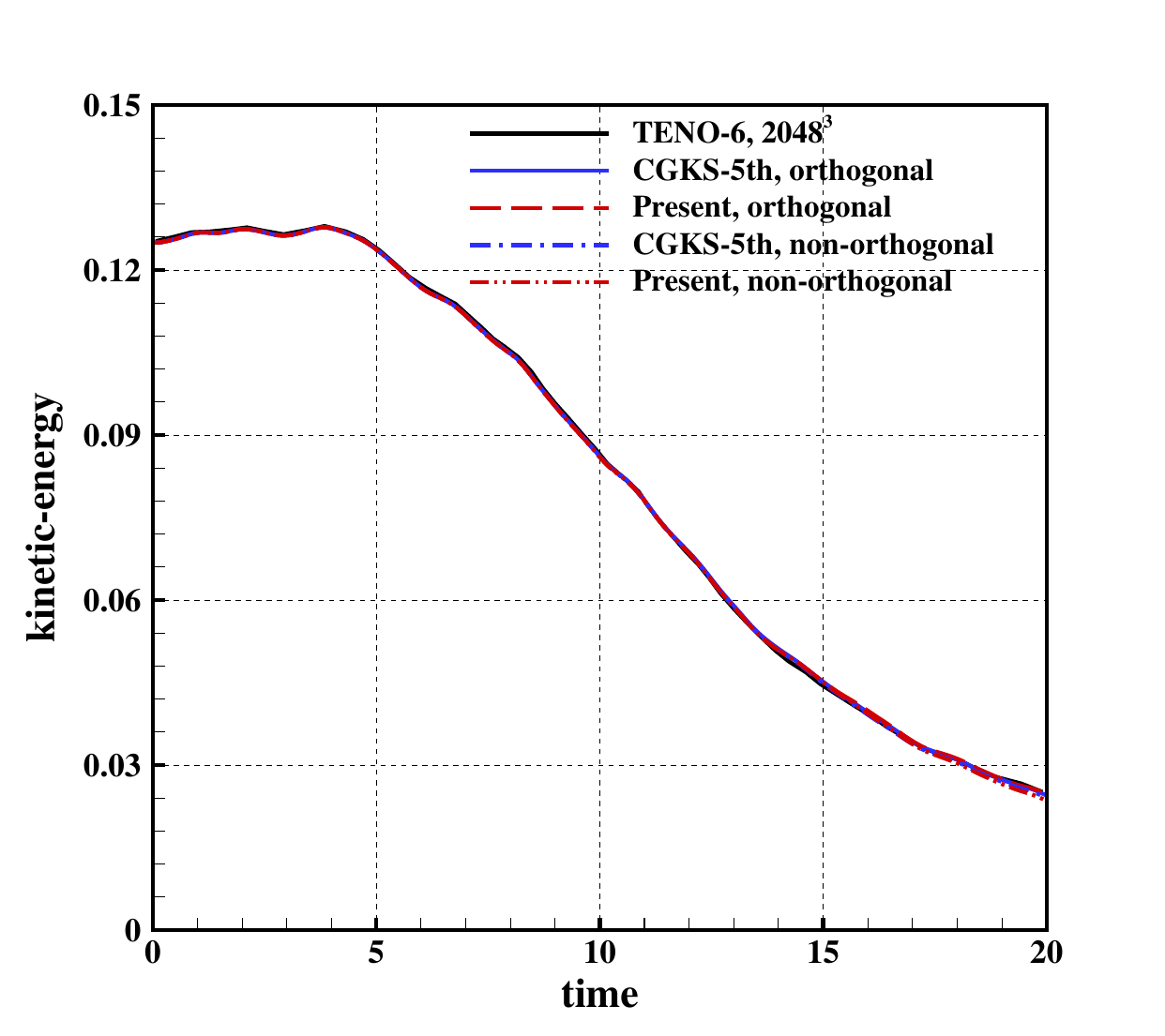}\label{TGV-sup-EK-plot}}\hfill
\subfigure[Enstrophy.]{\includegraphics[width=0.485\textwidth,trim={0bp 7bp 0bp 42bp},clip]{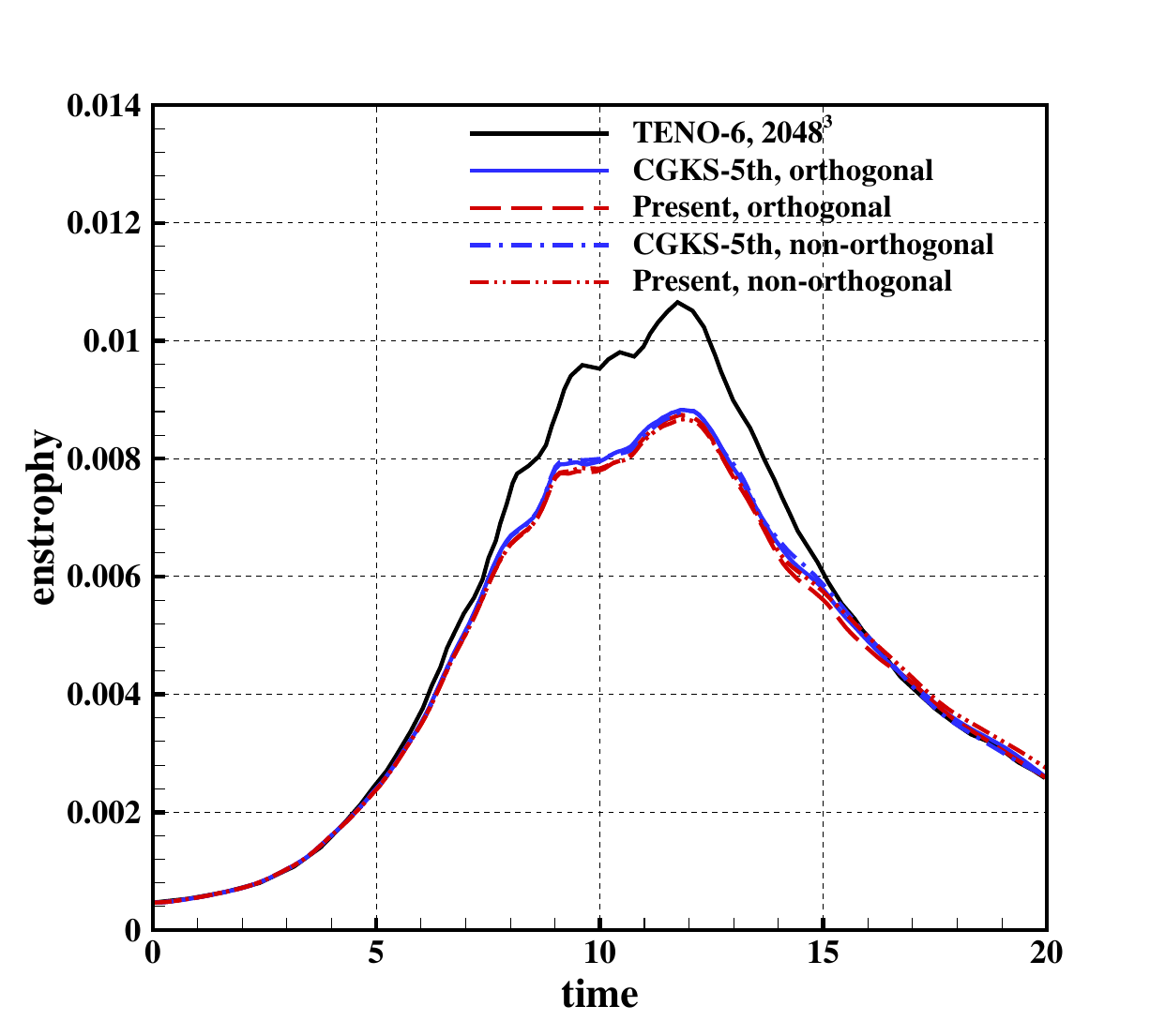}\label{TGV-sup-ENST-plot}}
\caption{Supersonic Taylor--Green vortex flow. Time histories of kinetic energy $E_k$ and enstrophy $\epsilon^S$ obtained by the nonlinear versions of \CGKSfive\ and the present scheme on orthogonal and non-orthogonal $128^3$ meshes at $Ma_{\infty}=1.25$, $Re=1600$ and $Pr=0.7$.}
\label{TGV-sup-curves}
\end{figure}
}

\newcommand{\TGVSupSpectrumFigure}{%
\begin{figure}[tb]
\centering
\subfigure[$t=10$.]{\includegraphics[width=0.485\textwidth,trim={0bp 7bp 0bp 42bp},clip]{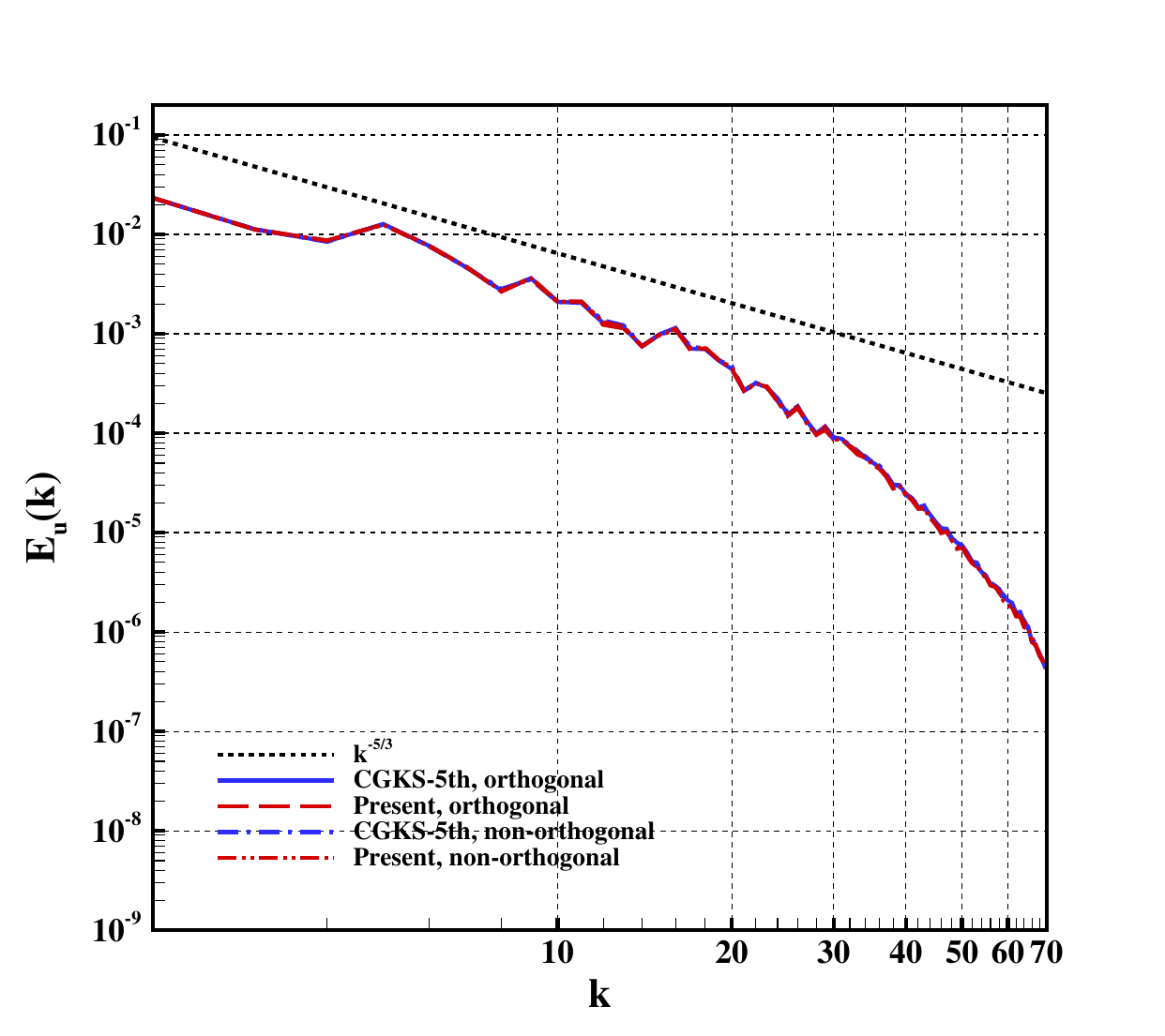}\label{TGV-sup-spec-u-t10}}\hfill
\subfigure[$t=20$.]{\includegraphics[width=0.485\textwidth,trim={0bp 7bp 0bp 42bp},clip]{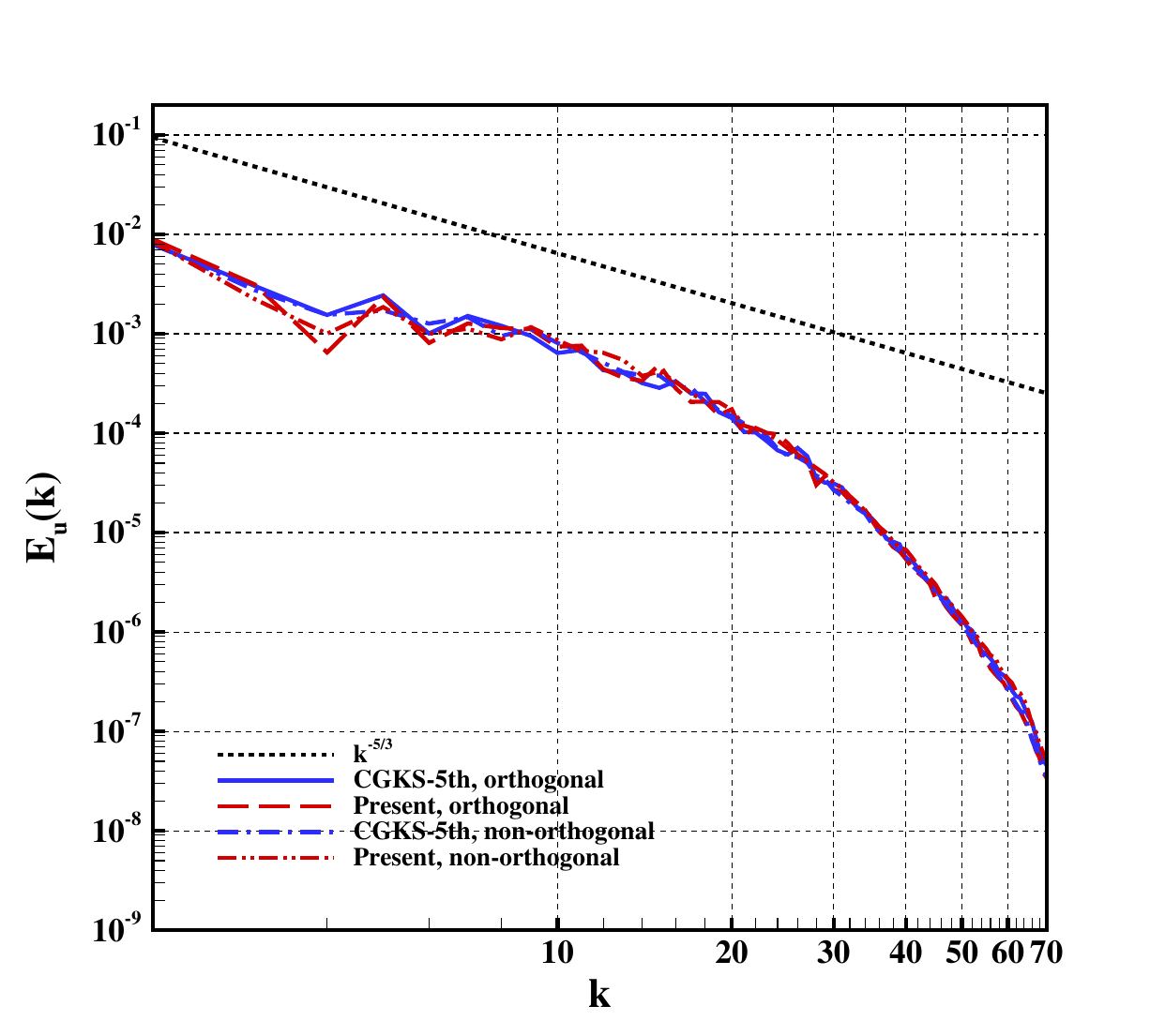}\label{TGV-sup-spec-u-t20}}
\caption{Supersonic Taylor--Green vortex flow. Velocity-based kinetic energy spectra $E_u(k)$ obtained by the nonlinear versions of \CGKSfive\ and the present scheme on orthogonal and non-orthogonal $128^3$ meshes at nominal times $t=10$ and $t=20$, with $Ma_{\infty}=1.25$, $Re=1600$ and $Pr=0.7$. The black lines indicate the $k^{-5/3}$ slope.}
\label{TGV-sup-spec-u}
\end{figure}
}

\edef\TGVRestoreFloatCounts{%
  \noexpand\setcounter{topnumber}{\number\value{topnumber}}%
  \noexpand\setcounter{bottomnumber}{\number\value{bottomnumber}}%
  \noexpand\setcounter{totalnumber}{\number\value{totalnumber}}}
\begingroup
\setcounter{topnumber}{1}
\setcounter{bottomnumber}{1}
\setcounter{totalnumber}{2}
\renewcommand{\topfraction}{0.5}
\renewcommand{\bottomfraction}{0.5}
\renewcommand{\textfraction}{0.15}

\subsection{Taylor--Green vortex flow}\label{sec-tgv}

The Taylor--Green vortex flow is a standard benchmark for vortex dynamics and turbulent decay~\cite{TGV-1,TGV-2,TGV-3}.
Subsonic and supersonic cases are considered to compare the resolution and numerical stability of the present scheme and \CGKSfive\ on orthogonal and non-orthogonal meshes.

For both cases, the initial velocity field is given by
\begin{align*}
U&=U_0\sin\left(\frac{x}{L}\right)\cos\left(\frac{y}{L}\right)\cos\left(\frac{z}{L}\right),\\
V&=-U_0\cos\left(\frac{x}{L}\right)\sin\left(\frac{y}{L}\right)\cos\left(\frac{z}{L}\right),\\
W&=0,
\end{align*}
and the initial density and pressure fields are
\begin{align*}
\rho&=\rho_0\left[1+\frac{\gamma Ma_{\infty}^2}{16}\left(\cos\frac{2x}{L}+\cos\frac{2y}{L}\right)\left(\cos\frac{2z}{L}+2\right)\right],\\
p&=p_0\left[1+\frac{\gamma Ma_{\infty}^2}{16}\left(\cos\frac{2x}{L}+\cos\frac{2y}{L}\right)\left(\cos\frac{2z}{L}+2\right)\right].
\end{align*}
In both cases, $L=1$, $U_0=1$ and $\rho_0=1$.
The Reynolds and Mach numbers are defined as $Re=\rho_0U_0L/\mu_0$ and $Ma_{\infty}=U_0/\sqrt{\gamma p_0/\rho_0}$, respectively.
The Reynolds number is $Re=1600$, and the dynamic viscosity is held constant at $\mu_0=\rho_0U_0L/Re$.
The reference pressure is set to $p_0=\rho_0U_0^2/(\gamma Ma_{\infty}^2)$.
The computational domain is $[-\pi L,\pi L]^3$, with periodic boundary conditions in all directions.

Both cases use a uniform Cartesian mesh with $128^3$ cells.
A non-orthogonal mesh with the same number of cells is generated by the coordinate transformation
\begin{equation*}
\left\{
\begin{aligned}
x&=\xi+A_g\sin\xi\sin\eta,\\
y&=\eta+A_g\sin\xi\sin\eta,\\
z&=\zeta,
\end{aligned}
\right.
\end{equation*}
where $(\xi,\eta,\zeta)\in[-\pi,\pi]^3$, $\Delta\xi=\Delta\eta=\Delta\zeta=2\pi/128$, and $A_g=0.1$.
On the non-orthogonal mesh, both schemes use the cell-center Jacobian and the same geometric corrections for cell averages, line increments and reconstructed Gaussian-point values.
All computations are advanced to $t=20$.

\TGVSubQFigure

The subsonic case is first considered at $Ma_{\infty}=0.1$ and $Pr=1$.
Both schemes use linear reconstruction, with CFL $=0.5$ on the Cartesian mesh and $0.4$ on the non-orthogonal mesh.
Figure~\ref{TGV-Q} shows the Q-criterion iso-surfaces obtained by the present scheme on the orthogonal mesh at $t=10$ and $t=20$, colored by the Mach number.
The intertwined vortex tubes at $t = 10$ undergo progressive breakdown by $t = 20$, accompanied by lower local Mach numbers on the visualized structures.

\TGVSubCurvesFigure

The volume-averaged kinetic energy and enstrophy are defined as
\begin{equation*}
E_k=\frac{1}{\rho_0|\Omega|}\int_{\Omega}\frac12\rho\boldsymbol{U}\cdot\boldsymbol{U}\,\mathrm{d}V,\qquad
\epsilon^S=\frac{1}{\rho_0|\Omega|}\int_{\Omega}\mu\,|\nabla\times\boldsymbol{U}|^2\,\mathrm{d}V,
\end{equation*}
where $\Omega$ is the computational domain.
Figure~\ref{TGV-curves} compares the time histories of $E_k$ and $\epsilon^S$ with the spectral results on a $512^3$ mesh~\cite{TGV-ref-1}.
Both schemes give kinetic energy histories close to the reference solution on the two meshes.
Their $\epsilon^S$ histories are also similar, with peaks at $t\approx8.7$.
Both schemes remain stable up to $t=20$ on the orthogonal and non-orthogonal meshes.
Thus, the present scheme provides comparable resolution and remains stable with linear reconstruction on both meshes.

\TGVSubSpectrumFigure

The velocity spectra at nominal times $t=10$ and $t=20$ are examined to compare the resolved scales near the peak of $\epsilon^S$ and during the subsequent decay.
The velocities recovered from the cell-averaged conservative variables are treated as samples at the cell centroids.
For the non-orthogonal mesh, these samples are interpolated onto a uniform $128^3$ physical grid before the Fourier transform.
The velocity-based kinetic energy spectrum is defined as
\begin{equation*}
E_u(k)=\frac12\sum_{\boldsymbol{\kappa}\in\mathcal{S}_k}
\left|\widehat{\boldsymbol{U}}(\boldsymbol{\kappa})\right|^2,
\end{equation*}
where $\mathcal{S}_k=\{\boldsymbol{\kappa}:k-1/2\le|\boldsymbol{\kappa}|<k+1/2\}$ contains the available integer Fourier modes in a spherical shell.
The Fourier coefficients are normalized by $N^{-3}$, with $N=128$, so that
\begin{equation*}
\sum_kE_u(k)=\frac12\langle|\boldsymbol{U}|^2\rangle_h,
\end{equation*}
where $\langle\cdot\rangle_h$ denotes the average over the uniform physical samples and the sum includes all spectral shells.
This spectrum describes the velocity-based energy, whereas $E_k$ includes the density weighting.
Figure~\ref{TGV-spec-u} presents the velocity spectra at the two times, with the $k^{-5/3}$ slope shown for reference.
At $t=10$, the four computations give similar spectra at low and intermediate wavenumbers.
At $t=20$, the overall spectral decay remains similar, although differences between individual shells become more visible.

\TGVSupQFigure

The supersonic case uses $Ma_{\infty}=1.25$ and $Pr=0.7$ on both meshes, with nonlinear GENO reconstruction.
Figure~\ref{TGV-sup-Q} shows the Q-criterion iso-surfaces obtained by the present scheme on the orthogonal mesh at $t=10$ and $t=20$, colored by the Mach number.
The broad vortical structures at $t = 10$ become progressively thinner and more fragmented by $t = 20$, exhibiting lower local Mach numbers across their surfaces.
Compared with the intertwined vortex tubes in the subsonic case, the supersonic flow exhibits broader, sheet-like structures at $t=10$.

\TGVSupCurvesFigure

Figure~\ref{TGV-sup-curves} compares the time histories of $E_k$ and $\epsilon^S$ with the TENO-6 results on a $2048^3$ mesh~\cite{TGV-ref-sup,Chapelier2024}.
The kinetic energy histories from the two schemes agree closely on both meshes and follow the reference solution well.
The $\epsilon^S$ histories also agree closely, with peaks at $t\approx11.8$--$12.1$.
Both schemes remain stable up to $t=20$ on the two meshes.
The velocity spectra at nominal times $t=10$ and $t=20$ are computed using the definition and sampling procedure described above.
As shown in Figure~\ref{TGV-sup-spec-u}, the four spectra are close at low and intermediate wavenumbers at $t=10$.
The differences between the schemes and meshes become more visible at $t=20$, while the overall spectral decay remains similar.

\TGVSupSpectrumFigure

\endgroup
\TGVRestoreFloatCounts

\newcommand{\RampMidspanFigure}{%
\begin{figure}[t]
\centering
\subfigure[Density-gradient magnitude.]{\includegraphics[width=0.65\textwidth,trim={0bp 7bp 0bp 22bp},clip]{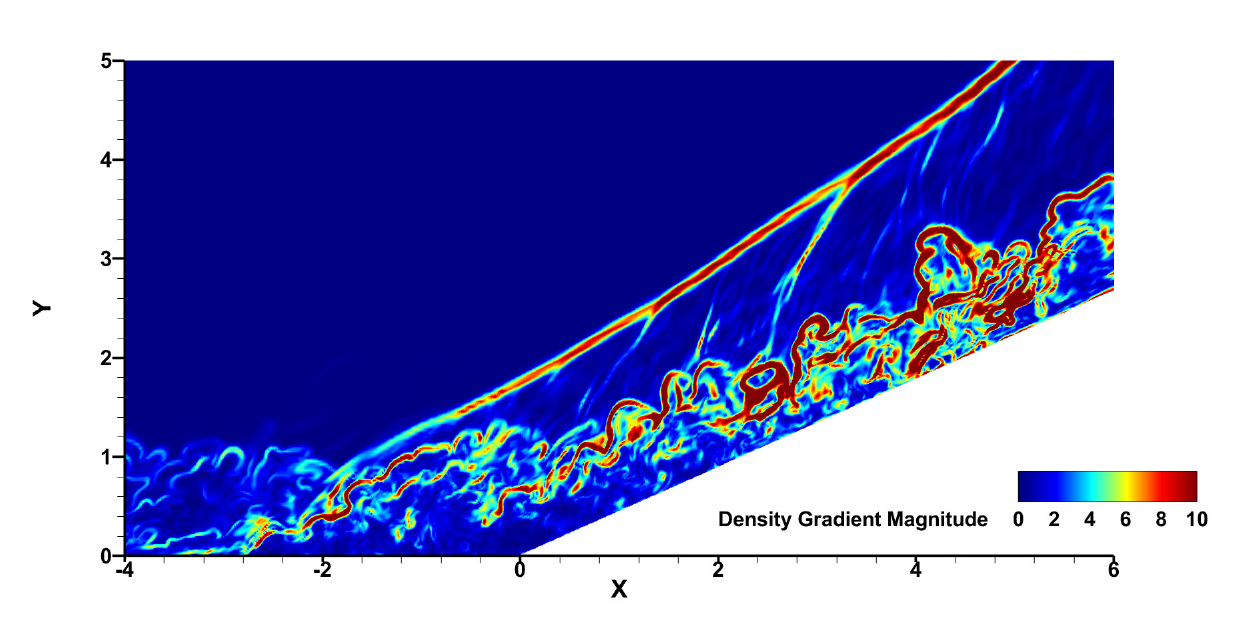}\label{fig-ramp-density-gradient}}\\[0.4em]
\subfigure[Temperature.]{\includegraphics[width=0.65\textwidth,trim={0bp 7bp 0bp 22bp},clip]{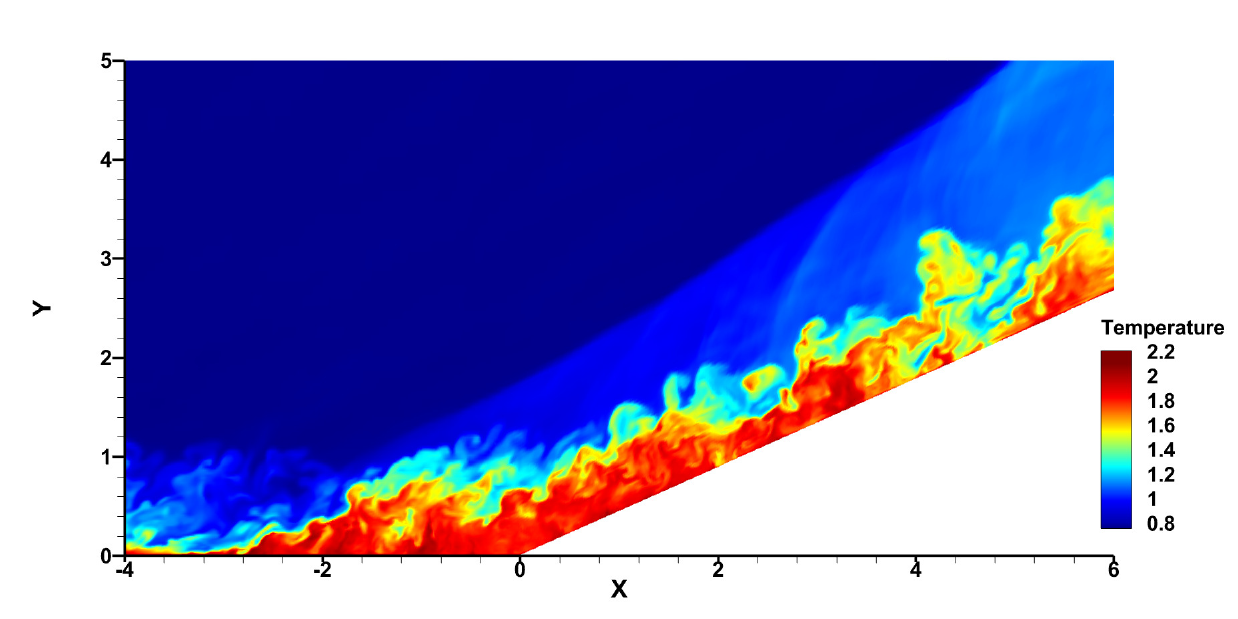}\label{fig-ramp-temperature}}
\caption{$24^\circ$ compression ramp. Instantaneous midspan fields obtained by the present scheme at $z=L_z/2$. Coordinates are normalized by $L_0$.}
\label{fig-ramp-instantaneous-2d}
\end{figure}
}

\subsection{Wall-modeled flow over a $24^\circ$ compression ramp}\label{sec-compression-ramp}

The interaction of a supersonic turbulent boundary layer with a $24^\circ$ compression ramp involves shock-induced separation and reattachment and amplified turbulent fluctuations~\cite{Tong2017,Clemens2014}.

\begin{figure}[!htb]
\centering
\includegraphics[width=\textwidth]{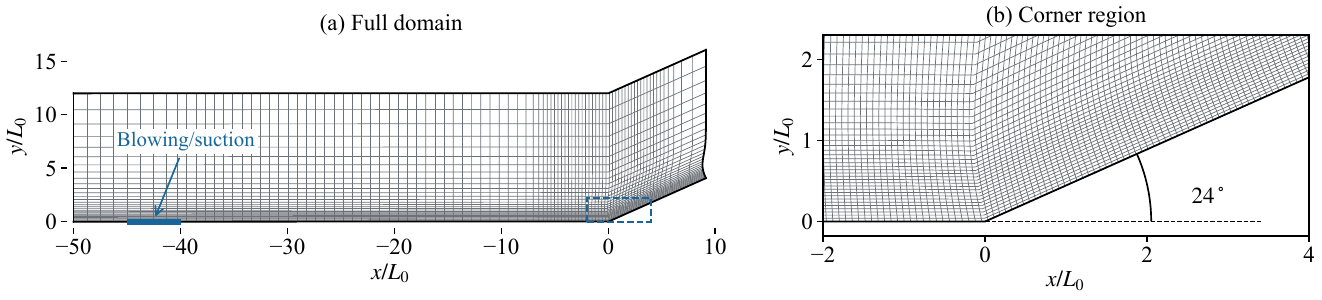}
\caption{$24^\circ$ compression ramp. Computational mesh in (a) the full $x$--$y$ domain and (b) a close-up of the corner. Every sixteenth streamwise and fourth wall-normal grid line is shown in (a), and every fourth streamwise and second wall-normal line in (b). The marked wall segment indicates the blowing--suction strip.}
\label{fig-ramp-grid}
\end{figure}

The free-stream conditions are $Ma_\infty=2.9$ and $T_\infty=108.1\,\mathrm{K}$, and the wall is isothermal at $T_w=307\,\mathrm{K}$.
The Prandtl number is $Pr=0.72$, and CFL $=0.5$.
Lengths are normalized by $L_0=6.7\,\mathrm{mm}$, giving $Re_{L_0}=\rho_\infty U_\infty L_0/\mu_\infty=37395.38$.
The corresponding experimental reference condition has a momentum-thickness Reynolds number $Re_\theta=\rho_\infty U_\infty\theta/\mu_\infty\simeq2400$~\cite{Ringuette2009}, where $\theta$ denotes the incoming turbulent boundary-layer momentum thickness.
The coordinate origin is at the ramp corner, with $x$, $y$ and $z$ denoting the streamwise, vertical and spanwise coordinates.
The flat plate extends over $-50\leq x/L_0\leq0$, followed by a ramp of surface length $10L_0$.
The inlet height is $12L_0$, and the spanwise extent is $L_z=2.2L_0$.
Both schemes employ the same $1440\times120\times100$ structured mesh, with clustering near the wall and the corner and uniform spacing in the spanwise direction, as illustrated by the overall and detailed views in Figure~\ref{fig-ramp-grid}.

\begin{figure}[!b]
\centering
\includegraphics[width=0.7\textwidth]{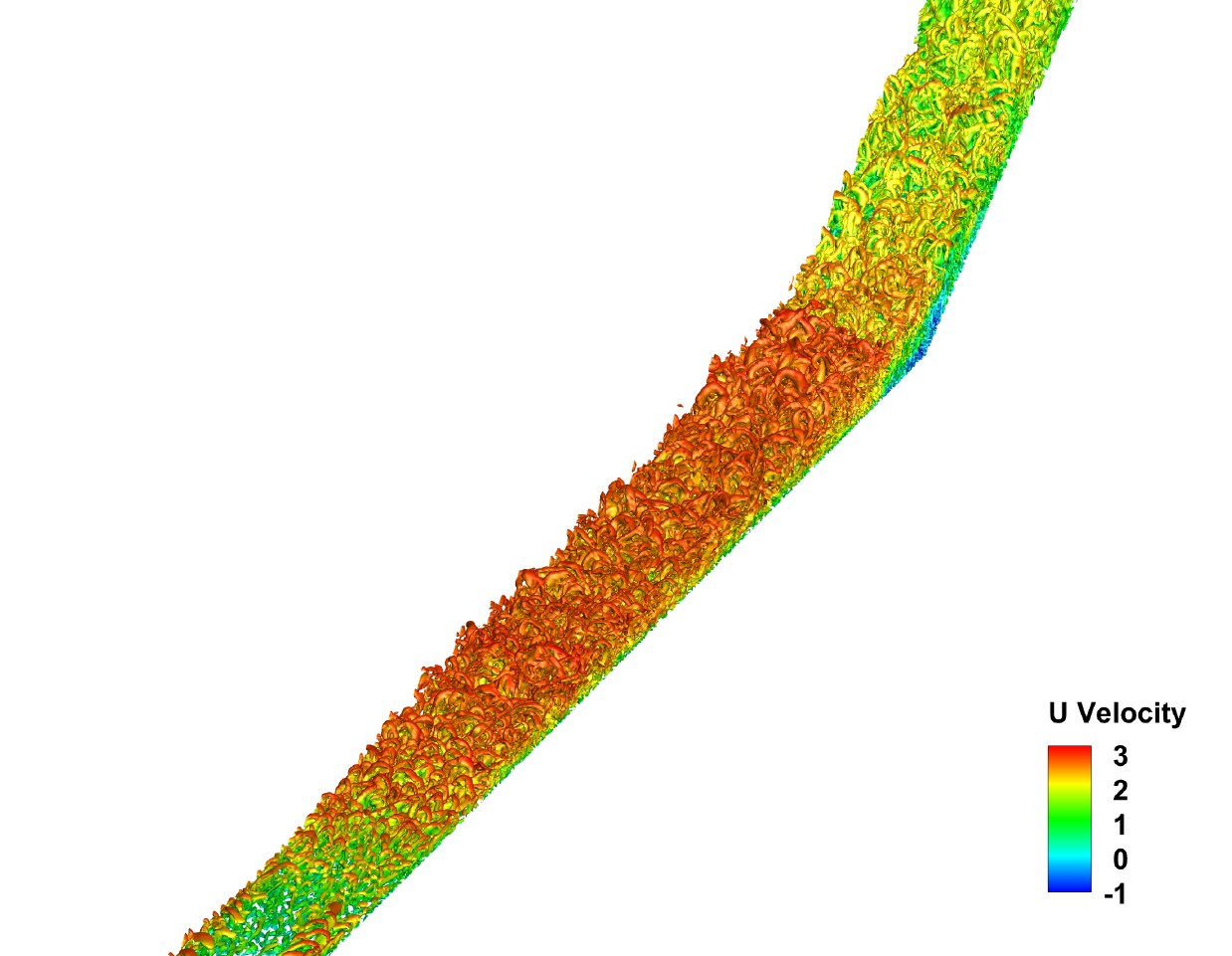}
\caption{$24^\circ$ compression ramp. Instantaneous iso-surfaces of $Q$, colored by $U$, obtained by the present scheme.}
\label{fig-ramp-q}
\end{figure}

A boundary-layer profile is prescribed at the inlet. The three-dimensional calculations are initialized from the same quasi-steady two-dimensional solution.
Turbulence is generated by localized wall blowing and suction~\cite{Tong2017},
\begingroup\allowdisplaybreaks[4]
\begin{align*}
&v_{\mathrm{bs}}(x,z,t)=A f(x)g(z)h(t),\\
&f(x)=\frac{4}{\sqrt{27}}\sin\vartheta(1-\cos\vartheta),
\qquad \vartheta=\frac{2\pi(x-x_a)}{x_b-x_a},\\
&g(z)=\sum_{\ell=1}^{5}Z_\ell\sin\!\left[2\pi\ell\left(\frac{z}{L_z}+\phi_\ell\right)\right],
\qquad h(t)=\sum_{m=1}^{5}T_m\sin\!\left[2\pi m(f_0t+\psi_m)\right],
\end{align*}
\endgroup
where $x_a/L_0=-45$ and $x_b/L_0=-40$.
The amplitude and fundamental frequency are $A/U_\infty=0.08$ and $f_0L_0/U_\infty=0.05$.
The modal weights sum to unity and decrease geometrically, with $Z_\ell=1.25Z_{\ell+1}$ and $T_m=1.25T_{m+1}$ for $\ell,m=1,\ldots,4$.
The random phases $\phi_\ell,\psi_m\in[0,1]$ are fixed and shared by the two calculations.
Periodic conditions are imposed in $z$.
The upper boundary uses free-stream or characteristic far-field data according to the normal Mach number, and constant extrapolation is applied at the outlet.
Both schemes use the extended wall-model treatment introduced in Section~\ref{sec-wall-extension}.
The model is active over $x/L_0>-40$, with exchange data sampled at the third off-wall cell center.
Statistical quantities are evaluated using physical-time-weighted averages over $100\le ta_\infty/L_0\le300$ and over the spanwise direction.

\RampMidspanFigure

The $Q$-criterion iso-surfaces obtained with the present scheme in Fig.~\ref{fig-ramp-q} reveal three-dimensional vortical structures developing through the incoming boundary layer and over the ramp, characterized by intertwined, arch-shaped vortices spanning a range of scales.
The density-gradient field in Figure~\ref{fig-ramp-instantaneous-2d}(a) shows the oblique shock and downstream shear-layer structures, while Figure~\ref{fig-ramp-instantaneous-2d}(b) shows the near-wall high-temperature region.

For the quantitative assessment, Table~\ref{tab-ramp-inflow} compares the incoming boundary-layer thickness $\delta$, displacement thickness $\delta^*$ and skin-friction coefficient $\overline C_f$, obtained from the time- and span-averaged flow at $x=-35\,\mathrm{mm}$ ($x/L_0=-5.224$), with the DNS and experimental data reported by Tong et al.~\cite{Tong2017}.
This matches the DNS reference station in the fully developed incoming boundary layer, upstream of the corner interaction.
The wall-modeled present scheme and \CGKSfive\ produce closely matched incoming boundary-layer properties, with differences below $1.6\%$ in all three quantities.
The boundary-layer and displacement thicknesses are close to the experimental values, whereas the skin-friction coefficient is higher.

\begin{figure}[!t]
\centering
\subfigure[Wall pressure.]{\includegraphics[width=0.60\textwidth,trim={0bp 6bp 0bp 32bp},clip]{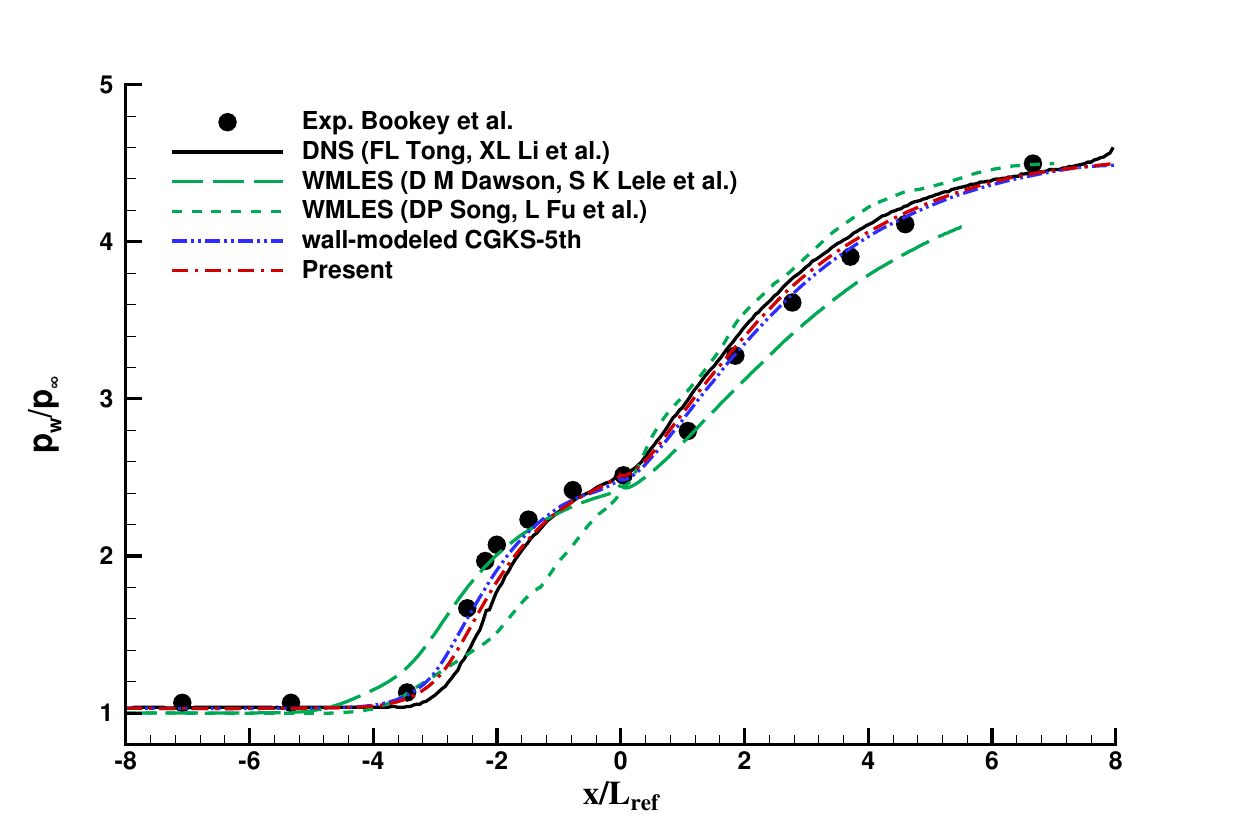}}\\[0.2em]
\subfigure[Skin friction.]{\includegraphics[width=0.60\textwidth,trim={0bp 6bp 0bp 32bp},clip]{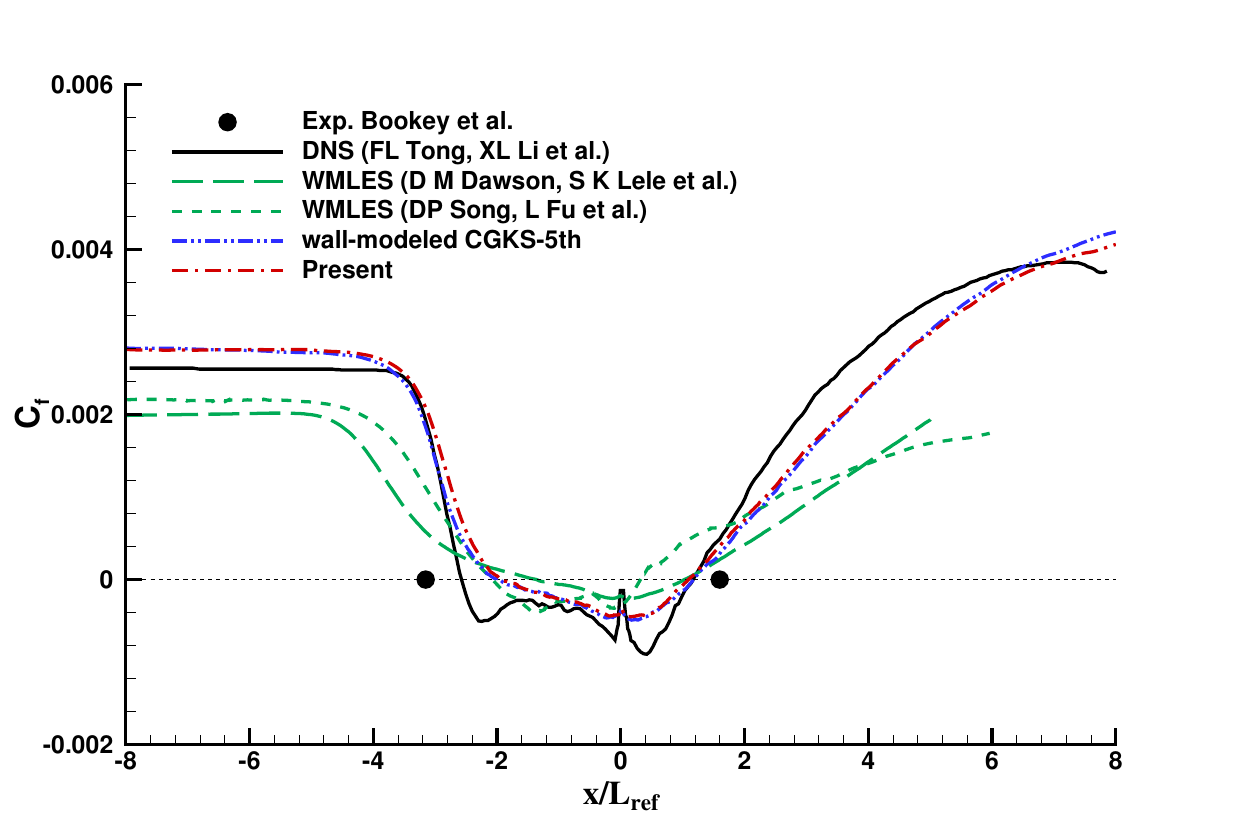}}
\caption{$24^\circ$ compression ramp. Time- and span-averaged (a) wall pressure $\langle p_w\rangle/p_\infty$ and (b) skin-friction coefficient $\overline C_f$. The abscissa is $x/L_{\mathrm{ref}}$, with $L_{\mathrm{ref}}=L_0$ for the present results and the published reference thickness $\delta$ for each reference dataset.}
\label{fig-ramp-wall}
\end{figure}

{\widowpenalty=10000
Figure~\ref{fig-ramp-wall} compares the mean wall pressure and skin friction with DNS and experimental data~\cite{Tong2017} and WMLES results obtained using an equilibrium ODE wall model~\cite{Dawson2013} and a Griffin--Fu--Moin (GFM) transformation-based wall model~\cite{Song2026}.
The mean signed streamwise skin-friction coefficient is $\overline C_f=\langle\tau_{w,s}\rangle/(\tfrac12\rho_\infty U_\infty^2)$.
Table~\ref{tab-ramp-resolution} summarizes the near-wall grid resolutions.
The wall-pressure distributions obtained with the wall-modeled present scheme and \CGKSfive\ agree well with the experimental and DNS data over the interaction region.
Both methods reproduce the two-stage pressure rise, including the reduced pressure gradient near the corner and the downstream pressure level.\par}

\begin{table}[H]
\centering
\small
\setlength{\tabcolsep}{6pt}
\begin{tabular}{lrrr}
\toprule
Case & $\delta$ (mm) & $\delta^*$ (mm) & $\overline C_f$ \\
\midrule
Bookey et al. (experiment) & 6.7 & 2.4 & 0.00225 \\
Wu et al. (DNS) & 6.4 & 1.8 & 0.00217 \\
Tong et al. (DNS) & 6.5 & 2.1 & 0.00256 \\
Wall-modeled \CGKSfive & 6.9 & 2.3 & 0.00275 \\
Present & 6.9 & 2.3 & 0.00279 \\
\bottomrule
\end{tabular}
\caption{Incoming boundary-layer properties at $x=-35\,\mathrm{mm}$.}
\label{tab-ramp-inflow}
\end{table}

\begin{table}[!htbp]
\centering
\small
\renewcommand{\arraystretch}{1.15}
\resizebox{\textwidth}{!}{%
\begin{tabular}{@{}ll@{}}
\toprule
Calculation & Near-wall resolution \\
\midrule
DNS (FL Tong, XL Li et al.) & $\Delta x^+\approx4.5$, $\Delta y_w^+\approx0.5$, $\Delta z^+\approx5$ \\
WMLES (D M Dawson, S K Lele et al.) & $\Delta x^+=8$--$16$, $\Delta y^+=3$--$11$, $\Delta z^+=8$ \\
WMLES (DP Song, L Fu et al.) & Near-wall grid size $\Delta/\delta\approx0.016$ \\
wall-modeled \CGKSfive & $\langle\Delta x^+\rangle=7.45$, $\langle\Delta y_w^+\rangle=7.11$, $\langle\Delta z^+\rangle=7.82$, $\Delta y_w/\delta\approx0.02$ \\
Present & $\langle\Delta x^+\rangle=7.48$, $\langle\Delta y_w^+\rangle=7.14$, $\langle\Delta z^+\rangle=7.86$, $\Delta y_w/\delta\approx0.02$ \\
\bottomrule
\end{tabular}}
\caption{Near-wall grid resolutions of the present and reference calculations. For the present calculations, $\Delta y_w$ is the full thickness of the first off-wall cell, and the wall-unit spacings are time- and span-averaged at $x=-35\,\mathrm{mm}$.}
\label{tab-ramp-resolution}
\end{table}

The skin-friction distributions in Figure~\ref{fig-ramp-wall}(b) provide a more sensitive measure of the separated flow.
The zero crossings of the mean signed skin friction give separation and reattachment locations $(x_s/L_0,x_r/L_0)=(-1.94,1.09)$ for the wall-modeled present scheme and $(-1.96,1.18)$ for wall-modeled \CGKSfive.
The corresponding separation lengths are $3.03L_0$ and $3.14L_0$.
Both methods recover positive wall shear downstream and predict closely agreeing skin-friction levels over the ramp.
The negative-shear region is shorter and shallower than in the reference DNS, consistent with the greater sensitivity of skin friction to the incoming boundary layer and wall treatment than that of wall pressure~\cite{Dawson2013,Song2026}.

Sensitivity to the averaging interval is assessed by averaging the spanwise-averaged wall quantities over $100\le ta_\infty/L_0\le200$ and $200\le ta_\infty/L_0\le300$.
For both schemes, the two half-window averages differ by less than $1.8\%$ for the wall pressure (normalized by the full-window mean) and by less than $9.7\times10^{-5}$ in absolute value for the skin-friction coefficient.

{\clubpenalty=10000\widowpenalty=10000
Both the wall-modeled present scheme and \CGKSfive\ capture the main features of the interaction, including shock-induced separation, reattachment and the two-stage wall-pressure rise, with comparable predictions on this mesh.\par}

\newcommand{\ICFUnperturbedFigure}{%
\begin{figure}[!htb]
\centering
\includegraphics[width=0.60\textwidth]{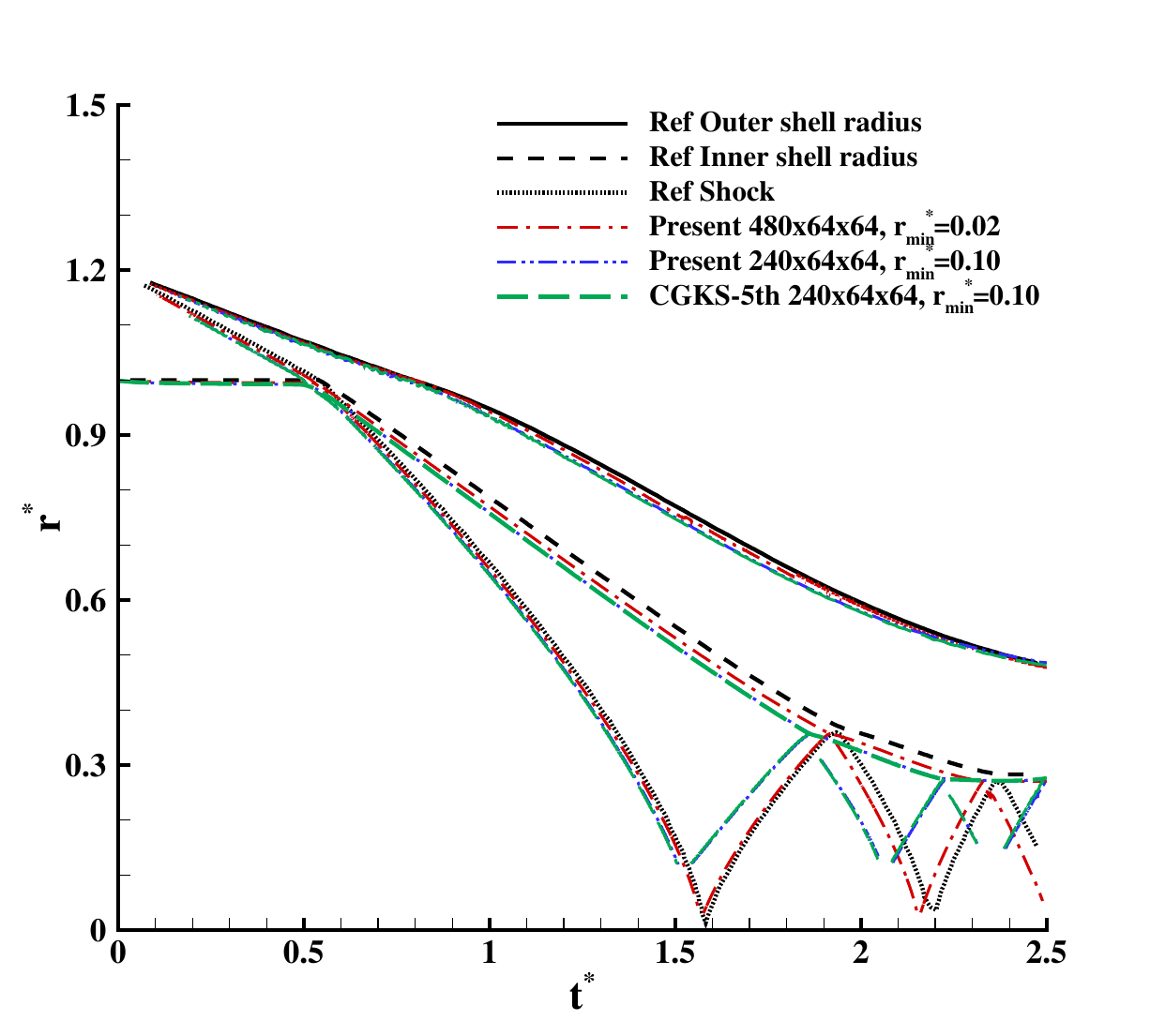}
\caption{Unperturbed spherical implosion. Time histories of the outer and inner shell radii and shock position obtained by \CGKSfive\ and the present scheme.}
\label{fig-icf-unperturbed}
\end{figure}}

\newcommand{\ICFPerturbedMorphologyFigure}{%
\begin{figure}[!t]
\centering
\setlength{\subfigtopskip}{0pt}
\setlength{\subfigbottomskip}{0pt}
\setlength{\subfigcapskip}{3pt}
\subfigure[]{\includegraphics[width=0.48\textwidth,trim={0bp 35bp 0bp 48bp},clip]{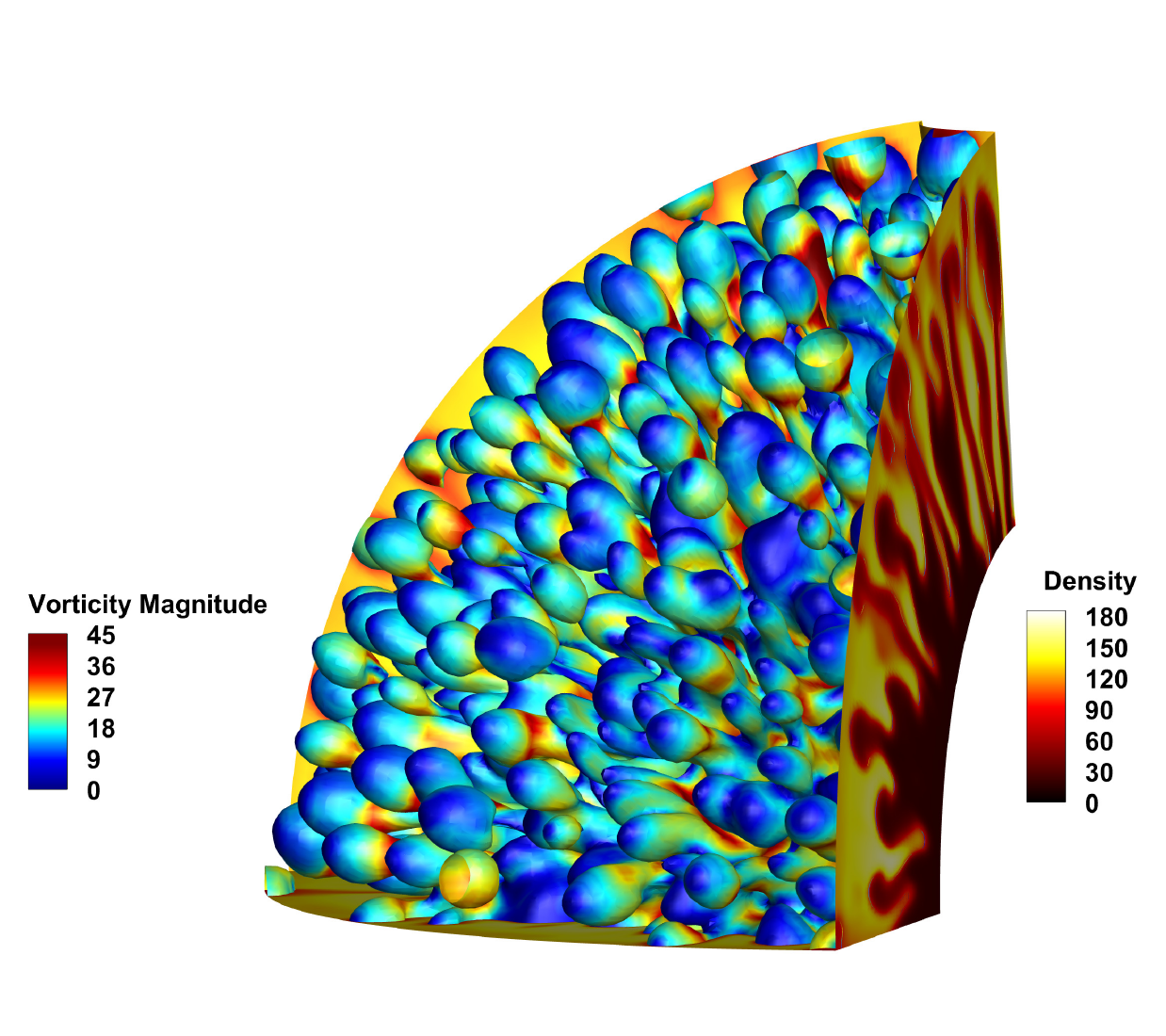}}\hfill
\subfigure[]{\includegraphics[width=0.48\textwidth,trim={0bp 55bp 0bp 38bp},clip]{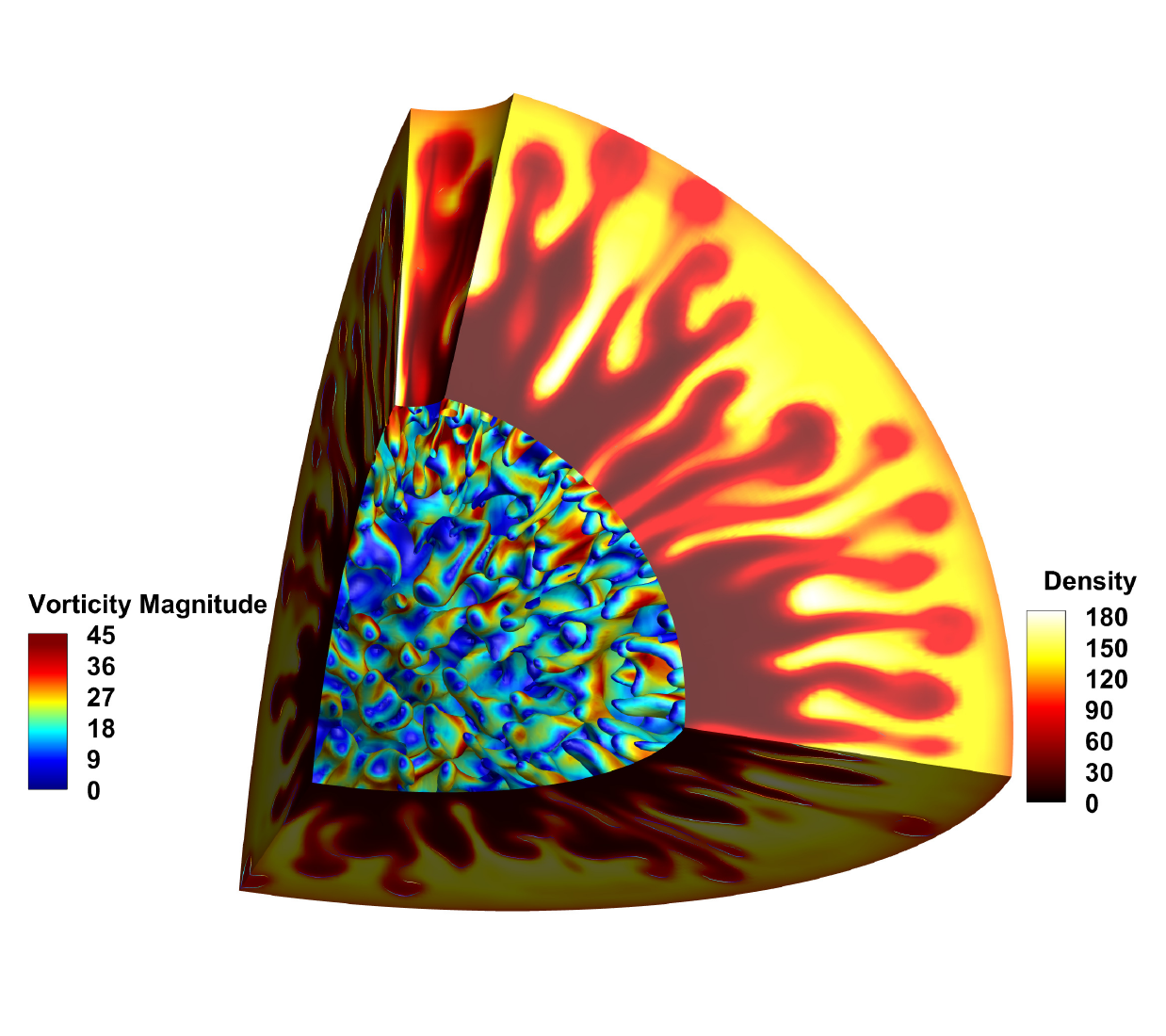}}\\
\subfigure[]{\includegraphics[width=0.48\textwidth,trim={0bp 35bp 0bp 48bp},clip]{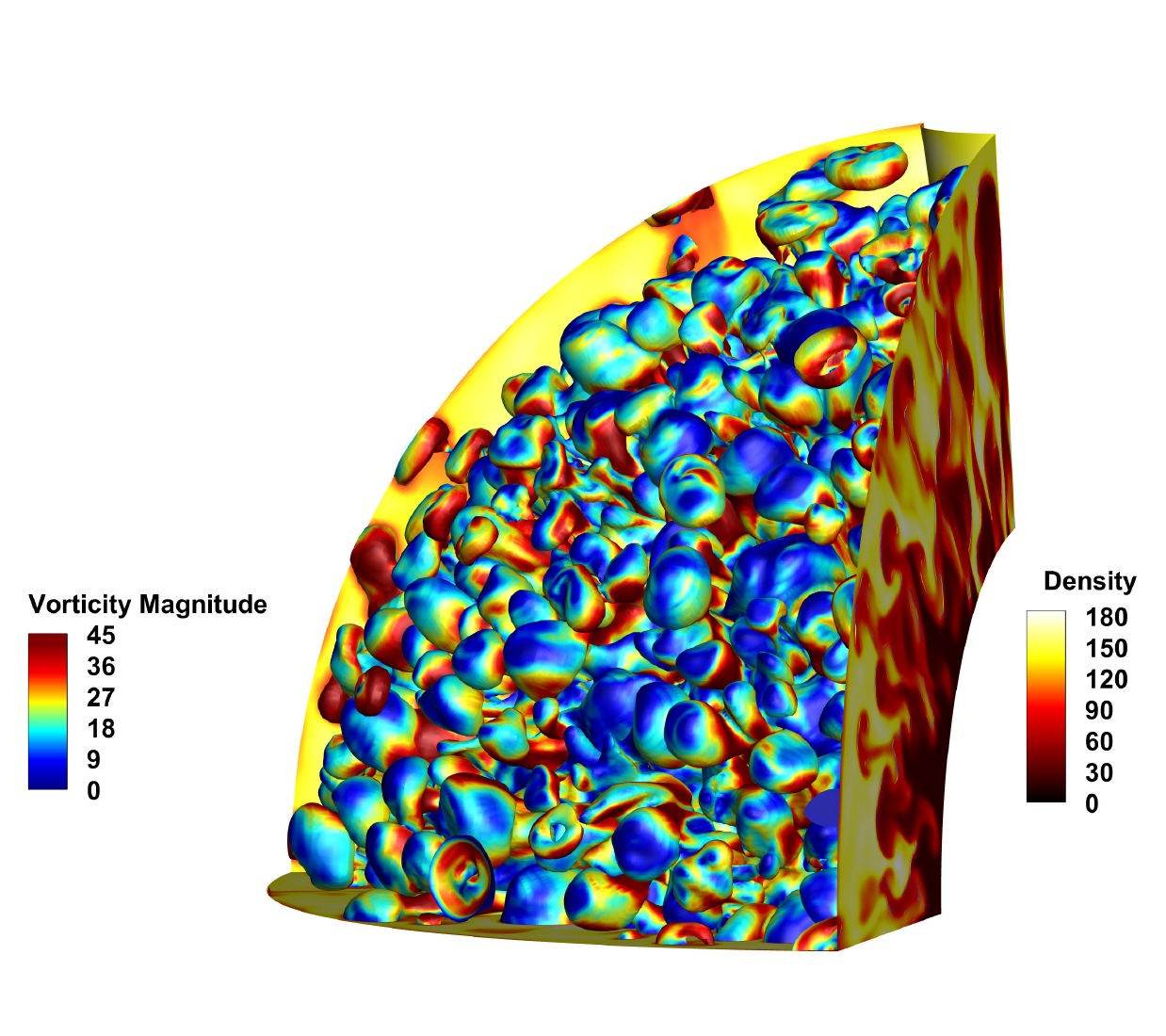}}\hfill
\subfigure[]{\includegraphics[width=0.48\textwidth,trim={0bp 55bp 0bp 38bp},clip]{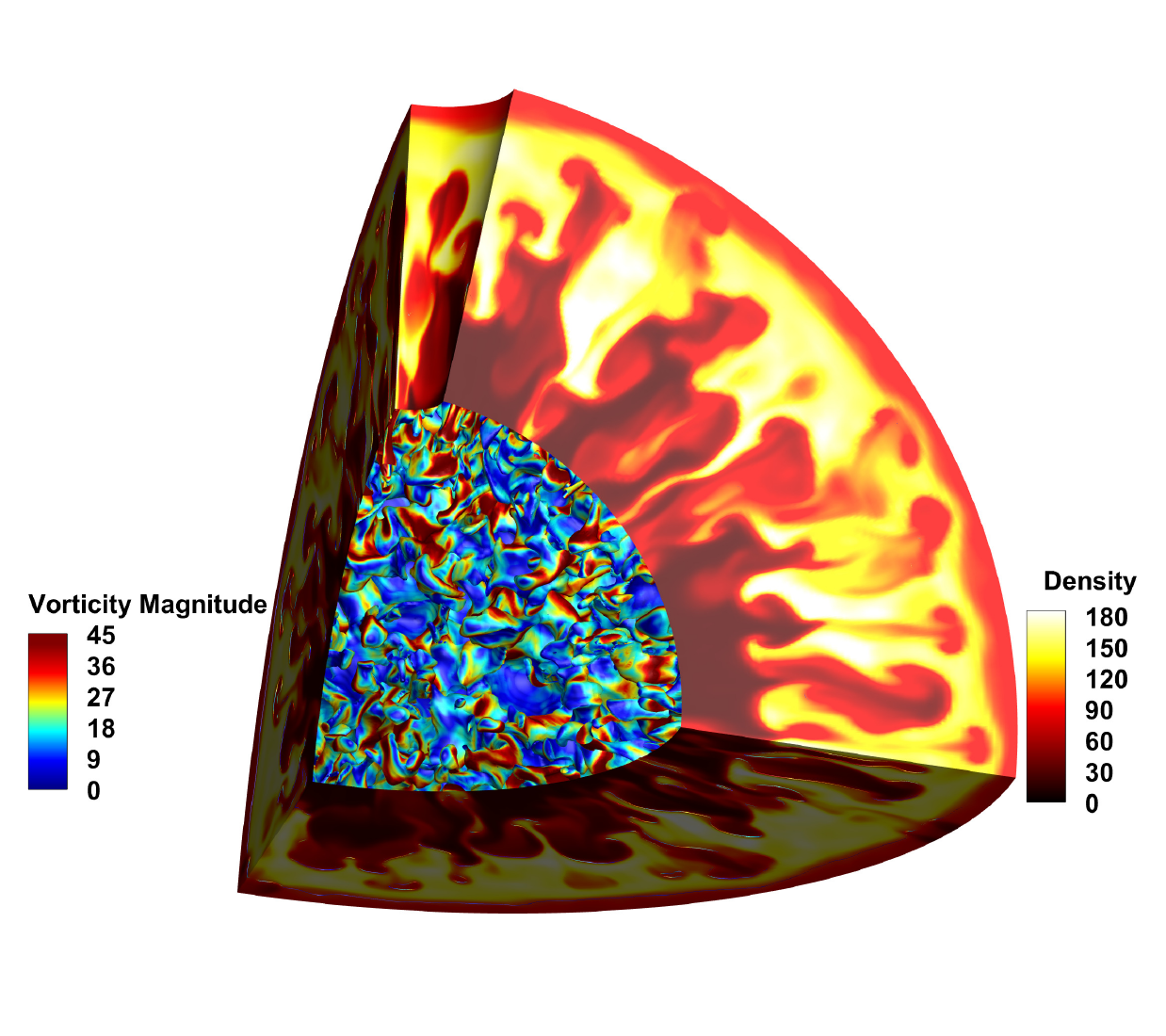}}
\caption{Perturbed spherical implosion at $t^*=2.5$. Bubble (left) and spike (right) views from the present scheme. The top and bottom rows use $240\times200\times200$ and $400\times320\times320$ cells, respectively. Iso-surfaces of $\rho^*=100$ are colored by $|\boldsymbol{\omega}^*|$. Exposed bounding surfaces show density.}
\label{fig-icf-pt-morphology}
\end{figure}}

\newcommand{\ICFPerturbedDensityFigure}{%
\begin{figure}[!t]
\centering
\setlength{\subfigtopskip}{0pt}
\setlength{\subfigbottomskip}{0pt}
\setlength{\subfigcapskip}{3pt}
\subfigure[]{\includegraphics[width=0.49\textwidth,trim={0bp 8bp 0bp 15bp},clip]{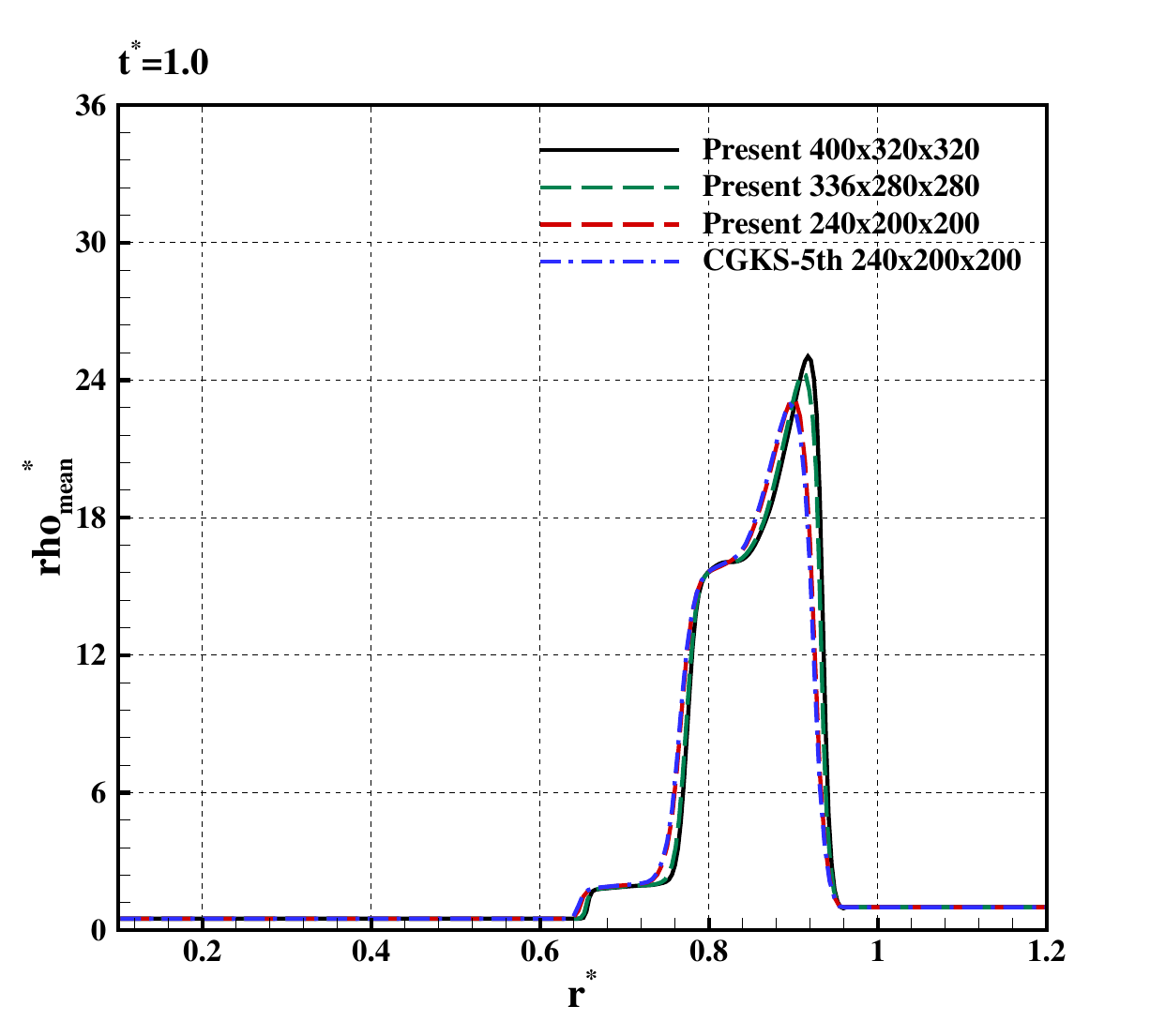}}\hfill
\subfigure[]{\includegraphics[width=0.49\textwidth,trim={0bp 8bp 0bp 15bp},clip]{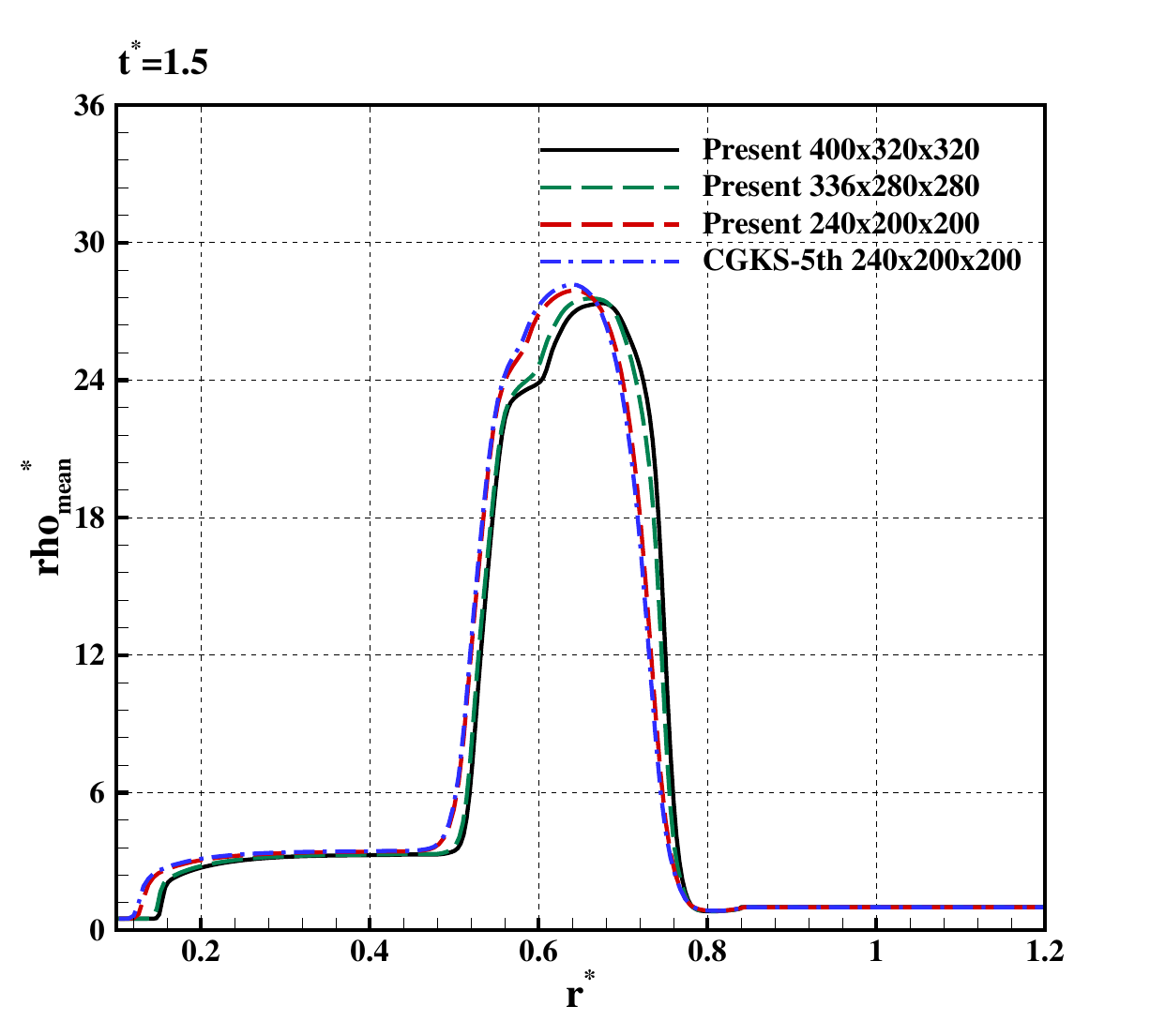}}\\
\subfigure[]{\includegraphics[width=0.49\textwidth,trim={0bp 8bp 0bp 15bp},clip]{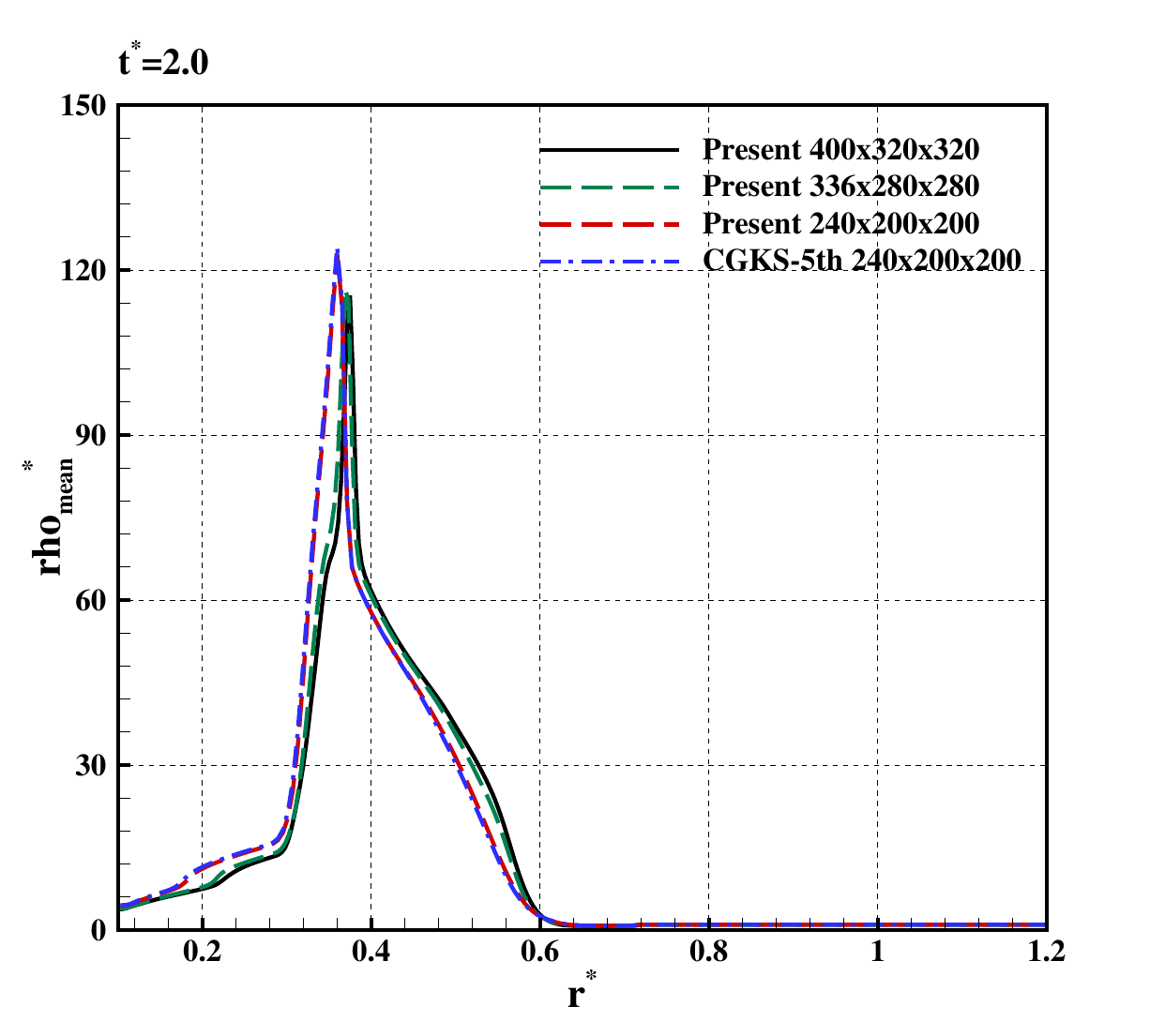}}\hfill
\subfigure[]{\includegraphics[width=0.49\textwidth,trim={0bp 8bp 0bp 15bp},clip]{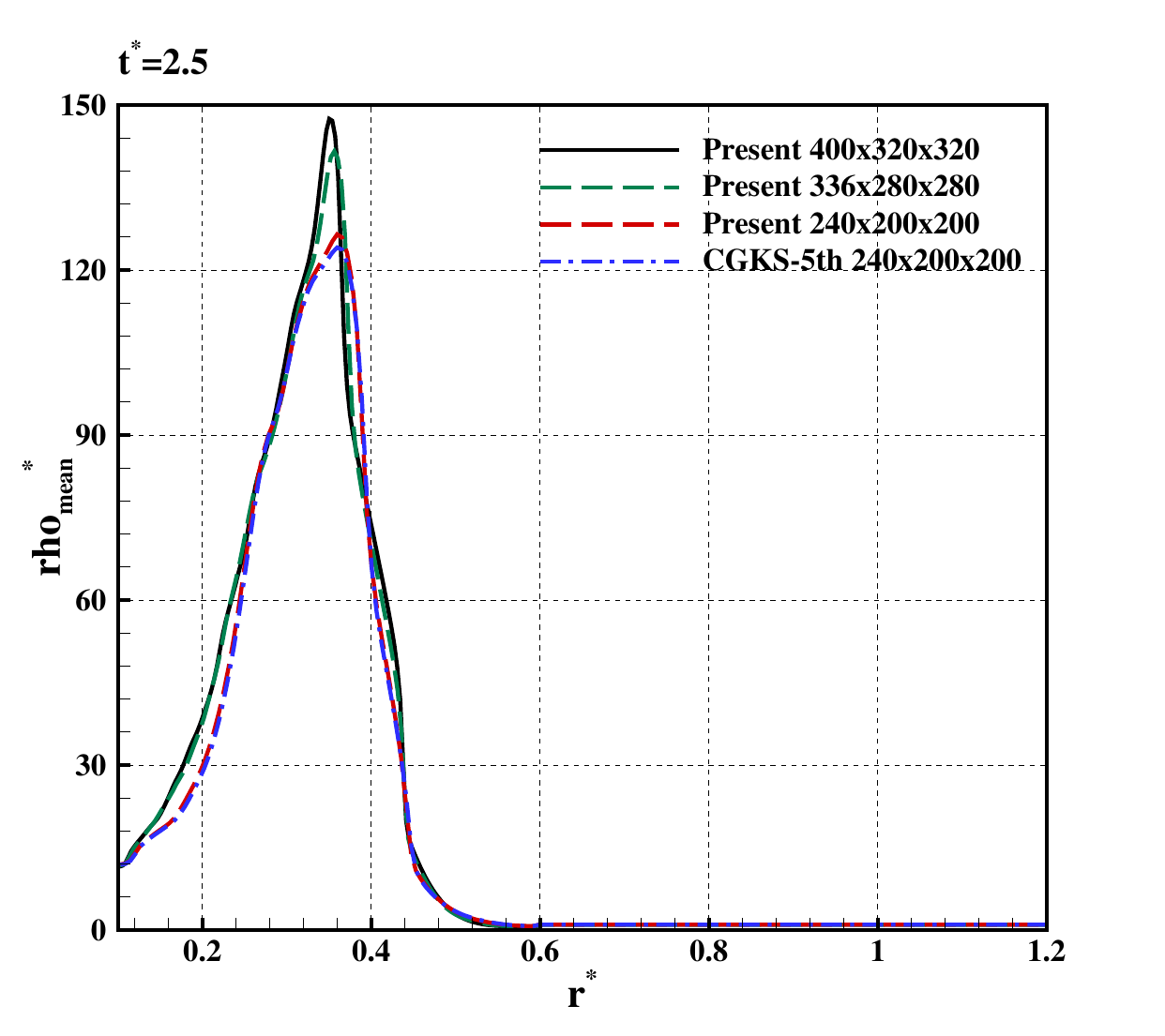}}
\caption{Perturbed spherical implosion. Angular-mean density profiles obtained by \CGKSfive\ and the present scheme at (a) $t^*=1.0$, (b) $1.5$, (c) $2.0$ and (d) $2.5$.}
\label{fig-icf-pt-density}
\end{figure}}

\newcommand{\ICFPerturbedPressureFigure}{%
\begin{figure}[!t]
\centering
\setlength{\subfigtopskip}{0pt}
\setlength{\subfigbottomskip}{0pt}
\setlength{\subfigcapskip}{3pt}
\subfigure[]{\includegraphics[width=0.49\textwidth,trim={0bp 8bp 0bp 15bp},clip]{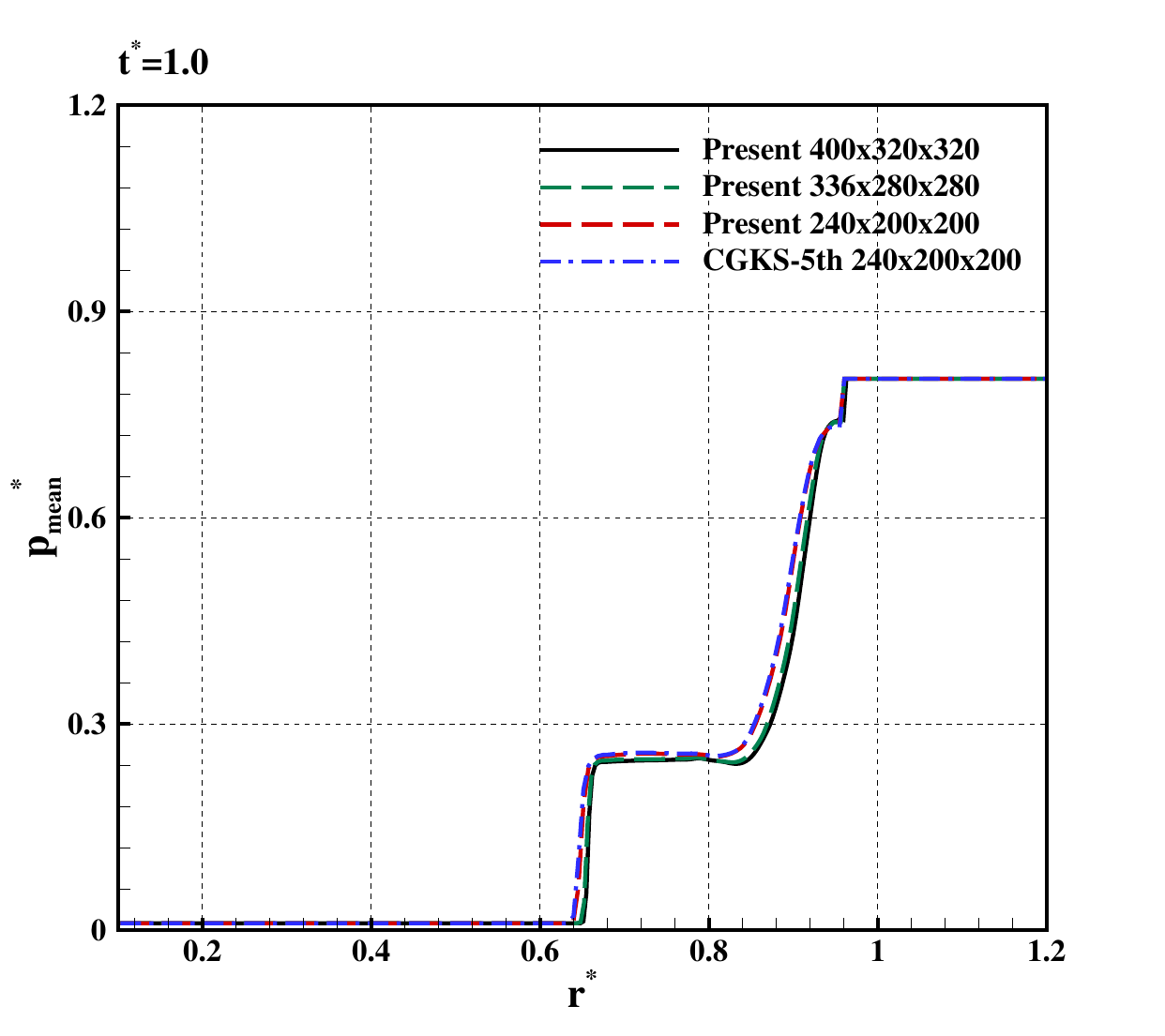}}\hfill
\subfigure[]{\includegraphics[width=0.49\textwidth,trim={0bp 8bp 0bp 15bp},clip]{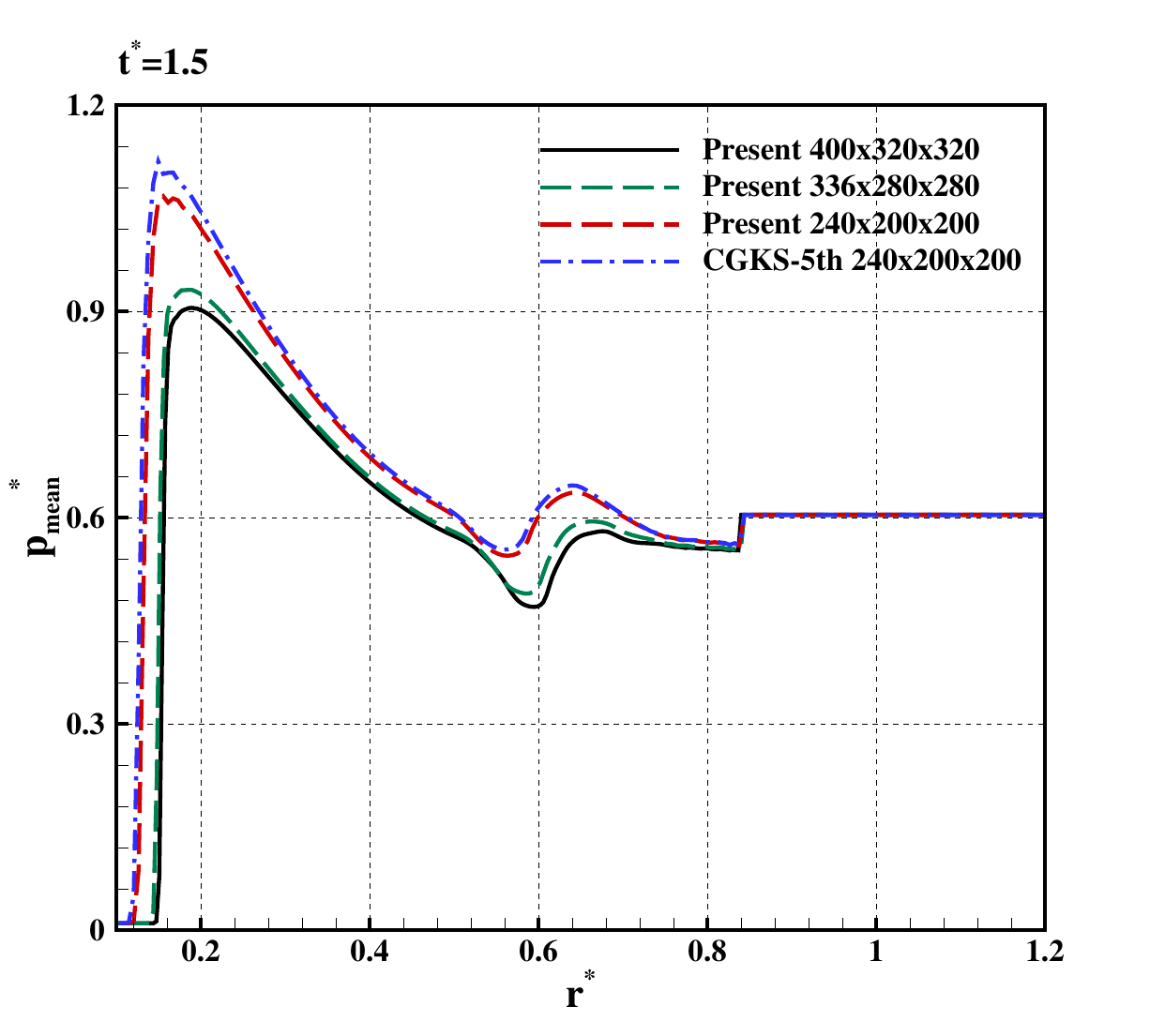}}\\
\subfigure[]{\includegraphics[width=0.49\textwidth,trim={0bp 8bp 0bp 15bp},clip]{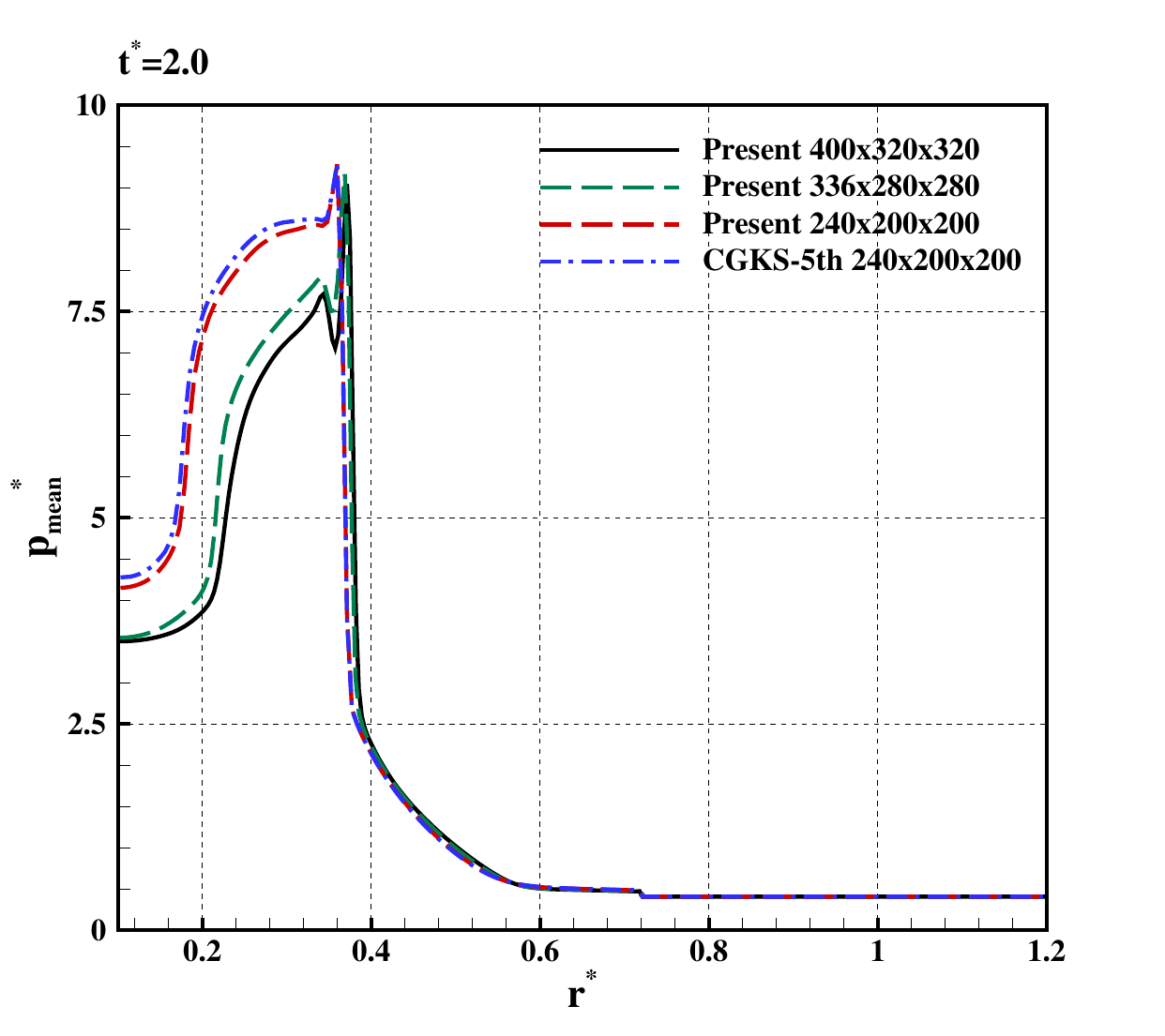}}\hfill
\subfigure[]{\includegraphics[width=0.49\textwidth,trim={0bp 8bp 0bp 15bp},clip]{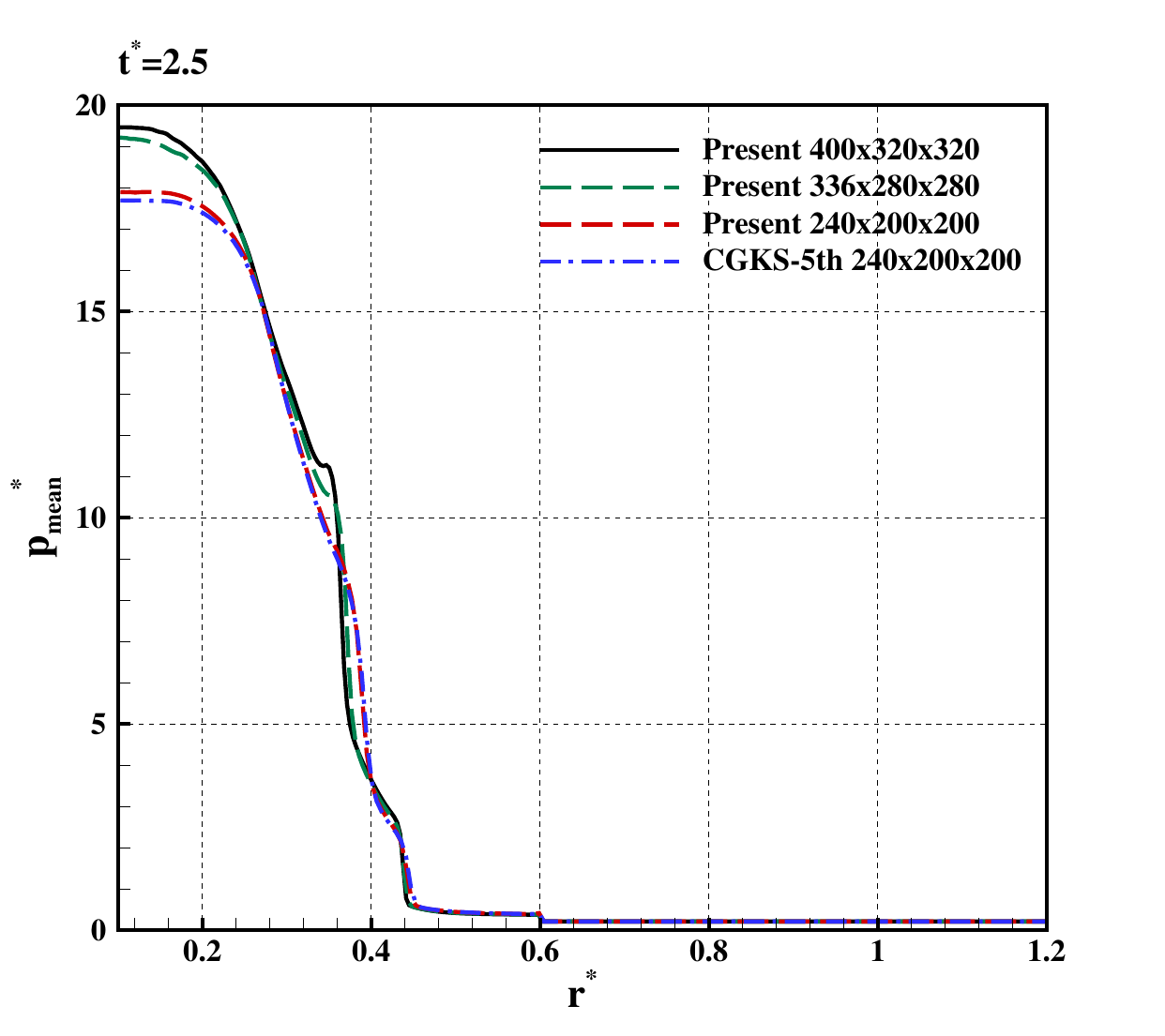}}
\caption{Perturbed spherical implosion. Angular-mean pressure profiles obtained by \CGKSfive\ and the present scheme at (a) $t^*=1.0$, (b) $1.5$, (c) $2.0$ and (d) $2.5$.}
\label{fig-icf-pt-pressure}
\end{figure}}

\newcommand{\ICFPerturbedEnergyFigure}{%
\begin{figure}[!t]
\centering
\includegraphics[width=0.6\textwidth,trim={0bp 8bp 0bp 40bp},clip]{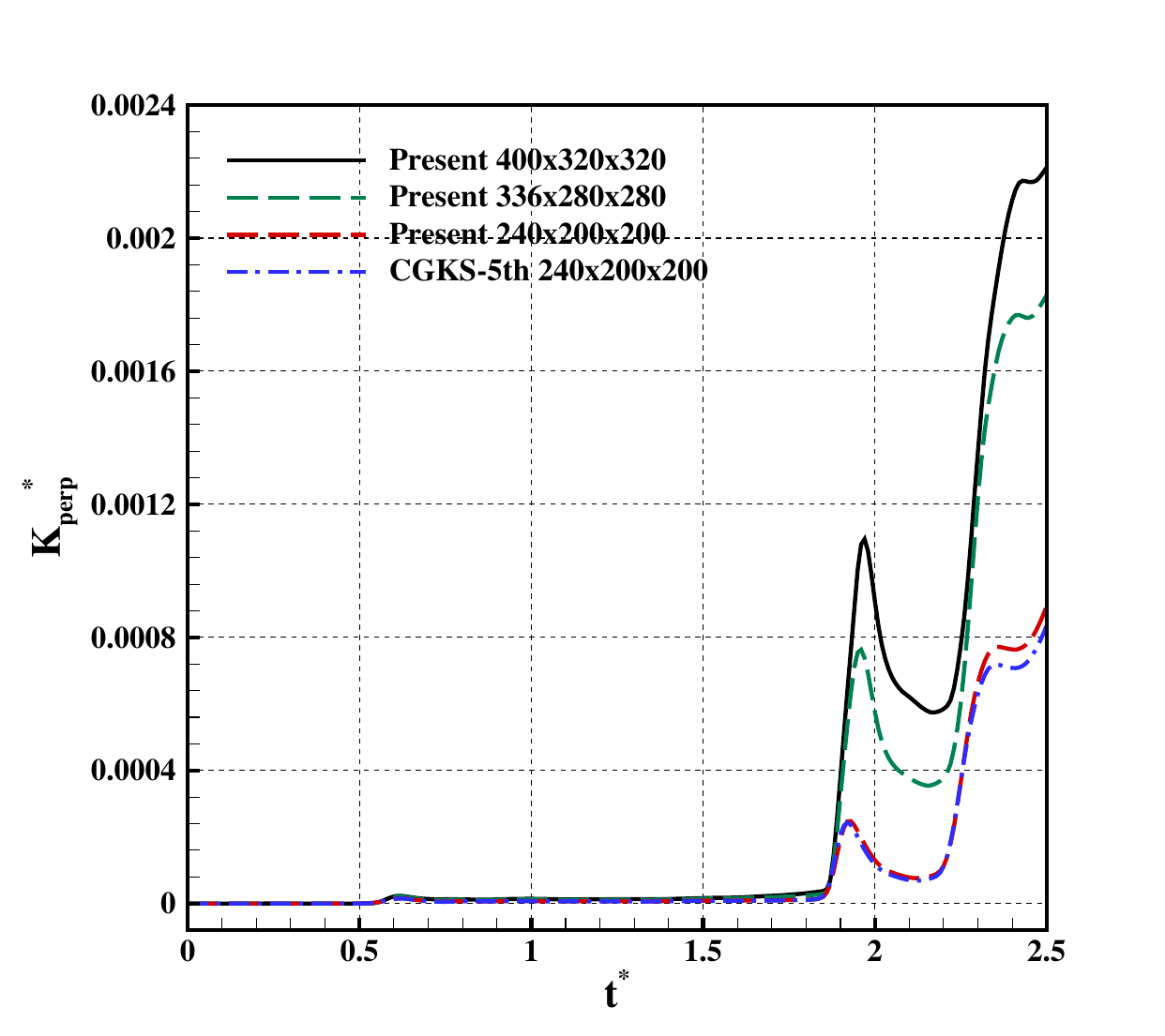}
\caption{Perturbed spherical implosion. Tangential kinetic energy $K_\perp^*$ obtained by \CGKSfive\ and the present scheme, integrated over the freely evolving computational sector.}
\label{fig-icf-pt-kperp}
\end{figure}}

\subsection{High-pressure-driven spherical implosion}\label{sec-icf}
\suppressfloats[t]

Pressure-driven spherical implosions have been used to investigate single-mode perturbation growth~\cite{Flaig2018}, multimode turbulent mixing~\cite{Boureima2018,ElRafei2019} and bubble and spike evolution~\cite{ElRafei2020}.
In this test, the benchmark configuration of El Rafei et al.~\cite{ElRafei2019} is employed to evaluate converging-shock propagation and material-interface deformation on curvilinear hexahedral meshes.
A dense shell surrounding a light gas is compressed by an outer driving region.
The Euler equations are solved with an ideal-gas equation of state and $\gamma=5/3$.

The reference scales are $L_{\mathrm{ref}}=1\,\mathrm{mm}$, $t_{\mathrm{ref}}=1\,\mathrm{ns}$ and $\rho_{\mathrm{ref}}=0.1\,\mathrm{g\,cm^{-3}}$, giving $U_{\mathrm{ref}}=1\,\mathrm{mm\,ns^{-1}}$ and $p_{\mathrm{ref}}=1\,\mathrm{Gbar}$.
Superscript $*$ denotes dimensionless quantities.
The initial gas and shell states are
\begin{equation*}
 (\rho^*,p^*,\boldsymbol{U}^*)(\boldsymbol{x}^*,0)=
 \begin{cases}
  (0.5,\,0.01,\,\boldsymbol{0}),&r_{\min}^*\leq r^*<R_I^*(\theta,\phi),\\
  (10,\,0.01,\,\boldsymbol{0}),&R_I^*(\theta,\phi)\leq r^*<1.2,
 \end{cases}
\end{equation*}
with an initial shell-to-gas density ratio of $20$.
The unperturbed interface is $R_I^*=1$.
For~the~perturbed~configuration,
\begin{equation*}
 R_I^*(\theta,\phi)=1+
 \sum_{\substack{\ell=50\\\ell\ \mathrm{even}}}^{100}
 \sum_{\substack{m=0\\m\ \mathrm{even}}}^{\ell}
 a_{\ell m}^*Y_{\ell m}^{c}(\theta,\phi),
\end{equation*}
where $Y_{\ell m}^{c}$ are real cosine spherical harmonics of unit full-sphere mean square.
The NB50--100 mode band~\cite{ElRafei2019} uses a fixed coefficient set with rms interface displacement $1.60\times10^{-3}$ for both schemes and all perturbed grids.

\ICFUnperturbedFigure

The prescribed state in the driving region, $r^*\geq r_d^*(t^*)$, is
\begin{equation*}
\begin{aligned}
 &r_d^*(t^*)=1.2-0.24t^*,\\
 &\rho_d^*=1,\quad \boldsymbol{U}_d^*=-\frac{0.24}{r_d^*(t^*)}\boldsymbol{x}^*,\quad p_d^*(t^*)=
 \begin{cases}
  1,&0\leq t^*\leq0.5,\\
  1-0.396(t^*-0.5),&0.5<t^*\leq2.5.
 \end{cases}
\end{aligned}
\end{equation*}
This state is imposed on a fixed mesh as the driving region advances inward and also supplies the outer radial boundary data.
The spherical sector spans $r_{\min}^*\leq r^*\leq1.5$, $0.13\leq\theta\leq\pi/2$ and $0\leq\phi\leq\pi/2$, where $\theta$ and $\phi$ are polar and azimuthal angles in radians.
Slip-reflecting conditions are applied at the inner radial surface and the four angular boundaries.

For the unperturbed case, both schemes use $240\times64\times64$ cells with $r_{\min}^*=0.1$. An additional calculation with the present scheme uses $480\times64\times64$ cells with $r_{\min}^*=0.02$.
The perturbed case uses $r_{\min}^*=0.1$ and $240\times200\times200$ cells for both schemes. Additional calculations with the present scheme on $336\times280\times280$ and $400\times320\times320$ cells assess resolution sensitivity.
The cutout relaxes the time-step restriction near the origin. All grids are uniform in $(r^*,\theta,\phi)$.
All calculations end at $t^*=2.5$ and use the GENO exponent $r_\chi=5$ in Eq.~\eqref{eq:geno-path-weight}.

\ICFPerturbedMorphologyFigure

Figure~\ref{fig-icf-unperturbed} compares the outer and inner shell radii and shock position for the unperturbed spherical implosion with the reference results~\cite{ElRafei2019}.
The extraction procedures are given in \ref{app-icf-postprocess}.
On the common mesh, the present scheme and \CGKSfive\ give nearly coincident shell and wave trajectories.
The outer shell radius follows the reference closely, while the inner shell radius is slightly smaller during later compression.
The first outward-reflected branch precedes the reference.
Reducing $r_{\min}^*$ to $0.02$ together with radial refinement improves agreement for this branch.

For the perturbed case, Figure~\ref{fig-icf-pt-morphology} compares density iso-surfaces at $t^*=2.5$ on the $240\times200\times200$ and $400\times320\times320$ meshes.
Refinement reveals finer surface features and localized vorticity while retaining the overall bubble and spike shapes.
\par

\ICFPerturbedDensityFigure

{\widowpenalty=10000
Figures~\ref{fig-icf-pt-density} and \ref{fig-icf-pt-pressure} show the angular-mean density and pressure profiles over the computational sector.
On the common $240\times200\times200$ mesh, the two schemes give similar mean profiles.
Refining the mesh for the present scheme from $336\times280\times280$ to $400\times320\times320$ retains the overall density profile, with changes concentrated near steep gradients.
The pressure profiles in Figure~\ref{fig-icf-pt-pressure} show similar compression on the two finest meshes at the plotted times.
Both density and pressure profiles show closer agreement with mesh refinement at these times.\par}

\ICFPerturbedPressureFigure

\ICFPerturbedEnergyFigure

\begingroup\clubpenalty=10000
Nonradial motion is measured by the dimensionless tangential kinetic energy
\begin{equation*}
 K_\perp^*(t^*)=\frac{1}{2}\int_{\Omega_{\mathrm f}^*(t^*)}
 \rho^*\left(\lvert\boldsymbol{U}^*\rvert^2-{U_r^*}^2\right)\,\mathrm{d}V^*,
\end{equation*}
where $\Omega_{\mathrm f}^*(t^*)$ denotes the freely evolving computational sector inside the driving front ($r^*<r_d^*(t^*)$), and $U_r^*$ is the radial velocity component.
Figure~\ref{fig-icf-pt-kperp} shows rapid energy growth near $t^*=1.9$ and renewed growth after $t^*=2.2$.
The two schemes give similar histories on the common mesh.
Refining the mesh from $336\times280\times280$ to $400\times320\times320$ increases both the first peak and the late-time level of $K_\perp^*$.
The nonradial kinetic activity therefore remains more sensitive to mesh refinement than the angular-mean density and pressure profiles discussed above.
\par
\par\endgroup

\subsection{Computational efficiency}\label{sec-computational-efficiency}

The spatial reconstruction costs of \CGKSfive\ and the present scheme are evaluated using the supersonic Taylor--Green vortex in Section~\ref{sec-tgv}.
Both solvers use double-precision arithmetic and nonlinear GENO reconstruction.
Only reconstruction-related operations are timed.

The single-core CPU benchmark uses a uniform Cartesian $32^3$ mesh over 500 steps, reporting the mean of two runs per scheme.
The GPU benchmark uses a uniform Cartesian $128^3$ mesh over 1000 steps on four GPUs.
CUDA events measure the weight-generation and separate reconstruction kernels, including writes of reconstructed quantities to device buffers.
The reported GPU cost is the maximum cumulative reconstruction time over the four ranks.

\begin{table}[!htbp]
\centering
\caption{Spatial reconstruction costs for the supersonic Taylor--Green vortex.}
\label{tab-reconstruction-efficiency}
\begin{tabular}{lrrr}
\toprule
Method & Reconstruction time (s) & Time per step (s) & Normalized cost \\
\midrule
\multicolumn{4}{l}{\textit{Single CPU core}} \\
\CGKSfive & 581.058 & 1.1621 & 1.0000 \\
Present & 399.217 & 0.7984 & 0.6871 \\
\addlinespace
\multicolumn{4}{l}{\textit{Four GPUs}} \\
\CGKSfive & 354.645 & 0.3546 & 1.0000 \\
Present & 241.407 & 0.2414 & 0.6807 \\
\bottomrule
\end{tabular}
\end{table}

{\clubpenalty=10000
As summarized in Table~\ref{tab-reconstruction-efficiency}, the present scheme reduces reconstruction time by $31.29\%$ on the CPU and $31.93\%$ on the GPUs, corresponding to speedups of approximately $1.46\times$ and $1.47\times$, respectively.
The number of scalar inputs per conservative component, excluding the target-cell average, decreases from 72 to 54, reducing the number of multiply--accumulate terms needed for the high-order interface quantities and polynomial coefficients used by the GENO indicators.
Restricting the stencil to the target cell and its six face neighbors also removes edge-neighbor data accesses and simplifies stencil-data assembly.
The timings capture the combined effects of these changes and their interaction with the implementation and hardware.
The comparable reductions demonstrate that the smaller stencil translates into lower reconstruction cost in both tested implementations.\par}

\section{Conclusions}\label{sec-conclusions}

A regularized face-neighbor compact gas-kinetic scheme (CGKS) has been developed for three-dimensional compressible flows on structured meshes.
Using data already available in CGKS, the reconstruction reduces the stencil from 19 to 7 cells without introducing additional evolved variables.
Regularization of the quartic coefficients yields a unique, well-conditioned reconstruction with exact cubic reproduction on uniform Cartesian meshes.
Input--output geometric corrections restore linear-field consistency on non-orthogonal meshes, and an extended nonequilibrium wall model integrates the modeled wall shear stress and heat flux directly into the gas-kinetic flux evaluation.

The numerical benchmarks validate both accuracy and robustness across diverse flow regimes.
Density-wave tests verify high-order convergence and show amplitude and phase errors comparable to those of \CGKSfive\ during long-time propagation.
For subsonic and supersonic Taylor--Green vortices, the present scheme achieves turbulent-flow resolution comparable to that of \CGKSfive\ on both orthogonal and non-orthogonal meshes.
In the $24^\circ$ compression-ramp case, the wall-modeled formulation accurately captures shock-induced separation, reattachment, and the wall-pressure rise, while the spherical-implosion tests confirm its robustness in resolving converging shocks and strong interface deformation on curvilinear meshes.
Single-core CPU and four-GPU benchmarks show that the present scheme reduces spatial reconstruction time by over 31\% relative to \CGKSfive.
With simpler stencil connectivity and lower computational cost, the seven-cell formulation provides an efficient compact alternative for the tested smooth and shock-containing flows.

\section*{Acknowledgments}

The current research is supported by the National Natural Science Foundation of China (92371107), the National Key R\&D Program of China (Grant No.~2022YFA1004500), and the Research Grants Council of Hong Kong (16208324).

\appendix

\section{Wall-model closure and implementation details}\label{app-wall-model}

This appendix specifies the closure, filtering, and solution procedure for the wall model in Section~\ref{sec-wall-extension}.

\subsection{Transport closure and semi-local damping}\label{app-wall-equations}

The temperature-dependent molecular viscosity follows Sutherland's law,
\begin{equation*}
 \mu(T)=\mu_{\mathrm{ref}}\left(\frac{T}{T_{\mathrm{ref}}}\right)^{3/2}
 \frac{T_{\mathrm{ref}}+S_\mu}{T+S_\mu},
\end{equation*}
where $\mu_{\mathrm{ref}}$ is the reference dynamic viscosity at $T_{\mathrm{ref}}$ and $S_\mu=110.4$~K.
Density and thermal conductivity follow Section~\ref{sec-wall-extension}. The implementation uses the equivalent nondimensional relations with $p=\rho T$.

The mixing-length closure~\cite{YangWM2026} is
\begin{equation*}
 \mu_t=\rho(\kappa d_w)^2 S_t D,\qquad
 S_t=\left[\sum_{i=1}^{2}\left(\frac{\partial U_{s_i}}{\partial n}\right)^2\right]^{1/2},\qquad
 \kappa=0.41.
\end{equation*}
The damping function $D$ combines wall-shear and pressure-gradient effects through the weight $\alpha^*$ adopted from~\cite{YangWM2026}.
Using the pressure-gradient velocity scale~\cite{Duprat2011} and semi-local scaling~\cite{YangLv2018}, we obtain
\begin{align*}
 u_p(d_w)&=\left(\frac{\mu(d_w)G}{\rho(d_w)^2}\right)^{1/3},\quad
 \alpha=\frac{\tau_w/\rho_w}{\tau_w/\rho_w+u_{p,w}^{\,2}},\quad
 \alpha^*=\max\left\{\alpha,\frac{1+\tanh[10(\alpha-1/2)]}{2}\right\},\\
 d_w^*&=\frac{d_w\rho(d_w)}{\mu(d_w)}
 \left[\frac{\tau_w}{\rho(d_w)}+(1-\alpha^*)u_p(d_w)^2\right]^{1/2},\\
 A&=1+25(\alpha^*)^3,\quad
 D=\left[1-\exp(-d_w^*/A)\right]^2.
\end{align*}
Here $\mu(d_w)=\mu[T(d_w)]$, $G=\left.|\nabla_s p|\right|_{d_w=h_{\mathrm{wm}}}$ is the magnitude of the filtered tangential pressure gradient, and $\tau_w=|\boldsymbol{\tau}_w|$.
The wall-model properties $\rho_w=p(h_{\mathrm{wm}})/(RT_w)$ and $u_{p,w}$ use $(T_w,p(h_{\mathrm{wm}}))$.
When both $\tau_w$ and $G$ vanish, $\alpha=1$ is prescribed.

\subsection{Temporal filtering of exchange data}\label{app-wall-filtering}

Exchange data at $d_w=h_{\mathrm{wm}}$ are sampled from the resolved cell averages and physical gradients.
At the start of each full time step, the raw tangential velocities, temperature, tangential pressure-gradient components, and convective-acceleration components are filtered using an exponential moving average~\cite{MettuSubbareddy2022}.
For a generic raw sample $v^n(h_{\mathrm{wm}})$, the update and the strain-dependent coefficient used here are
\begin{equation*}
\begin{aligned}
 \widehat v^{\,n}&=(1-\eta^n)\widehat v^{\,n-1}+\eta^n v^n(h_{\mathrm{wm}}),\\
 \eta^n&=\min\!\left\{0.1,\max\!\left[2\times10^{-4},
 2\Delta t\max(\sigma^n(h_{\mathrm{wm}}),\widehat\sigma^{\,n-1})\right]\right\}.
\end{aligned}
\end{equation*}
Here $\Delta t$ is the full CGKS time step and $\sigma(h_{\mathrm{wm}})=\left.(2\sum_{i,j}S_{ij}^2)^{1/2}\right|_{d_w=h_{\mathrm{wm}}}$, with $S_{ij}=(\partial_{x_j}U_i+\partial_{x_i}U_j)/2$.
The coefficient is evaluated from the current raw and previous filtered strain magnitudes before the same recursion updates $\widehat\sigma^{\,n}$ and all seven inputs.
All filter histories are initialized from the first admissible sample. Subsequent inadmissible samples leave these histories unchanged.

In Section~\ref{sec-wall-extension}, hats are suppressed, and $U_{s_i}(h_{\mathrm{wm}})$, $T(h_{\mathrm{wm}})$, $(\partial p/\partial s_i)|_{d_w=h_{\mathrm{wm}}}$, and $C_i$ denote the filtered inputs, with $T(h_{\mathrm{wm}})$ additionally bounded below by $0.2\min(T_w,T_{\mathrm{ref}})$.
These inputs remain fixed through both S2O4 stages, with no second filter update at the intermediate stage.
The exchange pressure $p(h_{\mathrm{wm}})$ remains unfiltered and is refreshed at each stage. The corresponding exchange density is $p(h_{\mathrm{wm}})/(RT(h_{\mathrm{wm}}))$.

\subsection{Profile solution and coupling with CGKS}\label{app-wall-coupling}

At each wall face, Eqs.~\eqref{eq-wall-model-momentum} and \eqref{eq-wall-model-temperature} are discretized on a 32-cell finite-volume grid with faces $d_{w,j}=h_{\mathrm{wm}}\sinh(3j/32)/\sinh(3)$ ($j=0,\dots,32$).
Wall-normal gradients at the wall are computed using one-sided differences between the prescribed wall values and those at the first wall-model cell center.

Each full flow step advances the momentum profiles through two backward-Euler substeps of $\delta t=\Delta t/2$.
Within each substep, the discrete unsteady term uses $(U_{s_i,j}-U_{s_i,j}^{\mathrm{old}})/\delta t$, where the entry profile $U_{s_i,j}^{\mathrm{old}}$ is held fixed throughout the Picard iterations.
The initial iterate is the last accepted profile. A cold start uses linear velocity and temperature profiles between the boundary values and zero eddy viscosity.
Each Picard iteration updates $\rho$, $\mu$, and $\mu_t$ from the current profiles, solves the two tridiagonal momentum systems, and then solves the quasi-steady tridiagonal temperature system with shear heating evaluated from the updated velocities.
Both velocity components, temperature, and eddy viscosity are under-relaxed with factor $0.7$.

In the solver's nondimensional variables, convergence requires
\begin{align*}
 \max_{i,j}\left|U_{s_i,j}^{(k)}-U_{s_i,j}^{(k-1)}\right|
 &<10^{-8}+10^{-6}\max(U_{\parallel},1),\\
 \max_j\left|T_j^{(k)}-T_j^{(k-1)}\right|
 &<10^{-8}+10^{-6}\max(T(h_{\mathrm{wm}}),1),
\end{align*}
where $k$ indexes the relaxed, bounded iterates and $U_{\parallel}=(U_{s_1}(h_{\mathrm{wm}})^2+U_{s_2}(h_{\mathrm{wm}})^2)^{1/2}$.
At most 40 iterations are allowed.
Wall stress and heat flux are then evaluated from Eq.~\eqref{eq-wall-model-outputs}, with additional magnitude limits preserving the stress direction and heat-flux sign.
A substep is accepted only after convergence and admissibility checks on all profiles and outputs.
Otherwise, the complete entry profiles and last accepted outputs are restored. If an active wall-model boundary has no accepted history, a failed cold start stops the computation.

For the GKS input, Eqs.~\eqref{eq-wall-gks-state} and \eqref{eq-wall-gks-gradients} are supplemented by $\partial_n\rho=-[p_1/(RT_w^2)]\partial_n T$. All remaining primitive-variable gradients are zero.
This gives $\partial_n p=0$.
After the standard Prandtl-number correction, the flux along $\boldsymbol{n}_w$ is
\begin{equation*}
 \boldsymbol{F}_w\boldsymbol{n}_w=
 \begin{pmatrix}
 0\\ p_1\boldsymbol{n}_w-\boldsymbol{\tau}_w\\ q_w
 \end{pmatrix}.
\end{equation*}
The outward wall flux in Eq.~\eqref{semi} is $\boldsymbol{F}_w\boldsymbol{n}=-\boldsymbol{F}_w\boldsymbol{n}_w$.

\section{Extraction of shell and wave trajectories}\label{app-icf-postprocess}

\textit{Data sampling.}
The trajectories in Fig.~\ref{fig-icf-unperturbed} are extracted from the unperturbed baseline solutions.
Radial profiles of $\rho^*$, $p^*$, and $U_r^*$ are sampled along three rays, $(\theta,\phi)=(\pi/3,\pi/4)$, $(\pi/4,\pi/8)$, and $(5\pi/12,3\pi/8)$, at a target time interval of $\Delta t^*=0.001$, supplemented by angular-mean density profiles saved every $\Delta t^*=0.01$.

\textit{Outer shell boundary.}
The outer shell boundary is a material contact separating the dense shell from the surrounding fluid.
It is identified along each ray from local maxima of $-\partial\ln\rho^*/\partial r^*$ with small local jumps in pressure and velocity.
Sub-cell peak locations are refined using bounded three-point quadratic interpolation.
To follow the same interface across successive frames, the search window at each new sampled frame is centered on the position predicted by advecting the previously tracked location with the local radial velocity.
The representative outer radius at each frame is the median of the valid ray estimates, requiring at least two valid rays.

\textit{Inner shell boundary.}
The inner shell radius $R_{\mathrm{in}}^*(t^*)$ is tracked by enforcing conservation of the enclosed light-gas mass,
\begin{equation*}
 M^*(R_{\mathrm{in}}^*,t^*)=M_{g,0}^*,
\end{equation*}
where $M^*(R^*,t^*)$ denotes the cumulative mass integrated outward from the inner reflecting boundary.
The initial light-gas mass $M_{g,0}^*$ is computed once at $t^*=0$ from the initial cell-averaged density and the prescribed gas and shell densities, accounting for cut-cell volume fractions at the gas--shell interface and excluding the outer driving layer.
At each output time, $M^*(R^*,t^*)$ is integrated from the angular-mean density using radial cell-volume weights proportional to differences in $(r^*)^3$.
The radius $R_{\mathrm{in}}^*$ is located within the target radial cell by linear interpolation in $(r^*)^3$, consistent with spherical geometry.

\textit{Shock and compression fronts.}
Along each ray, shock and compression fronts are detected at local maxima of $-\partial U_r^*/\partial r^*$ accompanied by finite pressure jumps, using the same bounded quadratic peak refinement.
Wave trajectories are linked across sampled frames using propagation direction and short-term trajectory prediction.
The main branch comprises the inward incident shock, its reflection at the inner boundary, and subsequent rebounds from the inner shell surface, and is tracked separately from branches transmitted into the shell.
For each branch, positions from the different rays are combined via the median.
Local jump states and trajectory-derived front speeds are checked against the Rankine--Hugoniot relations to distinguish physically supported shock candidates from lower-confidence compression fronts in complex wave-interaction zones.
Intervals where wave identification is ambiguous are left unbridged, and all curves are plotted in their native coordinates without further smoothing or coordinate adjustment.

\end{document}